\documentclass[longauth]{aa} 
\usepackage[normalem]{ulem}
\usepackage{graphicx}
\usepackage{txfonts}
\usepackage{natbib}
\usepackage{xcolor}
\usepackage[breaklinks=true, colorlinks=true, linkcolor=blue, citecolor=blue, urlcolor=blue]{hyperref}
\usepackage{booktabs}
\usepackage{mathtools}
\usepackage{multirow}

\newcommand\gaia{\text{Gaia}\xspace}

\newcommand\gdrthree{\gaia DR3\xspace}

\newcommand\gdrfour{\gaia DR4\xspace}
\newcommand\gdrfive{\gaia DR5\xspace}
\newcommand\gfpr{\gaia FPR\xspace}

\makeatletter
\renewcommand*\aa@pageof{, page \thepage{} of \pageref*{LastPage}}
\makeatother

\newcommand\edit[1]{#1}  

\newcommand{\orcit}[1]{\protect\href{https://orcid.org/#1}{\protect\includegraphics[width=8pt]{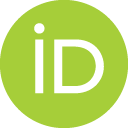}}}

\makeatletter
\renewcommand*\maketitle{%
  \thispagestyle{firstpage}
\begingroup
    \if@wideboxfn
    \setlength\bibindent{1.4\parindent}
    \else
    \setlength\bibindent{\parindent}
    \fi
    \renewcommand*\thefootnote{\@fnsymbol\c@footnote}%
    \renewcommand\@makefntext[1]{%
    \ifaa@longfn\hsize\textwidth\fi
    \noindent
    \hb@xt@\bibindent{\hss\@makefnmark\enspace}##1}
  \ifaa@twocolumn
  \begingroup
    \begin{aa@strip}
          \aa@maketitle
    \end{aa@strip}
    \@thanks            
  \endgroup
  \else
    \begingroup
      \let\thanks\footnote
      \aa@maketitle
    \endgroup
  \fi
\endgroup
  \setcounter{footnote}{0}%
}
\makeatother

\begin{document} 

\title{Gaia Data Release 4:}
\subtitle{Dynamical and physical properties of small bodies from epoch astrometry}

\author{
{\it Gaia} Collaboration
\and P.~Tanga\orcit{0000-0002-2718-997X}\inst{\ref{inst:0001},\ref{inst:0002}}
\and V.~Lainey\orcit{0000-0003-1618-4281}\inst{\ref{inst:0003}}
\and L.~Liberato\orcit{0000-0003-3433-6269}\inst{\ref{inst:0001}}
\and Z.~Liu\orcit{0009-0004-6815-5794}\inst{\ref{inst:0003}}
\and F.~Mignard\orcit{0000-0002-9525-6505}\inst{\ref{inst:0001}}
\and F.~Spoto\orcit{0000-0001-7319-5847}\inst{\ref{inst:0007}}
\and M.~Granvik\orcit{0000-0002-5624-1888}\inst{\ref{inst:0008},\ref{inst:0009}}
\and D.~Hestroffer\orcit{0000-0003-0472-9459}\inst{\ref{inst:0003}}
\and K.~Muinonen\orcit{0000-0001-8058-2642}\inst{\ref{inst:0008},\ref{inst:0012}}
\and T.~Pauwels\inst{\ref{inst:0013}}
\and S.~Zalma\orcit{0009-0000-5991-8113}\inst{\ref{inst:0001}}
\and A.~Barbier\orcit{0009-0004-0983-931X}\inst{\ref{inst:0015}}
\and J.~Berthier\orcit{0000-0003-1846-6485}\inst{\ref{inst:0003}}
\and A.~Cellino\orcit{0000-0002-6645-334X}\inst{\ref{inst:0017}}
\and B.~Carry\orcit{0000-0001-5242-3089}\inst{\ref{inst:0001}}
\and P.~David\inst{\ref{inst:0003}}
\and M.~Delbo\orcit{0000-0002-8963-2404}\inst{\ref{inst:0001}}
\and A.~Dell'Oro\orcit{0000-0003-1561-9685}\inst{\ref{inst:0002}}
\and C.~Fouron\inst{\ref{inst:0022}}
\and L.~Galluccio\orcit{0000-0002-8541-0476}\inst{\ref{inst:0001},\ref{inst:0024}}
\and S.A.~Klioner\orcit{0000-0003-4682-7831}\inst{\ref{inst:0025}}
\and C.~Ordenovic\inst{\ref{inst:0001}}
\and I.~Oreshina-Slezak\inst{\ref{inst:0001}}
\and A.~Polidoro\inst{\ref{inst:0028}}
\and W.~Roux\orcit{0000-0002-7816-1950}\inst{\ref{inst:0015}}
\and L.~Siltala\orcit{0000-0002-6938-794X}\inst{\ref{inst:0008},\ref{inst:0031}}
\and W.~Thuillot\orcit{0000-0002-5203-6932}\inst{\ref{inst:0003}}
\and A.G.A.~Brown\orcit{0000-0002-7419-9679}\inst{\ref{inst:0033}}
\and A.~Vallenari\orcit{0000-0003-0014-519X}\inst{\ref{inst:0034}}
\and J.~Sahlmann\orcit{0000-0001-9525-3673}\inst{\ref{inst:0035}}
\and J.H.J.~de Bruijne\orcit{0000-0001-6459-8599}\inst{\ref{inst:0036}}
\and T.~Prusti\orcit{0000-0003-3120-7867}\inst{\ref{inst:0037},\ref{inst:0036}}
\and F.~Arenou\orcit{0000-0003-2837-3899}\inst{\ref{inst:0039},\ref{inst:0040}}
\and C.~Babusiaux\orcit{0000-0002-7631-348X}\inst{\ref{inst:0041}}
\and J.~Bakker\inst{\ref{inst:0035}}
\and M.~Biermann\orcit{0000-0002-5791-9056}\inst{\ref{inst:0043}}
\and O.L.~Creevey\orcit{0000-0003-1853-6631}\inst{\ref{inst:0001}}
\and C.~Ducourant\orcit{0000-0003-4843-8979}\inst{\ref{inst:0045}}
\and D.W.~Evans\orcit{0000-0002-6685-5998}\inst{\ref{inst:0046}}
\and L.~Eyer\orcit{0000-0002-0182-8040}\inst{\ref{inst:0047}}
\and C.~Jordi\orcit{0000-0001-5495-9602}\inst{\ref{inst:0048},\ref{inst:0049},\ref{inst:0050}}
\and U.~Lammers\orcit{0000-0001-8309-3801}\inst{\ref{inst:0035}}
\and L.~Lindegren\orcit{0000-0002-5443-3026}\inst{\ref{inst:0052}}
\and X.~Luri\orcit{0000-0001-5428-9397}\inst{\ref{inst:0048},\ref{inst:0054},\ref{inst:0049}}
\and S.~Randich\orcit{0000-0003-2438-0899}\inst{\ref{inst:0002}}
\and P.~Sartoretti\orcit{0000-0002-6574-7565}\inst{\ref{inst:0039},\ref{inst:0040}}
\and R.~Smiljanic\orcit{0000-0003-0942-7855}\inst{\ref{inst:0059}}
\and D.~Teyssier\orcit{0000-0002-6261-5292}\inst{\ref{inst:0035},\ref{inst:0061}}
\and N.A.~Walton\orcit{0000-0003-3983-8778}\inst{\ref{inst:0046}}
\and C.~Aerts\orcit{0000-0003-1822-7126}\inst{\ref{inst:0063},\ref{inst:0064},\ref{inst:0065}}
\and C.A.L.~Bailer-Jones\inst{\ref{inst:0065}}
\and U.~Bastian\orcit{0000-0002-8667-1715}\inst{\ref{inst:0043}}
\and M.~Cropper\orcit{0000-0003-4571-9468}\inst{\ref{inst:0068}}
\and R.~Drimmel\orcit{0000-0002-1777-5502}\inst{\ref{inst:0017}}
\and A.~Hutton\inst{\ref{inst:0035}}
\and F.~Jansen\inst{\ref{inst:0071}}
\and D.~Katz\orcit{0000-0001-7986-3164}\inst{\ref{inst:0040}}
\and M.G.~Lattanzi\orcit{0000-0003-0429-7748}\inst{\ref{inst:0017},\ref{inst:0074}}
\and C.~Nicolas\inst{\ref{inst:0015}}
\and C.~Soubiran\orcit{0000-0003-3304-8134}\inst{\ref{inst:0045}}
\and F.~Th\'{e}venin\orcit{0000-0002-5032-2476}\inst{\ref{inst:0001}}
\and F.~van Leeuwen\orcit{0000-0003-1781-4441}\inst{\ref{inst:0046}}
\and R.~Andrae\orcit{0000-0001-8006-6365}\inst{\ref{inst:0065},\ref{inst:0080}}
\and M.~Audard\orcit{0000-0003-4721-034X}\inst{\ref{inst:0047}}
\and R.~Blomme\orcit{0000-0002-2526-346X}\inst{\ref{inst:0013}}
\and J.~Casta\~{n}eda\orcit{0000-0001-7820-946X}\inst{\ref{inst:0083},\ref{inst:0048},\ref{inst:0049}}
\and F.~De Angeli\orcit{0000-0003-1879-0488}\inst{\ref{inst:0046}}
\and C.~Fabricius\orcit{0000-0003-2639-1372}\inst{\ref{inst:0049},\ref{inst:0048},\ref{inst:0054}}
\and M.~Fouesneau\orcit{0000-0001-9256-5516}\inst{\ref{inst:0065}}
\and Y.~Fr\'{e}mat\orcit{0000-0002-4645-6017}\inst{\ref{inst:0013}}
\and A.~Guerrier\orcit{0009-0009-8218-5670}\inst{\ref{inst:0015}}
\and U.~Heiter\orcit{0000-0001-6825-1066}\inst{\ref{inst:0093}}
\and E.~Masana\orcit{0000-0002-4819-329X}\inst{\ref{inst:0049},\ref{inst:0048},\ref{inst:0054}}
\and R.~Messineo\inst{\ref{inst:0097}}
\and K.~Nienartowicz\orcit{0000-0001-5415-0547}\inst{\ref{inst:0098},\ref{inst:0099}}
\and F.~Pailler\orcit{0000-0002-4834-481X}\inst{\ref{inst:0015}}
\and P.~Panuzzo\orcit{0000-0002-0016-8271}\inst{\ref{inst:0039},\ref{inst:0040}}
\and G.M.~Seabroke\orcit{0000-0003-4072-9536}\inst{\ref{inst:0068}}
\and R.~Sordo\orcit{0000-0003-4979-0659}\inst{\ref{inst:0034}}
\and G.~Gracia-Abril\orcit{0009-0002-3537-2982}\inst{\ref{inst:0105},\ref{inst:0043}}
\and A.~Mora\inst{\ref{inst:0061}}
\and J.~Portell\orcit{0000-0002-8886-8925}\inst{\ref{inst:0083},\ref{inst:0048},\ref{inst:0049}}
\and M.~Altmann\orcit{0000-0002-0530-0913}\inst{\ref{inst:0043},\ref{inst:0003}}
\and K.~Benson\inst{\ref{inst:0068}}
\and P.W.~Burgess\orcit{0009-0002-6668-4559}\inst{\ref{inst:0046}}
\and D.~Busonero\orcit{0000-0002-3903-7076}\inst{\ref{inst:0017}}
\and G.~Busso\orcit{0000-0003-0937-9849}\inst{\ref{inst:0046}}
\and H.~C\'{a}novas\orcit{0000-0001-7668-8022}\inst{\ref{inst:0061}}
\and J.M.~Carrasco\orcit{0000-0002-3029-5853}\inst{\ref{inst:0054},\ref{inst:0048},\ref{inst:0049}}
\and N.~Cheek\inst{\ref{inst:0121}}
\and G.~Clementini\orcit{0000-0001-9206-9723}\inst{\ref{inst:0122}}
\and Y.~Damerdji\orcit{0000-0002-3107-4024}\inst{\ref{inst:0123},\ref{inst:0124},\ref{inst:0125}}
\and M.~Davidson\orcit{0000-0001-9271-4411}\inst{\ref{inst:0126}}
\and P.~de Teodoro\inst{\ref{inst:0035}}
\and L.~Delchambre\orcit{0000-0003-2559-408X}\inst{\ref{inst:0124}}
\and E.~Fraile Garcia\orcit{0000-0001-7742-9663}\inst{\ref{inst:0129}}
\and D.~Garabato\orcit{0000-0002-7133-6623}\inst{\ref{inst:0130},\ref{inst:0131}}
\and P.~Garc\'{i}a-Lario\orcit{0000-0003-4039-8212}\inst{\ref{inst:0035}}
\and N.~Garralda Torres\inst{\ref{inst:0133}}
\and P.~Gavras\orcit{0000-0002-4383-4836}\inst{\ref{inst:0129}}
\and R.~Haigron\inst{\ref{inst:0039},\ref{inst:0040}}
\and N.C.~Hambly\orcit{0000-0002-9901-9064}\inst{\ref{inst:0126}}
\and D.L.~Harrison\orcit{0000-0001-8687-6588}\inst{\ref{inst:0046}}
\and D.~Hatzidimitriou\orcit{0000-0002-5415-0464}\inst{\ref{inst:0139}}
\and J.~Hern\'{a}ndez\orcit{0000-0002-0361-4994}\inst{\ref{inst:0035}}
\and S.T.~Hodgkin\orcit{0000-0002-5470-3962}\inst{\ref{inst:0046}}
\and B.~Holl\orcit{0000-0001-6220-3266}\inst{\ref{inst:0047},\ref{inst:0099}}
\and S.~Jamal\orcit{0000-0002-3929-6668}\inst{\ref{inst:0065}}
\and G.~Jevardat de Fombelle\orcit{0000-0001-6166-8221}\inst{\ref{inst:0047}}
\and S.~Jordan\orcit{0000-0001-6316-6831}\inst{\ref{inst:0043}}
\and A.~Krone-Martins\orcit{0000-0002-2308-6623}\inst{\ref{inst:0147},\ref{inst:0148}}
\and A.C.~Lanzafame\orcit{0000-0002-2697-3607}\inst{\ref{inst:0149},\ref{inst:0150}}
\and A.~Lobel\orcit{0000-0001-5030-019X}\inst{\ref{inst:0013}}
\and W.~L\"{o}ffler\orcit{0009-0003-1319-5601}\inst{\ref{inst:0043}}
\and A.~Lorca\orcit{0000-0002-7985-250X}\inst{\ref{inst:0153}}
\and O.~Marchal\orcit{0000-0001-7461-8928}\inst{\ref{inst:0154}}
\and P.M.~Marrese\orcit{0000-0002-8162-3810}\inst{\ref{inst:0024},\ref{inst:0156}}
\and A.~Moitinho\orcit{0000-0003-0822-5995}\inst{\ref{inst:0157},\ref{inst:0158}}
\and P.~Montegriffo\orcit{0000-0001-5013-5948}\inst{\ref{inst:0122}}
\and M.~Nu\~{n}ez Campos\inst{\ref{inst:0153}}
\and P.~Osborne\orcit{0000-0003-4482-3538}\inst{\ref{inst:0046}}
\and E.~Pancino\orcit{0000-0003-0788-5879}\inst{\ref{inst:0002}}
\and A.~Recio-Blanco\orcit{0000-0002-6550-7377}\inst{\ref{inst:0001}}
\and M.~Riello\orcit{0000-0002-3134-0935}\inst{\ref{inst:0046}}
\and A.C.~Robin\orcit{0000-0001-8654-9499}\inst{\ref{inst:0165}}
\and T.~Roegiers\orcit{0000-0002-1231-4440}\inst{\ref{inst:0166}}
\and L.M.~Sarro\orcit{0000-0002-5622-5191}\inst{\ref{inst:0167}}
\and C.~Siopis\orcit{0000-0002-6267-2924}\inst{\ref{inst:0168},\ref{inst:0169}}
\and M.~Smith\inst{\ref{inst:0068}}
\and A.~Sozzetti\orcit{0000-0002-7504-365X}\inst{\ref{inst:0017}}
\and E.~Utrilla\inst{\ref{inst:0172}}
\and K.~Weingrill\orcit{0000-0002-8163-2493}\inst{\ref{inst:0173}}
\and H.~Zhao\orcit{0000-0003-2645-6869}\inst{\ref{inst:0174}}
\and U.~Abbas\orcit{0000-0002-5076-766X}\inst{\ref{inst:0017}}
\and P.~\'{A}brah\'{a}m\orcit{0000-0001-6015-646X}\inst{\ref{inst:0176},\ref{inst:0177}}
\and A.~Abreu Aramburu\orcit{0000-0003-3959-0856}\inst{\ref{inst:0178}}
\and S.~Ahmed\orcit{0000-0001-8304-5586}\inst{\ref{inst:0046}}
\and V.S.~Akhmetov\orcit{0000-0001-8824-9385}\inst{\ref{inst:0017},\ref{inst:0181},\ref{inst:0182}}
\and B.~Alessi\orcit{0000-0003-3900-0254}\inst{\ref{inst:0157}}
\and D.~Almeida\orcit{0009-0007-7230-1434}\inst{\ref{inst:0157},\ref{inst:0158},\ref{inst:0186}}
\and G.~Altavilla\orcit{0000-0002-9934-1352}\inst{\ref{inst:0024},\ref{inst:0156}}
\and M.A.~\'{A}lvarez\orcit{0000-0002-6786-2620}\inst{\ref{inst:0130},\ref{inst:0131}}
\and R.I.~Anderson\orcit{0000-0001-8089-4419}\inst{\ref{inst:0191}}
\and E.~Anglada Varela\orcit{0000-0001-7563-0689}\inst{\ref{inst:0153}}
\and T.~Antoja\orcit{0000-0003-2595-5148}\inst{\ref{inst:0048},\ref{inst:0054},\ref{inst:0049}}
\and S.~Baig\orcit{0009-0004-8992-680X}\inst{\ref{inst:0196}}
\and D.~Baines\orcit{0000-0002-6923-3756}\inst{\ref{inst:0035}}
\and S.G.~Baker\orcit{0000-0002-6436-1257}\inst{\ref{inst:0068}}
\and L.~Balaguer-N\'{u}\~{n}ez\orcit{0000-0001-9789-7069}\inst{\ref{inst:0049},\ref{inst:0048},\ref{inst:0054}}
\and Z.~Balog\orcit{0000-0003-1748-2926}\inst{\ref{inst:0043}}
\and C.~Barache\inst{\ref{inst:0003}}
\and A.~Barbieri\orcit{0009-0004-8303-0076}\inst{\ref{inst:0204},\ref{inst:0034},\ref{inst:0047}}
\and M.A.~Barstow\orcit{0000-0002-7116-3259}\inst{\ref{inst:0207}}
\and S.~Bartolom\'{e}\orcit{0000-0002-6290-6030}\inst{\ref{inst:0083},\ref{inst:0048},\ref{inst:0049}}
\and D.~Bashi\orcit{0000-0002-9035-2645}\inst{\ref{inst:0211},\ref{inst:0212},\ref{inst:0046}}
\and J.-L.~Bassilana\inst{\ref{inst:0028}}
\and N.~Baudeau\orcit{0009-0002-9116-3296}\inst{\ref{inst:0022}}
\and U.~Becciani\orcit{0000-0002-4389-8688}\inst{\ref{inst:0149}}
\and M.~Bellazzini\orcit{0000-0001-8200-810X}\inst{\ref{inst:0122}}
\and W.~Beordo\orcit{0000-0002-5094-1306}\inst{\ref{inst:0017},\ref{inst:0219}}
\and M.~Bernet\orcit{0000-0001-7503-1010}\inst{\ref{inst:0048},\ref{inst:0054},\ref{inst:0049}}
\and C.~Bertolotto\inst{\ref{inst:0097}}
\and S.~Bertone\orcit{0000-0001-9885-8440}\inst{\ref{inst:0017},\ref{inst:0225}}
\and L.~Bianchi\orcit{0000-0002-7999-4372}\inst{\ref{inst:0226}}
\and A.~Binnenfeld\orcit{0000-0002-9319-3838}\inst{\ref{inst:0227}}
\and J.~Bland-Hawthorn\orcit{0000-0001-7516-4016}\inst{\ref{inst:0228}}
\and T.~Boch\orcit{0000-0001-5818-2781}\inst{\ref{inst:0154}}
\and C.~Boeche\inst{\ref{inst:0034}}
\and F.~Boix Duran\orcit{0009-0000-6092-1256}\inst{\ref{inst:0049},\ref{inst:0048},\ref{inst:0054}}
\and A.~Bombrun\inst{\ref{inst:0234}}
\and D.~Bossini\orcit{0000-0002-9480-8400}\inst{\ref{inst:0204},\ref{inst:0034}}
\and S.~Bouquillon\inst{\ref{inst:0003}}
\and J.~Braine\orcit{0000-0003-1740-1284}\inst{\ref{inst:0045}}
\and L.~Bramante\inst{\ref{inst:0097}}
\and E.~Breedt\orcit{0000-0001-6180-3438}\inst{\ref{inst:0046}}
\and N.~Brouillet\orcit{0000-0002-3274-7024}\inst{\ref{inst:0045}}
\and B.~Bucciarelli\orcit{0000-0002-5303-0268}\inst{\ref{inst:0017},\ref{inst:0219}}
\and A.G.~Butkevich\orcit{0000-0002-4098-3588}\inst{\ref{inst:0017}}
\and R.~Buzzi\orcit{0000-0001-9389-5701}\inst{\ref{inst:0017}}
\and I.~Caballero\orcit{0000-0001-7675-7956}\inst{\ref{inst:0246}}
\and D.~Cabezas\inst{\ref{inst:0121}}
\and E.~Caffau\orcit{0000-0001-6011-6134}\inst{\ref{inst:0040}}
\and R.~Cancelliere\orcit{0000-0002-9120-3799}\inst{\ref{inst:0249}}
\and T.~Cantat-Gaudin\orcit{0000-0001-8726-2588}\inst{\ref{inst:0065}}
\and C.~Cantero Mitjans\orcit{0000-0003-2073-782X}\inst{\ref{inst:0047}}
\and D.~Capilla Guilarte\inst{\ref{inst:0046}}
\and R.~Carballo\orcit{0000-0001-7412-2498}\inst{\ref{inst:0253}}
\and M.I.~Carnerero\orcit{0000-0001-5843-5515}\inst{\ref{inst:0017}}
\and L.~Casamiquela\orcit{0000-0001-5238-8674}\inst{\ref{inst:0040}}
\and A.R.~Casey\orcit{0000-0003-0174-0564}\inst{\ref{inst:0256},\ref{inst:0257}}
\and M.~Castellani\orcit{0000-0002-7650-7428}\inst{\ref{inst:0024}}
\and A.~Castro-Ginard\orcit{0000-0002-9419-3725}\inst{\ref{inst:0054},\ref{inst:0048},\ref{inst:0049}}
\and V.~Cesare\orcit{0000-0003-1119-4237}\inst{\ref{inst:0262}}
\and S.~Chamarthi\inst{\ref{inst:0046}}
\and P.~Charlot\orcit{0000-0002-9142-716X}\inst{\ref{inst:0045}}
\and C.~Chaudet\orcit{0000-0003-2535-0202}\inst{\ref{inst:0099}}
\and L.~Chemin\orcit{0000-0002-3834-7937}\inst{\ref{inst:0266},\ref{inst:0154}}
\and A.~Chiavassa\orcit{0000-0003-3891-7554}\inst{\ref{inst:0001}}
\and N.~Chornay\orcit{0000-0002-8767-3907}\inst{\ref{inst:0099}}
\and D.~Chosson\orcit{0009-0009-2092-5514}\inst{\ref{inst:0039},\ref{inst:0040}}
\and M.~Chritin\inst{\ref{inst:0047}}
\and W.J.~Cooper\orcit{0000-0003-3501-8967}\inst{\ref{inst:0196},\ref{inst:0017}}
\and T.~Cornez\inst{\ref{inst:0028}}
\and A.~Couanon\inst{\ref{inst:0028}}
\and S.~Cowell\inst{\ref{inst:0046}}
\and N.~Cristi-Cambiaso\orcit{0009-0005-2053-1671}\inst{\ref{inst:0001},\ref{inst:0279}}
\and M.~Crosta\orcit{0000-0003-4369-3786}\inst{\ref{inst:0017},\ref{inst:0281}}
\and C.~Crowley\orcit{0000-0002-9391-9360}\inst{\ref{inst:0282}}
\and M.~Cruz Reyes\orcit{0000-0003-2443-173X}\inst{\ref{inst:0283}}
\and C.~Dafonte\orcit{0000-0003-4693-7555}\inst{\ref{inst:0130},\ref{inst:0131}}
\and M.~Dal Ponte\orcit{0000-0003-1056-2747}\inst{\ref{inst:0034}}
\and P.~de Laverny\orcit{0000-0002-2817-4104}\inst{\ref{inst:0001}}
\and R.~De March\orcit{0000-0003-0567-842X}\inst{\ref{inst:0097}}
\and G.~De Somma\orcit{0000-0002-5819-3461}\inst{\ref{inst:0289},\ref{inst:0290}}
\and R.~de Souza\orcit{0009-0007-7669-0254}\inst{\ref{inst:0291}}
\and A.~de Torres\inst{\ref{inst:0282}}
\and E.F.~del Peloso\inst{\ref{inst:0043}}
\and A.~Delgado\inst{\ref{inst:0129}}
\and J.-B.~Delisle\orcit{0000-0001-5844-9888}\inst{\ref{inst:0047}}
\and L.~Denglos\inst{\ref{inst:0015}}
\and T.E.~Dharmawardena\orcit{0000-0002-9583-5216}\inst{\ref{inst:0065},\ref{inst:0257},\ref{inst:0256}}
\and F.~Di Giacomo\orcit{0000-0002-9180-1019}\inst{\ref{inst:0034}}
\and C.~Diener\inst{\ref{inst:0046},\ref{inst:0302}}
\and E.~Distefano\orcit{0000-0002-2448-2513}\inst{\ref{inst:0149}}
\and C.~Dolding\orcit{0009-0003-7199-6108}\inst{\ref{inst:0068}}
\and I.~Dolgakov\orcit{0009-0009-8144-3789}\inst{\ref{inst:0025}}
\and K.~Dsilva\orcit{0000-0002-1476-9772}\inst{\ref{inst:0168},\ref{inst:0169}}
\and K.~El-Badry\orcit{0000-0002-6871-1752}\inst{\ref{inst:0308},\ref{inst:0065}}
\and H.~Enke\orcit{0000-0002-2366-8316}\inst{\ref{inst:0173}}
\and J.J.~Escribano\inst{\ref{inst:0061}}
\and P.~Esquej\inst{\ref{inst:0129}}
\and M.~Fabrizio\orcit{0000-0001-5829-111X}\inst{\ref{inst:0024},\ref{inst:0156}}
\and S.~Faes\orcit{0009-0005-3013-7774}\inst{\ref{inst:0039}}
\and S.~Faigler\orcit{0000-0002-8368-5724}\inst{\ref{inst:0316}}
\and M.~Fatovi\'{c}\orcit{0000-0003-1911-4326}\inst{\ref{inst:0317},\ref{inst:0318},\ref{inst:0289}}
\and G.~Fedorets\orcit{0000-0002-8418-4809}\inst{\ref{inst:0320}}
\and A.~Fernandez Centeno\inst{\ref{inst:0121}}
\and J.~Fern\'{a}ndez-Hern\'{a}ndez\inst{\ref{inst:0129}}
\and P.~Fernique\orcit{0000-0002-3304-2923}\inst{\ref{inst:0154}}
\and A.~Fienga\orcit{0000-0002-4755-7637}\inst{\ref{inst:0324},\ref{inst:0325}}
\and F.~Figueras\orcit{0000-0002-3393-0007}\inst{\ref{inst:0048},\ref{inst:0054},\ref{inst:0049}}
\and L.~Filipello\orcit{0009-0004-1059-5316}\inst{\ref{inst:0017},\ref{inst:0219}}
\and M.~Gai\orcit{0000-0001-9008-134X}\inst{\ref{inst:0017}}
\and N.~Gaillard\orcit{0009-0007-9914-4109}\inst{\ref{inst:0035},\ref{inst:0333}}
\and M.~Galinier\orcit{0000-0001-7920-0133}\inst{\ref{inst:0334}}
\and A.~Garcia-Serrano\orcit{0009-0001-7124-2766}\inst{\ref{inst:0049},\ref{inst:0048},\ref{inst:0054}}
\and A.~Garofalo\orcit{0000-0002-5907-0375}\inst{\ref{inst:0122}}
\and E.~Gerlach\orcit{0000-0002-9533-2168}\inst{\ref{inst:0025}}
\and R.~Geyer\orcit{0000-0001-6967-8707}\inst{\ref{inst:0025}}
\and P.~Giacobbe\orcit{0000-0001-7034-7024}\inst{\ref{inst:0017}}
\and G.~Gilmore\orcit{0000-0003-4632-0213}\inst{\ref{inst:0046},\ref{inst:0343}}
\and S.~Girona\orcit{0000-0002-1975-1918}\inst{\ref{inst:0344}}
\and G.~Giuffrida\orcit{0000-0002-8979-4614}\inst{\ref{inst:0024}}
\and A.~Gomboc\orcit{0000-0002-0908-914X}\inst{\ref{inst:0346}}
\and A.~Gomez\orcit{0000-0002-3796-3690}\inst{\ref{inst:0130}}
\and J.~Gonz\'{a}lez-N\'{u}\~{n}ez\orcit{0000-0001-5311-5555}\inst{\ref{inst:0121},\ref{inst:0349}}
\and E.~Gosset\inst{\ref{inst:0124}}
\and V.~Gregori Barrera\inst{\ref{inst:0049},\ref{inst:0048},\ref{inst:0054}}
\and B.~Grieger\orcit{0000-0002-9420-4295}\inst{\ref{inst:0153}}
\and R.~Guerra\orcit{0000-0002-9850-8982}\inst{\ref{inst:0035}}
\and R.~Guti\'{e}rrez-S\'{a}nchez\orcit{0009-0003-1500-4733}\inst{\ref{inst:0356}}
\and S.~Harnqvist\orcit{0000-0002-6315-5531}\inst{\ref{inst:0126}}
\and M.~Haywood\orcit{0000-0003-0434-0400}\inst{\ref{inst:0040}}
\and A.~Helmi\orcit{0000-0003-3937-7641}\inst{\ref{inst:0359}}
\and S.L.~Hidalgo\orcit{0000-0002-0002-9298}\inst{\ref{inst:0360},\ref{inst:0361}}
\and T.~Hilger\orcit{0000-0003-1646-0063}\inst{\ref{inst:0025}}
\and D.~Hobbs\orcit{0000-0002-2696-1366}\inst{\ref{inst:0052}}
\and C.~Hottier\orcit{0000-0002-3498-3944}\inst{\ref{inst:0039}}
\and H.E.~Huckle\inst{\ref{inst:0068}}
\and P.~Huijse\orcit{0000-0003-3541-1697}\inst{\ref{inst:0063},\ref{inst:0367}}
\and J.~Hurtado Moreno\inst{\ref{inst:0083},\ref{inst:0048},\ref{inst:0049}}
\and M.~Illingworth\inst{\ref{inst:0126}}
\and \'{O}.~Jim\'{e}nez-Arranz\orcit{0000-0001-7434-5165}\inst{\ref{inst:0052}}
\and A.~Jorissen\orcit{0000-0002-1883-4578}\inst{\ref{inst:0168},\ref{inst:0169}}
\and J.~Juaristi Campillo\inst{\ref{inst:0043}}
\and T.~Juhasz\inst{\ref{inst:0176}}
\and Z.~Kaczmarek\orcit{0009-0007-4089-5012}\inst{\ref{inst:0043}}
\and I.N.~Kallimanis\orcit{0009-0003-9842-7087}\inst{\ref{inst:0034},\ref{inst:0204}}
\and S.~Khanna\orcit{0000-0002-2604-4277}\inst{\ref{inst:0017}}
\and G.~Kordopatis\orcit{0000-0002-9035-3920}\inst{\ref{inst:0001}}
\and A.J.~Korn\orcit{0000-0002-3881-6756}\inst{\ref{inst:0093}}
\and \'{A}.~K\'{o}sp\'{a}l\orcit{0000-0001-7157-6275}\inst{\ref{inst:0176}}
\and Z.~Kostrzewa-Rutkowska\inst{\ref{inst:0033},\ref{inst:0133}}
\and K.~Kruszy\'{n}ska\orcit{0000-0002-2729-5369}\inst{\ref{inst:0386},\ref{inst:0387}}
\and S.~Lambert\orcit{0000-0001-6759-5502}\inst{\ref{inst:0388}}
\and A.F.~Lanza\orcit{0000-0001-5928-7251}\inst{\ref{inst:0149}}
\and C. F. P.~Laporte\inst{\ref{inst:0040},\ref{inst:0391}}
\and A.~Latorre\inst{\ref{inst:0048}}
\and J.-F.~Le Campion\inst{\ref{inst:0045}}
\and Y.~Lebreton\orcit{0000-0002-4834-2144}\inst{\ref{inst:0040},\ref{inst:0395}}
\and T.~Lebzelter\orcit{0000-0002-0702-7551}\inst{\ref{inst:0177}}
\and S.~Leccia\orcit{0000-0001-5685-6930}\inst{\ref{inst:0289}}
\and N.~Leclerc\orcit{0009-0001-5569-6098}\inst{\ref{inst:0039},\ref{inst:0040}}
\and I.~Lecoeur-Taibi\orcit{0000-0003-0029-8575}\inst{\ref{inst:0099}}
\and G.~Lecoutre\inst{\ref{inst:0165}}
\and S.~Liao\orcit{0000-0002-9346-0211}\inst{\ref{inst:0074},\ref{inst:0017},\ref{inst:0404}}
\and E.~Licata\orcit{0000-0002-5203-0135}\inst{\ref{inst:0017}}
\and T.A.~Lister\orcit{0000-0002-3818-7769}\inst{\ref{inst:0386}}
\and J.~L\'{o}pez-Miralles\orcit{0000-0002-6187-2713}\inst{\ref{inst:0246}}
\and C.~Loup\inst{\ref{inst:0154}}
\and M.~Madar\'{a}sz\orcit{0009-0005-4037-5506}\inst{\ref{inst:0176},\ref{inst:0410}}
\and L.~Mahy\orcit{0000-0003-0688-7987}\inst{\ref{inst:0013}}
\and K.~Makan\orcit{0000-0003-3157-1191}\inst{\ref{inst:0173}}
\and H.~Manche\inst{\ref{inst:0003}}
\and R.~Manick\orcit{0000-0001-7633-7038}\inst{\ref{inst:0039}}
\and R.G.~Mann\orcit{0000-0002-0194-325X}\inst{\ref{inst:0126}}
\and M.~Manteiga\orcit{0000-0002-7711-5581}\inst{\ref{inst:0130},\ref{inst:0131}}
\and C.P.~Marcellino\orcit{0009-0004-1508-1218}\inst{\ref{inst:0149}}
\and J.M.~Marchant\orcit{0000-0002-3678-3145}\inst{\ref{inst:0419}}
\and M.~Marconi\orcit{0000-0002-1330-2927}\inst{\ref{inst:0289}}
\and D.~Mar\'{i}n Pina\orcit{0000-0001-6482-1842}\inst{\ref{inst:0048},\ref{inst:0049},\ref{inst:0423}}
\and S.~Marinoni\orcit{0000-0001-7990-6849}\inst{\ref{inst:0024},\ref{inst:0156}}
\and D.J.~Marshall\orcit{0000-0003-3956-3524}\inst{\ref{inst:0426}}
\and J.~Mart\'{i}n Lozano\orcit{0009-0001-2435-6680}\inst{\ref{inst:0121}}
\and L.~Martin Polo\inst{\ref{inst:0121}}
\and J.M.~Mart\'{i}n-Fleitas\orcit{0000-0002-8594-569X}\inst{\ref{inst:0153}}
\and G.~Marton\orcit{0000-0002-1326-1686}\inst{\ref{inst:0176}}
\and C.~Mas\inst{\ref{inst:0047}}
\and D.~Mascarenhas\orcit{0000-0003-1574-4304}\inst{\ref{inst:0028}}
\and A.~Masip\orcit{0000-0003-1419-0020}\inst{\ref{inst:0083},\ref{inst:0048},\ref{inst:0049}}
\and S.~Massalkhi\orcit{0000-0002-7387-9787}\inst{\ref{inst:0436}}
\and T.~Mazeh\orcit{0000-0002-3569-3391}\inst{\ref{inst:0316}}
\and P.J.~McMillan\orcit{0000-0002-8861-2620}\inst{\ref{inst:0207}}
\and J.~Meichsner\orcit{0000-0002-9900-7864}\inst{\ref{inst:0025}}
\and J.~Merc\orcit{0000-0001-6355-2468}\inst{\ref{inst:0440},\ref{inst:0360}}
\and S.~Messina\orcit{0000-0002-2851-2468}\inst{\ref{inst:0149}}
\and Sz.~M\'{e}sz\'{a}ros\orcit{0000-0001-8237-5209}\inst{\ref{inst:0176},\ref{inst:0444}}
\and N.R.~Millar\inst{\ref{inst:0046}}
\and A.~Mints\orcit{0000-0002-8440-1455}\inst{\ref{inst:0173}}
\and D.~Mohamed\inst{\ref{inst:0447}}
\and A.~Mohandasan\orcit{0000-0001-5182-0330}\inst{\ref{inst:0165}}
\and D.~Molina\orcit{0000-0003-4814-0275}\inst{\ref{inst:0054},\ref{inst:0048},\ref{inst:0049}}
\and R.~Molinaro\orcit{0000-0003-3055-6002}\inst{\ref{inst:0289}}
\and L.~Moln\'{a}r\orcit{0000-0002-8159-1599}\inst{\ref{inst:0176},\ref{inst:0454}}
\and G.~Monari\orcit{0000-0002-6863-0661}\inst{\ref{inst:0154}}
\and M.~Mongui\'{o}\orcit{0000-0002-4519-6700}\inst{\ref{inst:0048},\ref{inst:0457}}
\and A.~Montero\inst{\ref{inst:0121}}
\and L.~Monti\orcit{0000-0002-2087-0535}\inst{\ref{inst:0122}}
\and S.~Moreira\orcit{0009-0008-5421-9979}\inst{\ref{inst:0157},\ref{inst:0158}}
\and D.~Morris\orcit{0000-0002-1952-6251}\inst{\ref{inst:0126}}
\and N.~Mowlavi\orcit{0000-0003-1578-6993}\inst{\ref{inst:0047}}
\and R.~Mudimadugula\inst{\ref{inst:0173}}
\and T.~Muraveva\orcit{0000-0002-0969-1915}\inst{\ref{inst:0122}}
\and C.~Murphy\inst{\ref{inst:0035}}
\and I.~Musella\orcit{0000-0001-5909-6615}\inst{\ref{inst:0289}}
\and Z.~Nagy\orcit{0000-0002-3632-1194}\inst{\ref{inst:0176}}
\and N.~Nardetto\orcit{0000-0002-7399-0231}\inst{\ref{inst:0001}}
\and C.~Navarrete\orcit{0000-0002-4777-9934}\inst{\ref{inst:0001},\ref{inst:0471}}
\and B.~O'Brien\orcit{0009-0004-2026-9952}\inst{\ref{inst:0126}}
\and A.~Ogden\inst{\ref{inst:0046}}
\and J.~Oliveira\inst{\ref{inst:0246}}
\and O.~Orenstein\orcit{0009-0008-5052-6226}\inst{\ref{inst:0316},\ref{inst:0476}}
\and I.~Ortiz de Landaluce\orcit{0000-0003-4899-1184}\inst{\ref{inst:0061}}
\and C.~Pagani\orcit{0000-0001-5477-4720}\inst{\ref{inst:0207}}
\and I.~Pagano\orcit{0000-0001-9573-4928}\inst{\ref{inst:0149}}
\and J.~Palacios Calatayud\inst{\ref{inst:0121}}
\and L.~Palaversa\orcit{0000-0003-3710-0331}\inst{\ref{inst:0318}}
\and P.A.~Palicio\orcit{0000-0002-7432-8709}\inst{\ref{inst:0001},\ref{inst:0360},\ref{inst:0361}}
\and L.~Pallas-Quintela\orcit{0000-0001-9296-3100}\inst{\ref{inst:0130},\ref{inst:0131}}
\and M.~Pawlak\orcit{0000-0002-5632-9433}\inst{\ref{inst:0052}}
\and S.~Payne-Wardenaar\inst{\ref{inst:0043}}
\and S.~Pearson\inst{\ref{inst:0033}}
\and A.~Penttil\"{a}\orcit{0000-0001-7403-1721}\inst{\ref{inst:0008}}
\and X.~P\'{e}rez-Couto\orcit{0000-0001-5797-252X}\inst{\ref{inst:0130},\ref{inst:0131}}
\and S.~Perina\orcit{0000-0001-6189-3883}\inst{\ref{inst:0017}}
\and J.~Phillips\inst{\ref{inst:0046}}
\and M.~Pinamonti\orcit{0000-0002-4445-1845}\inst{\ref{inst:0017}}
\and F.-X.~Pineau\orcit{0000-0002-2335-4499}\inst{\ref{inst:0154}}
\and E.~Plachy\orcit{0000-0002-5481-3352}\inst{\ref{inst:0176}}
\and G.~Plum\inst{\ref{inst:0498}}
\and E.~Poggio\orcit{0000-0003-3793-8505}\inst{\ref{inst:0017}}
\and D.~Pourbaix$^\dagger$\orcit{0000-0002-3020-1837}\inst{\ref{inst:0168},\ref{inst:0501}}
\and A.~Pr\v{s}a\orcit{0000-0002-1913-0281}\inst{\ref{inst:0502}}
\and L.~Pulone\orcit{0000-0002-5285-998X}\inst{\ref{inst:0024}}
\and M.~Rainer\orcit{0000-0002-8786-2572}\inst{\ref{inst:0504}}
\and C.M.~Raiteri\orcit{0000-0003-1784-2784}\inst{\ref{inst:0017}}
\and P.~Ramos\orcit{0000-0002-5080-7027}\inst{\ref{inst:0506},\ref{inst:0048},\ref{inst:0049}}
\and M.~Ramos-Lerate\orcit{0009-0005-4677-8031}\inst{\ref{inst:0061}}
\and M.~Ratajczak\orcit{0000-0002-3218-2684}\inst{\ref{inst:0387}}
\and P.~Re Fiorentin\orcit{0000-0002-4995-0475}\inst{\ref{inst:0017}}
\and C.~Reyl\'{e}\orcit{0000-0003-2258-2403}\inst{\ref{inst:0165}}
\and L.~Rimoldini\orcit{0000-0002-0306-585X}\inst{\ref{inst:0099}}
\and C.~Rios Diaz\inst{\ref{inst:0129}}
\and V.~Ripepi\orcit{0000-0003-1801-426X}\inst{\ref{inst:0289}}
\and A.~Riva\orcit{0000-0002-6928-8589}\inst{\ref{inst:0017}}
\and H.-W.~Rix\orcit{0000-0003-4996-9069}\inst{\ref{inst:0065}}
\and G.~Rixon\orcit{0000-0003-4399-6568}\inst{\ref{inst:0046}}
\and N.~Robichon\orcit{0000-0003-4545-7517}\inst{\ref{inst:0040}}
\and C.~Robin\inst{\ref{inst:0028}}
\and M.~Romero-G\'{o}mez\orcit{0000-0003-3936-1025}\inst{\ref{inst:0048},\ref{inst:0054},\ref{inst:0049}}
\and N.~Rowell\orcit{0000-0003-3809-1895}\inst{\ref{inst:0126}}
\and D.~Ruz Mieres\orcit{0000-0002-9455-157X}\inst{\ref{inst:0046}}
\and K.A.~Rybicki\orcit{0000-0002-9326-9329}\inst{\ref{inst:0387}}
\and G.~Sadowski\orcit{0000-0002-3411-1003}\inst{\ref{inst:0168},\ref{inst:0169}}
\and A.~S\'{a}ez N\'{u}\~{n}ez\orcit{0009-0001-6078-0868}\inst{\ref{inst:0049},\ref{inst:0048},\ref{inst:0054}}
\and A.~Sagrist\`{a} Sell\'{e}s\orcit{0000-0001-6191-2028}\inst{\ref{inst:0043}}
\and L.~Sairam\orcit{0000-0001-8102-3033}\inst{\ref{inst:0046}}
\and J.~Saiz Santos\inst{\ref{inst:0129}}
\and V.~Sanchez Gimenez\orcit{0000-0003-1797-3557}\inst{\ref{inst:0049},\ref{inst:0048},\ref{inst:0054}}
\and N.~Sanna\orcit{0000-0001-9275-9492}\inst{\ref{inst:0002}}
\and T.~Santana-Ros\orcit{0000-0002-0143-9440}\inst{\ref{inst:0539},\ref{inst:0048}}
\and M.~Sarasso\orcit{0000-0001-5121-0727}\inst{\ref{inst:0017}}
\and M.~Sch\"{o}lch\orcit{0009-0001-3227-2145}\inst{\ref{inst:0048},\ref{inst:0054},\ref{inst:0049}}
\and M.~Schultheis\orcit{0000-0002-6590-1657}\inst{\ref{inst:0001}}
\and E.~Sciacca\orcit{0000-0002-5574-2787}\inst{\ref{inst:0149}}
\and D.~S\'{e}gransan\orcit{0000-0003-2355-8034}\inst{\ref{inst:0047}}
\and M.~Semczuk\orcit{0000-0002-8191-8918}\inst{\ref{inst:0048},\ref{inst:0054},\ref{inst:0049}}
\and E.~Serpell\orcit{0009-0005-2537-1793}\inst{\ref{inst:0551}}
\and S.~Shahaf\orcit{0000-0001-9298-8068}\inst{\ref{inst:0552}}
\and A.~Siebert\orcit{0000-0001-8059-2840}\inst{\ref{inst:0154},\ref{inst:0554}}
\and E.~Slezak\inst{\ref{inst:0001}}
\and R.L.~Smart\orcit{0000-0002-4424-4766}\inst{\ref{inst:0017},\ref{inst:0196}}
\and O.N.~Snaith\orcit{0000-0003-1414-1296}\inst{\ref{inst:0498},\ref{inst:0559},\ref{inst:0560}}
\and E.~Solano\orcit{0000-0003-1885-5130}\inst{\ref{inst:0356}}
\and T.~Soler-Terricabras\orcit{0009-0004-1989-9754}\inst{\ref{inst:0048},\ref{inst:0054},\ref{inst:0049}}
\and F.~Solitro\inst{\ref{inst:0097}}
\and D.~Souami\orcit{0000-0003-4058-0815}\inst{\ref{inst:0040},\ref{inst:0567}}
\and L.A.~Squillante\orcit{0009-0007-6460-9279}\inst{\ref{inst:0097}}
\and I.A.~Steele\orcit{0000-0001-8397-5759}\inst{\ref{inst:0419}}
\and H.~Steidelm\"{u}ller\inst{\ref{inst:0025}}
\and M.~Stuhlinger\inst{\ref{inst:0121}}
\and L.~Szabados\orcit{0000-0002-2046-4131}\inst{\ref{inst:0176}}
\and M.~Szil\'{a}gyi\orcit{0000-0002-3648-433X}\inst{\ref{inst:0176}}
\and F.~Taris\inst{\ref{inst:0003}}
\and M.B.~Taylor\orcit{0000-0002-4209-1479}\inst{\ref{inst:0575}}
\and R.~Teixeira\orcit{0000-0002-6806-6626}\inst{\ref{inst:0291}}
\and T.~Tepper-Garcia\orcit{0000-0002-1081-883X}\inst{\ref{inst:0228}}
\and L.~Tolomei\orcit{0000-0002-3541-3230}\inst{\ref{inst:0097}}
\and N.~Tonello\orcit{0000-0003-0550-1667}\inst{\ref{inst:0344}}
\and F.~Torra\orcit{0000-0002-8429-299X}\inst{\ref{inst:0129},\ref{inst:0048},\ref{inst:0049}}
\and G.~Torralba Elipe\orcit{0000-0001-8738-194X}\inst{\ref{inst:0130},\ref{inst:0584},\ref{inst:0131}}
\and M.~Trabucchi\orcit{0000-0002-1429-2388}\inst{\ref{inst:0204},\ref{inst:0034},\ref{inst:0047}}
\and E.~Trentin\orcit{0000-0002-3899-566X}\inst{\ref{inst:0289}}
\and M.~Tsantaki\orcit{0000-0002-0552-2313}\inst{\ref{inst:0002}}
\and C.~Turon\orcit{0000-0003-1236-5157}\inst{\ref{inst:0040}}
\and A.~Ulla\orcit{0000-0001-6424-5005}\inst{\ref{inst:0592},\ref{inst:0593}}
\and N.~Unger\orcit{0000-0003-3993-7127}\inst{\ref{inst:0047}}
\and M.~van Leeuwen\orcit{0000-0001-9698-2392}\inst{\ref{inst:0046}}
\and O.~Vanel\orcit{0000-0002-7898-0454}\inst{\ref{inst:0039},\ref{inst:0040}}
\and A.~Vecchiato\orcit{0000-0003-1399-5556}\inst{\ref{inst:0017}}
\and M.~Dirk\orcit{0009-0000-5181-7924}\inst{\ref{inst:0599},\ref{inst:0017}}
\and D.~Vicente\orcit{0000-0002-1584-1182}\inst{\ref{inst:0344}}
\and E.~Villar\orcit{0009-0004-9526-4224}\inst{\ref{inst:0133},\ref{inst:0048},\ref{inst:0049}}
\and S.~Voutsinas\inst{\ref{inst:0126}}
\and M.~Weiler\inst{\ref{inst:0049},\ref{inst:0048},\ref{inst:0054}}
\and M.~Wicker\orcit{0009-0006-7642-0943}\inst{\ref{inst:0387}}
\and \L{}.~Wyrzykowski\orcit{0000-0002-9658-6151}\inst{\ref{inst:0387},\ref{inst:0611}}
\and A.~Yoldas\inst{\ref{inst:0046}}
\and J.~Zorec\orcit{0000-0003-1257-6915}\inst{\ref{inst:0613}}
\and S.~Zucker\orcit{0000-0003-3173-3138}\inst{\ref{inst:0614},\ref{inst:0316}}
\and A.~\v{Z}upi\'{c}\orcit{0009-0002-0811-2931}\inst{\ref{inst:0130},\ref{inst:0131}}
}
\institute{
Universit\'{e} C\^{o}te d'Azur, Observatoire de la C\^{o}te d'Azur, CNRS, Laboratoire Lagrange, Bd de l'Observatoire, CS 34229, 06304 Nice Cedex 4, France\label{inst:0001}
\and INAF - Osservatorio Astrofisico di Arcetri, Largo Enrico Fermi 5, 50125 Firenze, Italy\label{inst:0002}
\and LTE, Observatoire de Paris, Universit\'{e} PSL, Sorbonne Universit\'{e}, Universit\'{e} de Lille, LNE, CNRS, 61 avenue de l'Observatoire, Paris, 75014, France\label{inst:0003}
\and Harvard-Smithsonian Center for Astrophysics, 60 Garden St., MS 15, Cambridge, MA 02138, USA\label{inst:0007}
\and Department of Physics, University of Helsinki, P.O. Box 64, 00014 Helsinki, Finland\label{inst:0008}
\and Asteroid Engineering Laboratory, Lule\aa{} University of Technology, Box 848, 981 28 Kiruna, Sweden\label{inst:0009}
\and Finnish Geospatial Research Institute FGI, Vuorimiehentie 5, 02150 Espoo, Finland\label{inst:0012}
\and Royal Observatory of Belgium, Ringlaan 3, 1180 Brussels, Belgium\label{inst:0013}
\and CNES Centre Spatial de Toulouse, 18 avenue Edouard Belin, 31401 Toulouse Cedex 9, France\label{inst:0015}
\and INAF - Osservatorio Astrofisico di Torino, via Osservatorio 20, 10025 Pino Torinese (TO), Italy\label{inst:0017}
\and Telespazio for CNES Centre Spatial de Toulouse, 18 avenue Edouard Belin, 31401 Toulouse Cedex 9, France\label{inst:0022}
\and INAF - Osservatorio Astronomico di Roma, Via Frascati 33, 00078 Monte Porzio Catone (Roma), Italy\label{inst:0024}
\and Lohrmann Observatory, Technische Universit\"{a}t Dresden, Mommsenstra{\ss}e 13, 01062 Dresden, Germany\label{inst:0025}
\and Thales Services for CNES Centre Spatial de Toulouse, 18 avenue Edouard Belin, 31401 Toulouse Cedex 9, France\label{inst:0028}
\and Department of Systems Innovation, University of Tokyo, Tokyo, 113-8656, Japan\label{inst:0031}
\and Leiden Observatory, Leiden University, Einsteinweg 55, 2333 CC Leiden, The Netherlands\label{inst:0033}
\and INAF - Osservatorio astronomico di Padova, Vicolo Osservatorio 5, 35122 Padova, Italy\label{inst:0034}
\and European Space Agency (ESA), European Space Astronomy Centre (ESAC), Camino bajo del Castillo, s/n, 28692 Villanueva de la Ca\~{n}ada, 28692 Madrid, Spain\label{inst:0035}
\and European Space Agency (ESA), European Space Research and Technology Centre (ESTEC), Keplerlaan 1, 2201AZ Noordwijk, The Netherlands\label{inst:0036}
\and Department of Theoretical Physics and Astrophysics, Faculty of Science, Masaryk University, Kotl\'{a}\v{r}sk\'{a} 2, 611 37 Brno, Czechia\label{inst:0037}
\and UNIDIA, Observatoire de Paris, Universit\'{e} PSL, CNRS, 5 Place Jules Janssen, 92190 Meudon, France\label{inst:0039}
\and LIRA, Observatoire de Paris, Universit\'{e} PSL, Sorbonne Universit\'{e}, Universit\'{e} Paris Cit\'{e}, CY Cergy Paris Universit\'{e}, CNRS, 5 Place Jules Janssen, 92190 Meudon, France\label{inst:0040}
\and Univ. Grenoble Alpes, CNRS, IPAG, 38000 Grenoble, France\label{inst:0041}
\and Astronomisches Rechen-Institut, Zentrum f\"{u}r Astronomie der Universit\"{a}t Heidelberg, M\"{o}nchhofstr. 12-14, 69120 Heidelberg, Germany\label{inst:0043}
\and Laboratoire d'astrophysique de Bordeaux, Univ. Bordeaux, CNRS, B18N, all{\'e}e Geoffroy Saint-Hilaire, 33615 Pessac, France\label{inst:0045}
\and Institute of Astronomy, University of Cambridge, Madingley Road, Cambridge CB3 0HA, United Kingdom\label{inst:0046}
\and Department of Astronomy, University of Geneva, Chemin Pegasi 51, 1290 Versoix, Switzerland\label{inst:0047}
\and Institut de Ci\`{e}ncies del Cosmos (ICCUB), Universitat  de  Barcelona  (UB), Mart\'{i} i  Franqu\`{e}s  1, 08028 Barcelona, Spain\label{inst:0048}
\and Institut d'Estudis Espacials de Catalunya (IEEC), c. Esteve Terradas 1, 08860 Castelldefels (Barcelona), Spain\label{inst:0049}
\and Institut d'Estudis Catalans (IEC), c. del Carme 47, 08001 Barcelona, Spain\label{inst:0050}
\and Lund Observatory, Division of Astrophysics, Department of Physics, Lund University, Box 118, 22100 Lund, Sweden\label{inst:0052}
\and Departament de F\'{i}sica Qu\`{a}ntica i Astrof\'{i}sica (FQA), Universitat de Barcelona (UB), c. Mart\'{i} i Franqu\`{e}s 1, 08028 Barcelona, Spain\label{inst:0054}
\and Nicolaus Copernicus Astronomical Center, Polish Academy of Sciences, ul. Bartycka 18, 00-716 Warsaw, Poland\label{inst:0059}
\and Telespazio UK S.L. for European Space Agency (ESA), European Space Astronomy Centre (ESAC), Camino bajo del Castillo, s/n, 28692 Villanueva de la Ca\~{n}ada, 28692 Madrid, Spain\label{inst:0061}
\and Institute of Astronomy, KU Leuven, Celestijnenlaan 200D, 3001 Leuven, Belgium\label{inst:0063}
\and Department of Astrophysics/IMAPP, Radboud University, P.O.Box 9010, 6500 GL Nijmegen, The Netherlands\label{inst:0064}
\and Max Planck Institute for Astronomy, K\"{o}nigstuhl 17, 69117 Heidelberg, Germany\label{inst:0065}
\and Mullard Space Science Laboratory, University College London, Holmbury St Mary, Dorking, Surrey RH5 6NT, United Kingdom\label{inst:0068}
\and European Space Agency (ESA, retired), European Space Research and Technology Centre (ESTEC), Keplerlaan 1, 2201AZ Noordwijk, The Netherlands\label{inst:0071}
\and Shanghai Astronomical Observatory, Chinese Academy of Sciences, 80 Nandan Road, Shanghai 200030, People's Republic of China\label{inst:0074}
\and Deutsches Zentrum f\"{u}r Astrophysik, Postplatz 1, 02826 G\"{o}rlitz, Germany\label{inst:0080}
\and DAPCOM Data Services, Vilabella, 5-7, 08500 Vic, Barcelona, Spain\label{inst:0083}
\and Observational Astrophysics, Division of Astronomy and Space Physics, Department of Physics and Astronomy, Uppsala University, Box 524, 751 20 Uppsala, Sweden\label{inst:0093}
\and ALTEC S.p.a, Corso Marche, 79,10146 Torino, Italy\label{inst:0097}
\and Sednai S\`{a}rl, Geneva, Switzerland\label{inst:0098}
\and Department of Astronomy, University of Geneva, Chemin d'Ecogia 16, 1290 Versoix, Switzerland\label{inst:0099}
\and Gaia DPAC Project Office, ESAC, Camino bajo del Castillo, s/n, Urbanizaci\'{o}n Villafranca del Castillo, Villanueva de la Ca\~{n}ada, 28692 Madrid, Spain\label{inst:0105}
\and Serco Gesti\'{o}n de Negocios for European Space Agency (ESA), European Space Astronomy Centre (ESAC), Camino bajo del Castillo, s/n, 28692 Villanueva de la Ca\~{n}ada, 28692 Madrid, Spain\label{inst:0121}
\and INAF - Osservatorio di Astrofisica e Scienza dello Spazio di Bologna, via Piero Gobetti 93/3, 40129 Bologna, Italy\label{inst:0122}
\and CRAAG - Centre de Recherche en Astronomie, Astrophysique et G\'{e}ophysique, Route de l'Observatoire Bp 63 Bouzareah 16340 Algiers, Algeria\label{inst:0123}
\and Institut d'Astrophysique et de G\'{e}ophysique, Universit\'{e} de Li\`{e}ge, 19c, All\'{e}e du 6 Ao\^{u}t, B-4000 Li\`{e}ge, Belgium\label{inst:0124}
\and Research Center in Applied Mathematics, CRMA. Sidi Abdellah Scientific and Technological Hub, Algeria\label{inst:0125}
\and Institute for Astronomy, University of Edinburgh, Royal Observatory, Blackford Hill, Edinburgh EH9 3HJ, United Kingdom\label{inst:0126}
\and Starion for European Space Agency (ESA), European Space Astronomy Centre (ESAC), Camino bajo del Castillo, s/n, 28692 Villanueva de la Ca\~{n}ada, 28692 Madrid, Spain\label{inst:0129}
\and Universidade da Coru\~{n}a (UDC), Department of Computer Science and Information Technologies, Campus de Elvi\~{n}a s/n, 15071, A Coru\~{n}a, Galicia, Spain\label{inst:0130}
\and CIGUS CITIC, Centre for Information and Communications Technologies Research, Universidade da Coru\~{n}a, Campus de Elvi\~{n}a s/n, 15071 A Coru\~{n}a, Galicia, Spain\label{inst:0131}
\and ATG Europe for European Space Agency (ESA), European Space Astronomy Centre (ESAC), Camino bajo del Castillo, s/n, 28692 Villanueva de la Ca\~{n}ada, 28692 Madrid, Spain\label{inst:0133}
\and Department of Physics, Section of Astrophysics, Astronomy and Mechanics, National and Kapodistrian University of Athens, University Campus Zografos, GR 15784, Athens, Greece\label{inst:0139}
\and Donald Bren School of Information and Computer Sciences, University of California, Irvine, CA 92697, USA\label{inst:0147}
\and Instituto de Astrof\'{i}sica e Ci\^{e}ncias do Espa\c{c}o, Faculdade de Ci\^{e}ncias, Universidade de Lisboa, Campo Grande, 1749-016 Lisboa, Portugal\label{inst:0148}
\and INAF - Osservatorio Astrofisico di Catania, via S. Sofia 78, 95123 Catania, Italy\label{inst:0149}
\and Dipartimento di Fisica e Astronomia "Ettore Majorana", Universit\`{a} di Catania, Via S. Sofia 64, 95123 Catania, Italy\label{inst:0150}
\and Aurora Technology for European Space Agency (ESA), European Space Astronomy Centre (ESAC), Camino bajo del Castillo, s/n, 28692 Villanueva de la Ca\~{n}ada, 28692 Madrid, Spain\label{inst:0153}
\and Universit\'{e} de Strasbourg, CNRS, Observatoire astronomique de Strasbourg, UMR 7550,  11 rue de l'Universit\'{e}, 67000 Strasbourg, France\label{inst:0154}
\and Space Science Data Center - ASI, Via del Politecnico SNC, 00133 Roma, Italy\label{inst:0156}
\and Universidade de Lisboa - Faculdade de Ci\^{e}ncias, Campo Grande, 1749-016 Lisboa, Portugal\label{inst:0157}
\and LIP, Laboratory for Instrumentation and Experimental Particle Physics, Av. Prof. Gama Pinto 2, Lisbon 1649-003, Portugal\label{inst:0158}
\and Universit\'{e} Marie et Louis Pasteur, CNRS, Observatoire des Sciences de l’Univers THETA Franche-Comt\'{e} Bourgogne, Institut UTINAM, Observatoire de Besan\c{c}on, BP~1615, 25010 Besan\c{c}on Cedex, France\label{inst:0165}
\and HE Space Operations BV for European Space Agency (ESA), European Space Research and Technology Centre (ESTEC), Keplerlaan 1, 2201AZ Noordwijk, The Netherlands\label{inst:0166}
\and Dpto. de Inteligencia Artificial, UNED, c/ Juan del Rosal 16, 28040 Madrid, Spain\label{inst:0167}
\and Institut d'Astronomie et d'Astrophysique, Universit\'{e} Libre de Bruxelles CP 226, Avenue Franklin Roosevelt 50, 1050 Brussels, Belgium\label{inst:0168}
\and Brussels Laboratory of the Universe (BLU-ULB), Universit\'{e} libre de Bruxelles, Brussels, Belgium\label{inst:0169}
\and Aurora Technology for European Space Agency (ESA), European Space Astronomy Centre (ESAC), Camino bajo del Castillo, s/n, 28692 Villanueva de la Ca\~{n}ada, 28692 Madrid, Spain\label{inst:0172}
\and Leibniz Institute for Astrophysics Potsdam (AIP), An der Sternwarte 16, 14482 Potsdam, Germany\label{inst:0173}
\and Institute of Astronomy and Physics, Inner Mongolia University, Hohhot 010021, People's Republic of China\label{inst:0174}
\and Konkoly Observatory, HUN-REN Research Centre for Astronomy and Earth Sciences, MTA Centre of Excellence, H-1121, Konkoly Thege Mikl\'os \'ut 15-17, Budapest, Hungary\label{inst:0176}
\and University of Vienna, Department of Astrophysics, T\"{u}rkenschanzstra{\ss}e 17, A1180 Vienna, Austria\label{inst:0177}
\and Universidad Complutense de Madrid, Av. Complutense, s/n, Moncloa - Aravaca, 28040 Madrid, Spain\label{inst:0178}
\and Main Astronomical Observatory, National  Academy of Sciences of Ukraine, 27 Akademika Zabolotnoho St, 03143 Kyiv, Ukraine\label{inst:0181}
\and Institute of Astronomy, V.N.Karazin Kharkiv National University, Svobody sq. 4, 61022, Kharkiv, Ukraine\label{inst:0182}
\and CENTRA - Centro de Astrof\'{i}sica e Gravita\c{c}\~{a}o, IST, Universidade de Lisboa, 1049-001 Lisboa, Portugal\label{inst:0186}
\and Institut f\"ur Astrophysik und Geophysik, Georg-August-Universit\"at G\"ottingen, Friedrich-Hund-Platz 1, 37077 G\"ottingen, Germany\label{inst:0191}
\and Centre for Astrophysics Research, University of Hertfordshire, College Lane, AL10 9AB, Hatfield, United Kingdom\label{inst:0196}
\and Department of Physics and Astronomy G. Galilei, University of Padova, Vicolo dell'Osservatorio 3, 35122, Padova, Italy\label{inst:0204}
\and School of Physics and Astronomy, University of Leicester, University Road, Leicester LE1 7RH, United Kingdom\label{inst:0207}
\and Astrophysics Group, Cavendish Laboratory, University of Cambridge, JJ Thomson Avenue, Cambridge CB3 0HE, United Kingdom\label{inst:0211}
\and Department of Physics, Bar-Ilan University, Ramat Gan 5290002, Israel\label{inst:0212}
\and University of Turin, Department of Physics, Via Pietro Giuria 1, 10125 Torino, Italy\label{inst:0219}
\and University of Maryland, College Park, MD, USA\label{inst:0225}
\and EURIX S.r.l., Corso Vittorio Emanuele II 61, 10128, Torino, Italy\label{inst:0226}
\and Institute of Physics, Ecole Polytechnique F\'ed\'erale de Lausanne (EPFL), Observatoire de Sauverny, 1290 Versoix, Switzerland\label{inst:0227}
\and Sydney Institute for Astronomy, School of Physics, University of Sydney, NSW 2006, Australia\label{inst:0228}
\and bombrunbecker GmbH, Bergstr. 6, 69120 Heidelberg, Germany\label{inst:0234}
\and SSC Space for European Space Agency (ESA), European Space Astronomy Centre (ESAC), Camino bajo del Castillo, s/n, 28692 Villanueva de la Ca\~{n}ada, 28692 Madrid, Spain\label{inst:0246}
\and University of Turin, Department of Computer Sciences, Corso Svizzera 185, 10149 Torino, Italy\label{inst:0249}
\and Dpto. de Matem\'{a}tica Aplicada y Ciencias de la Computaci\'{o}n, Univ. de Cantabria, ETS Ingenieros de Caminos, Canales y Puertos, Avda. de los Castros s/n, 39005 Santander, Spain\label{inst:0253}
\and Monash University, 10 College Walk, Monash University, Clayton, VIC 3800, Australia\label{inst:0256}
\and Center for Computational Astrophysics, Flatiron Institute, 162 Fifth Ave, New York, NY 10010, USA\label{inst:0257}
\and IRA, Medicina Radio Astronomical Station, INAF, Via Fiorentina 3513, 40059, Medicina (BO), Italy\label{inst:0262}
\and Universidad Andres Bello, Facultad de Ciencias Exactas, Departamento de Ciencias F\'{\i}sicas - Instituto de Astrof\'{\i}sica, Fernandez Concha 700, Las Condes, Santiago, Chile\label{inst:0266}
\and Centre d’Etudes et de Recherche de Grasse (CERGA), ACRI-ST, Avenue Nicolas Copernic, Grasse, 06130, Provence-Alpes-C\^{o}te-d’Azur, France\label{inst:0279}
\and University of Turin, Mathematical Department "G.Peano", Via Carlo Alberto 10, 10123 Torino, Italy\label{inst:0281}
\and HE Space Operations BV for European Space Agency (ESA), European Space Astronomy Centre (ESAC), Camino bajo del Castillo, s/n, 28692 Villanueva de la Ca\~{n}ada, 28692 Madrid, Spain\label{inst:0282}
\and Department of Physics and Astronomy, Johns Hopkins University, Baltimore, MD 21218, USA\label{inst:0283}
\and INAF - Osservatorio Astronomico di Capodimonte, Via Moiariello 16, 80131, Napoli, Italy\label{inst:0289}
\and Istituto Nazionale di Fisica Nucleare (INFN) -- Sezione di Napoli, Complesso Universitario di Monte Sant'Angelo, Edificio G, Via Cinthia, 80126 Napoli, Italy\label{inst:0290}
\and Instituto de Astronomia, Geof\`{i}sica e Ci\^{e}ncias Atmosf\'{e}ricas, Universidade de S\~{a}o Paulo, Rua do Mat\~{a}o, 1226, Cidade Universitaria, 05508-900 S\~{a}o Paulo, SP, Brazil\label{inst:0291}
\and State Secretariat for Education, Research and Innovation (SERI), Switzerland\label{inst:0302}
\and Department of Astronomy, California Institute of Technology, 1200 E. California Blvd., Pasadena, CA 91125, USA\label{inst:0308}
\and School of Physics and Astronomy, Tel Aviv University, Tel Aviv 6997801, Israel\label{inst:0316}
\and Dipartimento di Fisica "Ettore Pancini'', Universit\`{a} di Napoli Federico II, Via Cintia 80126, Naples, Italy\label{inst:0317}
\and Ru{\dj}er Bo\v{s}kovi\'{c} Institute, Bijeni\v{c}ka cesta 54, 10000 Zagreb, Croatia\label{inst:0318}
\and Finnish Centre for Astronomy with ESO, University of Turku, FI-20014 Turku, Finland\label{inst:0320}
\and Universit\'{e} C\^{o}te d'Azur, Observatoire de la C\^{o}te d'Azur, CNRS, Laboratoire G\'{e}oazur, Bd de l'Observatoire, CS 34229, 06304 Nice Cedex 4, France\label{inst:0324}
\and IMCCE, Observatoire de Paris, Universit\'{e} PSL, CNRS, Sorbonne Universit{\'e}, Univ. Lille, 77 av. Denfert-Rochereau, 75014 Paris, France\label{inst:0325}
\and Forest, Nature and Landscape Unit, KU Leuven, Celestijnenlaan 200E, 3001 Leuven-Heverlee, Belgium\label{inst:0333}
\and Istituto di Astrofisica e Planetologia Spaziali, Istituto Nazionale di Astrofisica, via del Fosso del Cavaliere, 100, Rome, Italy\label{inst:0334}
\and Institute of Astrophysics, FORTH, Crete, Greece\label{inst:0343}
\and Barcelona Supercomputing Center (BSC), Pla\c{c}a Eusebi G\"{u}ell 1-3, 08034-Barcelona, Spain\label{inst:0344}
\and Center for Astrophysics and Cosmology, University of Nova Gorica, Vipavska 13, 5000 Nova Gorica, Slovenia\label{inst:0346}
\and Escola de Enxe\~{n}ar\'{i}a de Telecomunicaci\'{o}n, Universidade de Vigo, Campus Lagoas-Marcosende, 36310 Vigo, Galicia, Spain\label{inst:0349}
\and Departamento de Astrof\'{i}sica, Centro de Astrobiolog\'{i}a (CSIC-INTA), ESA-ESAC. Camino Bajo del Castillo s/n. 28692 Villanueva de la Ca\~{n}ada, Madrid, Spain\label{inst:0356}
\and Kapteyn Astronomical Institute, University of Groningen, Landleven 12, 9747 AD Groningen, The Netherlands\label{inst:0359}
\and IAC - Instituto de Astrofisica de Canarias, Via L\'{a}ctea s/n, 38200 La Laguna S.C., Tenerife, Spain\label{inst:0360}
\and Department of Astrophysics, University of La Laguna, Via L\'{a}ctea s/n, 38200 La Laguna S.C., Tenerife, Spain\label{inst:0361}
\and Millennium Institute of Astrophysics, Nuncio Monse\~{n}or Sotero Sanz 100, Of. 104, Providencia, Santiago, Chile\label{inst:0367}
\and Las Cumbres Observatory, 6740 Cortona Drive Suite 102, Goleta, CA 93117, USA\label{inst:0386}
\and Astronomical Observatory, University of Warsaw, Al. Ujazdowskie 4, 00-478 Warszawa, Poland\label{inst:0387}
\and SYRTE, Observatoire de Paris, Universit\'{e} PSL, CNRS, Sorbonne Universit\'{e}, LNE, 61 avenue de l'Observatoire 75014 Paris, France\label{inst:0388}
\and Kavli IPMU (WPI), UTIAS, The University of Tokyo, Kashiwa, Chiba 277-8583, Japan\label{inst:0391}
\and Universit\'{e} Rennes, CNRS, IPR (Institut de Physique de Rennes) - UMR 6251, 35000 Rennes, France\label{inst:0395}
\and University of Chinese Academy of Sciences, No.19(A) Yuquan Road, Shijingshan District, Beijing 100049, People's Republic of China\label{inst:0404}
\and Department of Experimental Physics, Institute of Physics, University of Szeged, D\'{o}m t\'{e}r 9, 6720 Szeged, Hungary\label{inst:0410}
\and Astrophysics Research Institute, Liverpool John Moores University, 146 Brownlow Hill, Liverpool L3 5RF, United Kingdom\label{inst:0419}
\and Institut f\"{u}r Theoretische Astrophysik, Zentrum f\"{u}r Astronomie der Universit\"{a}t Heidelberg, M\"{o}nchhofstr. 12-14, 69120 Heidelberg, Germany\label{inst:0423}
\and Institut de Recherche en Astrophysique et Plan\'{e}tologie (IRAP), CNRS, CNES, Universit\'{e} de Toulouse, France\label{inst:0426}
\and Quasar Science Resources, S.L. for European Space Agency (ESA), European Space Astronomy Centre (ESAC), Camino bajo del Castillo, s/n, 28692 Villanueva de la Ca\~{n}ada, 28692 Madrid, Spain\label{inst:0436}
\and Astronomical Institute, Faculty of Mathematics and Physics, Charles University, V Hole\v{s}ovi\v{c}k{\'a}ch 2, 180 00 Prague, Czech Republic\label{inst:0440}
\and ELTE E\"{o}tv\"{o}s Lor\'and University, Gothard Astrophysical Observatory, 9700, Szombathely, Szent Imre H. st. 112, Hungary\label{inst:0444}
\and SII for CNES Centre Spatial de Toulouse, 18 avenue Edouard Belin, 31401 Toulouse Cedex 9, France\label{inst:0447}
\and Institute of Physics and Astronomy, ELTE E\"{o}tv\"{o}s Lor\'and University, H-1117, P\'azm\'any P\'eter s\'et\'any 1A, Budapest, Hungary\label{inst:0454}
\and Dribia Data Research S.L., Pg. de Gr\`acia, 55, 3r 4a, 08007 Barcelona\label{inst:0457}
\and Departamento de F\'{i}sica, Universidad T\'{e}cnica Federico Santa Mar\'{i}a, Vicu\~{n}a Mackenna 3939, San Joaqu\'{i}n, Santiago de Chile, Chile\label{inst:0471}
\and Department of Computer Science and Applied Mathematics, Weizmann Institute of Science, Rehovot 7610001, Israel\label{inst:0476}
\and GEPI, Observatoire de Paris, Universit\'{e} PSL, CNRS, 5 Place Jules Janssen, 92190 Meudon, France\label{inst:0498}
\and F.R.S.-FNRS, Rue d'Egmont 5, 1000 Brussels, Belgium\label{inst:0501}
\and Villanova University, Department of Astrophysics and Planetary Science, 800 E Lancaster Avenue, Villanova PA 19085, USA\label{inst:0502}
\and INAF - Osservatorio Astronomico di Brera, via E. Bianchi, 46, 23807 Merate (LC), Italy\label{inst:0504}
\and National Astronomical Observatory of Japan, 2-21-1 Osawa, Mitaka, Tokyo 181-8588, Japan\label{inst:0506}
\and Departamento de F\'{\i}sica, Ingenier\'{\i}a de Sistemas y Teor\'{\i}a de la Se\~{n}al, Universidad de Alicante, Carr. San Vicente del Raspeig, s/n, 03690 San Vicente del Raspeig, Alicante, Spain\label{inst:0539}
\and Telespazio Germany for European Space Agency (ESA), European Space Operations Centre (ESOC), Robert-Bosch Strasse 5, 64293 Darmstadt, Germany\label{inst:0551}
\and Department of Particle Physics and Astrophysics, Weizmann Institute of Science, Rehovot 7610001, Israel\label{inst:0552}
\and Centre de Donn\'{e}es Astronomique de Strasbourg, Strasbourg, France\label{inst:0554}
\and Research Software Engineering, Newcastle University, Newcastle upon Tyne,  NE4 5TG, England, United Kingdom\label{inst:0559}
\and Astrophysics Group, Department of Physics and Astronomy, University of Exeter, Exeter EX4 4QL, United Kingdom\label{inst:0560}
\and naXys, Department of Mathematics, University of Namur, Rue de Bruxelles 61, 5000 Namur, Belgium\label{inst:0567}
\and H H Wills Physics Laboratory, University of Bristol, Tyndall Avenue, Bristol BS8 1TL, United Kingdom\label{inst:0575}
\and Escuela Superior de Ingenier\'{i}a y Tecnolog\'{i}a - Universidad Internacional de la Rioja, Spain\label{inst:0584}
\and Applied Physics Department, Universidade de Vigo, 36310 Vigo, Spain\label{inst:0592}
\and Centro de Investigaci\~{o}n Mari\~{n}a, Universidade de Vigo, CIM/GEOMA, 36310 Vigo, Galicia, Spain\label{inst:0593}
\and University of Hertfordshire, Hertfordshire, United Kingdom\label{inst:0599}
\and Astrophysics Division, National Centre for Nuclear Research, Pasteura 7, 02-093, Warsaw, Poland\label{inst:0611}
\and Sorbonne Universit\'{e}, CNRS, UMR7095, Institut d'Astrophysique de Paris, 98bis bd. Arago, 75014 Paris, France\label{inst:0613}
\and Department of Earth and Planetary Sciences, Tel Aviv University, Tel Aviv 6997801, Israel\label{inst:0614}
}
\vfill
\date{Received / Accepted}

  \abstract
   {\gdrfour includes all Solar System observations collected by the Gaia mission during the nominal operations (5.5 years). Compared with previous releases, data processing has been modified to better match the requirement of this specific category of objects, by taking into account their motion on the focal plane. } 
   {Our goals are (i) to illustrate the general properties and validate them with external data sets and (ii) to provide several examples of applications, to test their performance on several object categories. We also study the signature of physical properties on the astrometry (possible presence of satellites, photocenter offset, {perturbations due to mutual close encounters).} }
   {We adopt general orbital fit procedures with different dynamical models, and analyse fit residuals {to assess observation quality and detect feature related to physical properties.} }
   {We show that Gaia data taken alone are capable of providing accurate mass determinations for a large number of asteroids, independently from any other data sources. Photocenter corrections appear to be important for a large fraction  of the sample. A systematic search of periodic signals in the residuals provides a list of 718 candidate binary asteroids.}
   {}

   
   \maketitle
   \nolinenumbers
%


\section{Introduction} \label{sect:intro}

The Data Release 4 (DR4) by the Gaia mission of ESA, is based on all the data collected during the nominal mission, covering 5.5 years \citep{DR4-DPACP-297}. Solar System astrometry and physical properties published in \gdrfour are built on the complete {processing} of the mission outcomes, including calibrations, as done for all the previous major releases.

With respect to Data Release 3 \citep{DR3-DPACP-150} and the Focussed Product Release \citep{David2023}, not only the sample is now more complete, but also some improvements and optimisations have been implemented in the processing of the astrometry of Solar System objects. A new category of objects (comets) is also present. {We devote this article to the properties of the astrometry, to the resulting orbit accuracy and to physical properties that can affect positional measurements (such as masses, satellites, or photocenter offsets)}. Other articles published with the data release focus on asteroid families \citep{DR4-DPACP-263}, spectra, classification \citep{DR4-DPACP-271} and photometry \citep{DR4-DPACP-272}.

The main changes that affect the astrometric solution and the orbit computation include a new determination of the astrometry on the focal plane (signal centroid), based on a processing specific to Solar System objects. Most notably, the signal spread function (1D, or 2D for sources brighter than \gaia magnitude G$\sim$13) takes now into account the source motion. The fundamental task of ''centroiding'' is thus intimately changed and becomes independent from the stellar signal processing. Uncertainties in the centroid determination have been revised accordingly.

The subtle issues in orbit computation, identified in \citet{David2023}, have been corrected. The dynamical model of orbit determination now includes the 22 largest asteroid perturbers and Pluto. In this article we will exploit the residuals as produced by the revised orbital fitting implemented in the data processing pipelines, except in cases specifically mentioned where we used independent orbital solutions, computed on the same data but obtained by independent tools.

{To highlight the unique properties of Gaia astrometry, we focus on a few relevant applications. In particular, the analysis of asteroid orbits, the astrometry of natural satellites and comets, are indicative of the potential of \gdrfour, inviting deeper investigations beyond the scope of the paper. For a couple of cases specifically, we push the investigation further, reaching significant results of more immediate scientific interest, like the masses of asteroids, or the candidate asteroid satellite detections. For all applications, we use \gaia data only, except for cometary orbits as \gaia observations alone are too scanty, and are completed in this case with the Minor Planet Center public archive data.}

\begin{figure*}[hpt]
    \centering
    \includegraphics[width=0.9\linewidth]{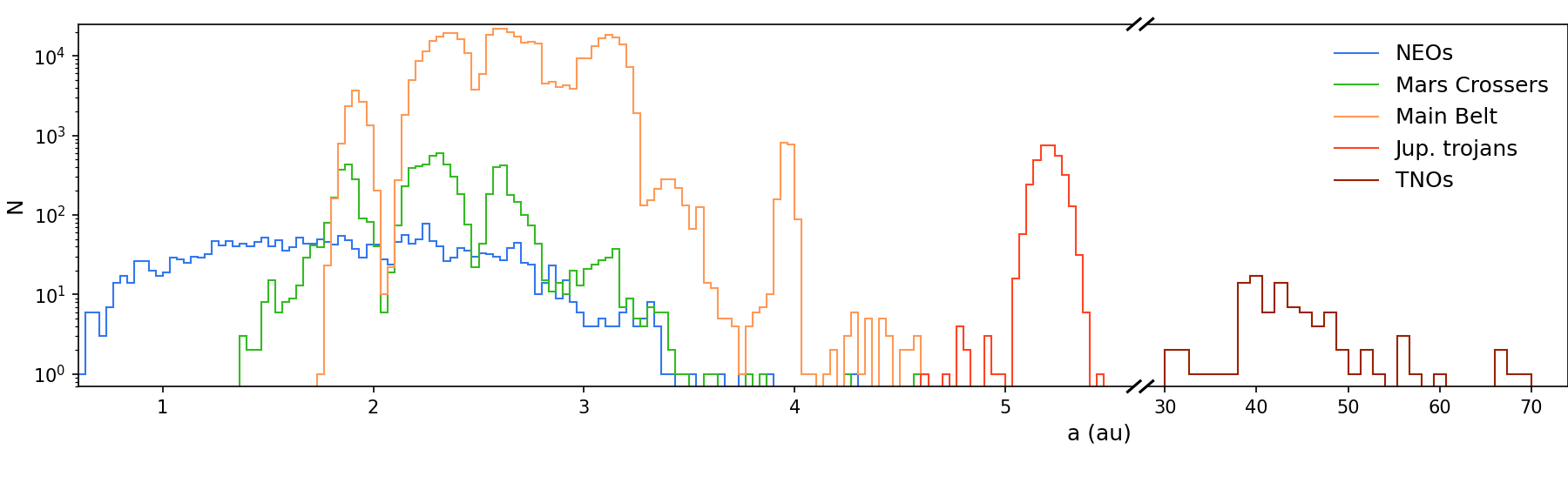}
    \caption{General distributions of the semi-major axis of objects in heliocentric orbit present in \gdrfour, excluding comets and unidentified asteroids.}
    \label{fig:populations_a}
\end{figure*}

We also mention that a {separate} data set of low-accuracy ''onboard {detections}'' (OD) of Solar System object is made available in \gdrfour. Description and some details are provided in Appendix~\ref{A:tables}. {These astrometric observations are obtained from preliminary onboard measurements involving only the ''Sky Mapper'' (SM) detectors, so they are independent from the main data set of accurate data obtained by the ''Astrometric Field'' (AF) \citep{DR1-DPACP-18}.} Results obtained by including ODs (jointly with the accurate astrometry) are provided in Sect.~\ref{sect:masses}, with additional details, and in Sect.~\ref{sect:pluto-charon}. 

{The article is structured as follows. After a review of the main properties (Sect.~\ref{sect:properties}) we illustrate the role of Gaia astrometry in the determination of asteroid masses (Sect.~\ref{sect:masses}) and in detecting the signatures of the presence of asteroid satellites (Sect.~\ref{sect:asteroid_satellites}). We then analyse the orbits of natural satellites of the major planets (Sect.~\ref{sect:planet_satellites}). The properties of comet astrometry are then investigated (Sect.~\ref{sect:comets}).  We conclude by summarising the main findings (Sect.~\ref{sect:conclusions}).}  

We do not repeat here technical details and general properties of Gaia observations and procedures: the interested reader can refer, for the Solar System in particular, to \citet{DR2-DPACP-32, DR3-DPACP-150}. \citet{DR4-DPACP-297} presents the general content of \gdrfour. Reading the relevant chapter in the \gdrfour documentation \citep{gdr4doc_chap12} is highly recommended before using \gdrfour Solar System data. 

\section{Solar System astrometry in DR4}
\label{sect:general}

The global content of \gdrfour\footnote{We bring to the attention of the users that the Gaia archive tables exploited for this article are organized differently in \gdrfour. In particular, to avoid redundancies, they only have the Gaia source identifier in common. {Also, the ''type'' field is used in the Gaia archive to identify the object category}. Examples of queries are provided in Appendix~\ref{A:queries}} in terms of dynamical groups is summarised in  Table~\ref{tab:populations} and in Fig.~\ref{fig:populations_a}. {The table also reports the number of objects with $>$20 individual astrometric measurements (corresponding in general to 2-3 transits on the focal plane), and $>$80 (10-12 transits)}. {We remind here that each transit produces up to 9 individual astrometric measurements in the AF. The astrometry is accurate in the instantaneous direction of the \gaia scan (''along scan'', AL) while ''across scan'' (AC) resolution is available only for sources G$<$13. For all other sources, the signal is binned in AC direction, so the astrometry is essentially mono--dimensional.}

{The Solar System object selection is as comprehensive as possible with respect to all objects that transited the Gaia focal plane}, with the limits imposed by the accuracy of identification, avoiding as much as possible ambiguous matches. We accept also to have some asteroids with a very small number of astrometric data point (down to a single transit). 

\begin{figure}[b]
    \centering
    \includegraphics[width=\linewidth]{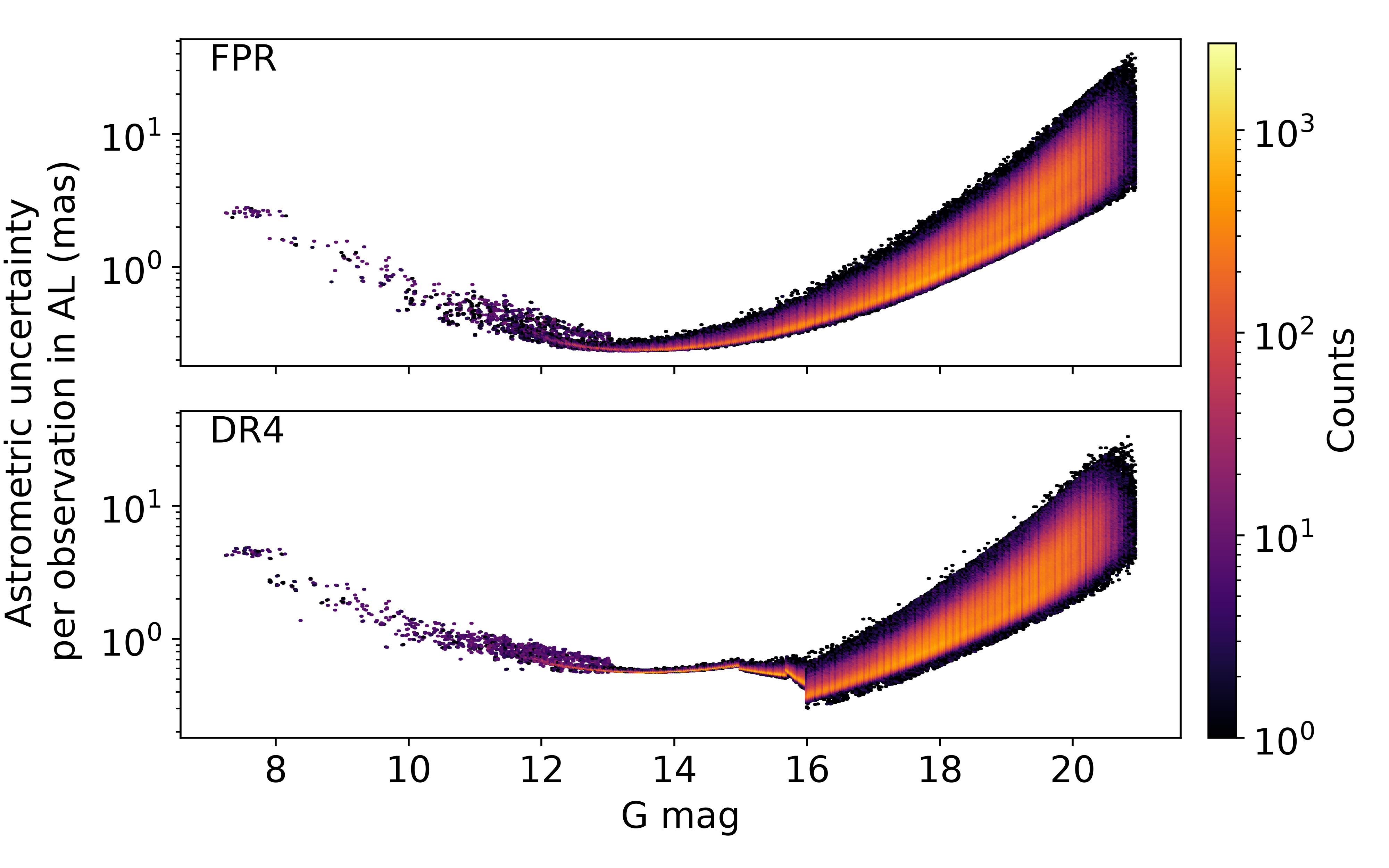}
    \caption{Distribution of the astrometric uncertainty (quadratic sum of systematic and random error components) in AL direction for 5,000 objects in \gfpr and \gdrfour. The vertical scale covers the same range in both plots. 
    }
    \label{fig:errors_windows_FPR-DR4}
\end{figure}

\begin{table}[htpb]
\centering
\caption{Categories of Solar System objects in \gdrfour astrometry}
\begin{tabular}{lrrrc}
Class & Total & N$>$20 & N$>$80 & type\\\hline
\\
Main Belt & 421\,005 & 330\,248 & 206\,848 &  3\\
Mars-Crosser & 7\,300 & 5\,242 & 2\,224 &  3\\
Trojan & 3\,364 & 2\,704 & 2\,044 &  3\\
Near-Earth Object & 2\,377 & 1\,281 & 450 &  3\\
Comet & 314 & 161 & 50 &  4\\
Trans-Neptunian Obj. & 192 & 149 & 106 &  3\\
Planetary satellite & 42 & 34 & 28 &  2\\
Not identified & 1\,957 & 133 & 4 &  5\\
\hline
\end{tabular}
\tablefoot{{Objects numbers divided by category, present in \gdrfour. $N$ is the number of transits in the focal plane. The ''type'' field is used in the Gaia archive to identify the object category.}} \label{tab:populations}
\end{table}

Due to the generally restricted period in which they are above \gaia's detection threshold, only a small fraction of comets has a large number of observations. 25$\%$ of the comets have more than 60 observations, while the best observed comets has 352.

\begin{figure*}[htpb]
    \centering
    \includegraphics[width=0.8\linewidth]{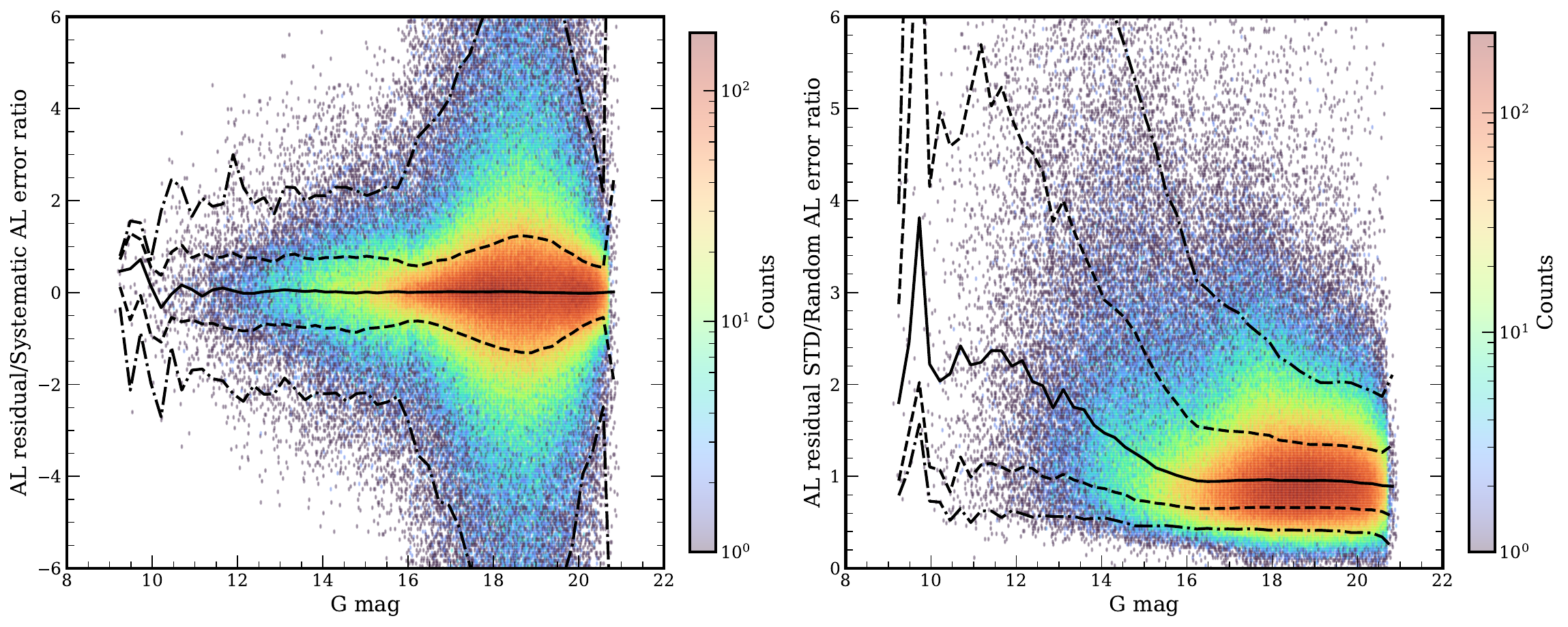}
    \caption{{Transit-level residuals of the orbital fit as a function of the G magnitude. The lines represent respectively the average (continuous), the 1-$\sigma$ (dashed) and 2-$\sigma$ (dot-dashed) levels. In the left panel, the average residual over a transit is normalized to the systematic component of the error. The dashed line remains close to unity, indicating a good match. The right panel considers the standard deviation over a transit, normalized to the random component. The average standard deviation (continuous line) is close to unity, except for the asteroids G<14 where it gradually increases to $\sim$2.}}
    \label{fig:residuals}
\end{figure*}
\begin{figure*}[htpb]
    \centering
    \includegraphics[width=0.8\linewidth]{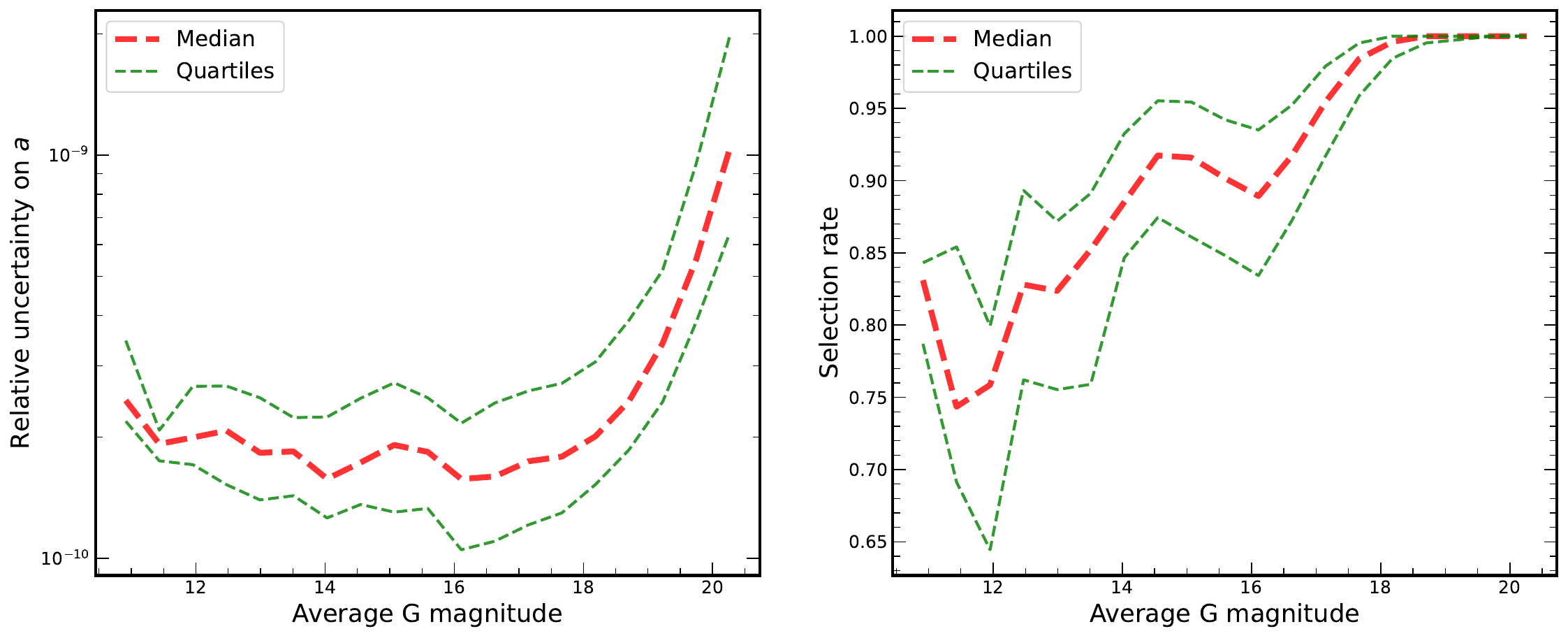}
     \caption{Relative uncertainty on the semimajor axis as a function of the average object brightness (left panel). The right panel shows the fraction of observations accepted by the orbital fit. By using the same rejection criteria, the \gfpr astrometry resulted in a $\sim$50$\%$ rejection average acceptance fraction at G$\sim$12.}    
    \label{fig:orbit_quality}
\end{figure*}
Identification is based on positional cross-match with recent ephemeris. Some objects that remain not matched appear in the ''not identified'' category. They have been {found} from their motion in (nearly) consecutive observations, so the astrometry of each of them is generally grouped in a single interval of $\sim$days. Most often, the reason of the missed match is a bad quality of the orbit, {resulting in ephemerides that are off by several arcseconds, up to $\sim$arcminutes. This was confirmed by the analysis in \citet{DR3-DPACP-150} performed on \gdrthree data. Such inaccuracy adversely affects our identification process, when matching predictions of asteroid positions to \gaia detections.}

As the identifiers have been re-organized in the \gdrfour archive, the users are invited to check the documentation and the example queries in Annexe~\ref{A:queries}. The last column of Table~\ref{tab:populations} lists the {\tt type} as it provided in the archive tables, to be used in queries to avoid possible ambiguities. {For objects that in past catalogues could have been considered of both asteroidal and cometary nature}, both categories should be searched for.

{Concerning the new features mentioned above, a relevant one concerns the new method to compute the image centroid. The notable change is that now the algorithm takes into account the asteroid displacement on the focal plane. The displacement speed and direction are computed precisely by using the object ephemerides, the satellites attitude, and its motion in space. The point-- or Line-- (for 1D binned positions) spread function is then convolved with this motion \citep{gdr4doc_chap12}. Objects that do not have an available ephemeris (non-identified small bodies) default to a zero velocity model. A comparison of this approach to the centroid determination results without focal plane velocity (as done in previous releases) shows that it performs equivalently, except when the apparent motion is rather fast ($>$15-20~mas\,s$^{-1}$) causing some signal loss due to the CCD windowing strategy (selection of pixels around the source). In such conditions, the new processing has a better performance.}

The revision of the error model also leads to a considerable change for objects brighter than G$\sim$16. At this threshold, the astrometric performance starts to degrade for several reasons, including larger systematic errors and changes in the on--board {windowing}. An empirical additional corrections to the errors, explained in the documentation \citep{gdr4doc_chap12} have thus been applied and determines the transition at G$\sim$16 in Fig.~\ref{fig:errors_windows_FPR-DR4}. {This can be considered as an improved version of the same correction, namely the ''excess noise'', already applied in DR3 and described in \citet{DR3-DPACP-150}. It is essentially obtained by comparing the error amplitude to the residual statistics, as obtained by the orbital fitting performed in the data processing pipeline}.

To validate the pipeline results end--to--end, from astrometric reduction to orbit determination, we also ran an independent orbital fits using the {\tt orbfit} package \citep{orbfit11}. The residuals, normalized to the error, are plotted for each transit on the focal plane in Fig.~\ref{fig:residuals}. The average and the standard deviation are considered to be representative of the systematic and random error components, provided separately {for each observation} in the archive. {There is in general} a good match between the systematic residuals and errors, as their ratio remains close to unity. 

In the random part, errors appear to be underestimated by a modest factor, reaching $\sim$2 for the problematic bright asteroids. {The reason of this discrepancy resides in different details of the pipeline orbital fitting, with respect to {\tt orbfit}, mainly due to the rejection strategy, slightly more severe in the first case. This results in more compact residuals for the accepted observations. Other effects that are not appropriately modelled by the nominal errors may include the photocenter shift of individual objects, that deserve further optimisations by the interested users (see examples in Sect.~\ref{sect:shapes})}.  

The general properties of the fit remain remarkable overall (Fig.~\ref{fig:orbit_quality}) with orbits that are consistently of a very high precision. Relative uncertainties on the semi-major axis are $\sim2\times10^{-10}$ for G$<$16 and reaching $10^{-9}$ on average at the faintest end, only. This is an excellent performance considering that only Gaia observations are used. Also, the number of rejections with regards to the overall fits at bright magnitudes, is still present but strongly reduced with respect to \gfpr {where a majority of the data where rejected for G<12. In the following, we provide more elements to illustrate specifically the quality of asteroid orbits}.

\section{Quality of asteroid orbits}
\label{sect:properties}

\subsection{Scope of the analysis}
{For Solar System the astrometric solution at each CCD crossing, could have been the \gaia end-product of the processing of the raw data collected during the mission (photometric data are not considered here) and delivered to the astronomical community as time series of astrometric positions in the releases, without additional processing.}

{For the single stars these times series are condensed into five astrometric parameters of a predictive astrometric model, including parallax and proper motions, which are definitely an added-value to the set of positions. The equivalent for the asteroids are the six-parameter predictive orbits associated with a dynamical model, and this product is also included in the release}. This solution illustrated in this section is strictly based on the \gaia positions, and it is left to the community to produce other solutions, possibly incorporating old or new observations{, and additional parameters if needed}.
\begin{figure}[tp]
    \centering
    \includegraphics[width=1.0\linewidth]{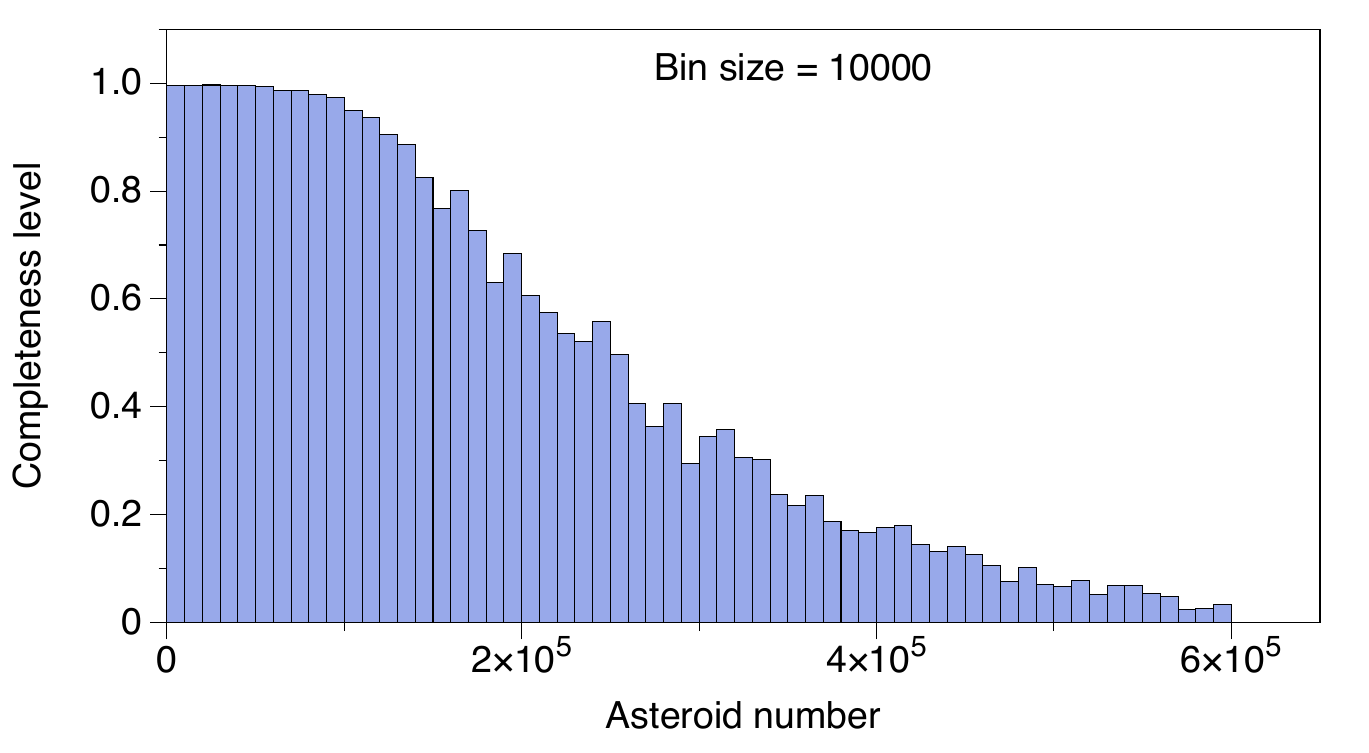}   
    \caption{Completeness of the \gaia orbital solution. For each bin of 10\,000 asteroids, the plot gives the proportion of reliable orbits in \gdrfour, so completeness $=1$ when the 10\,000 of a bin have an orbit. Essentially all the orbits are solved for the first $\sim$120\,000 numbered asteroids, and then the rate decreases regularly as the most recently discovered asteroids are too faint to have a good arc coverage with \gaia. }    
    \label{fig:orb_completeness}
\end{figure}
\begin{figure}[tp]
    \centering
    \includegraphics[width=1.0\linewidth]{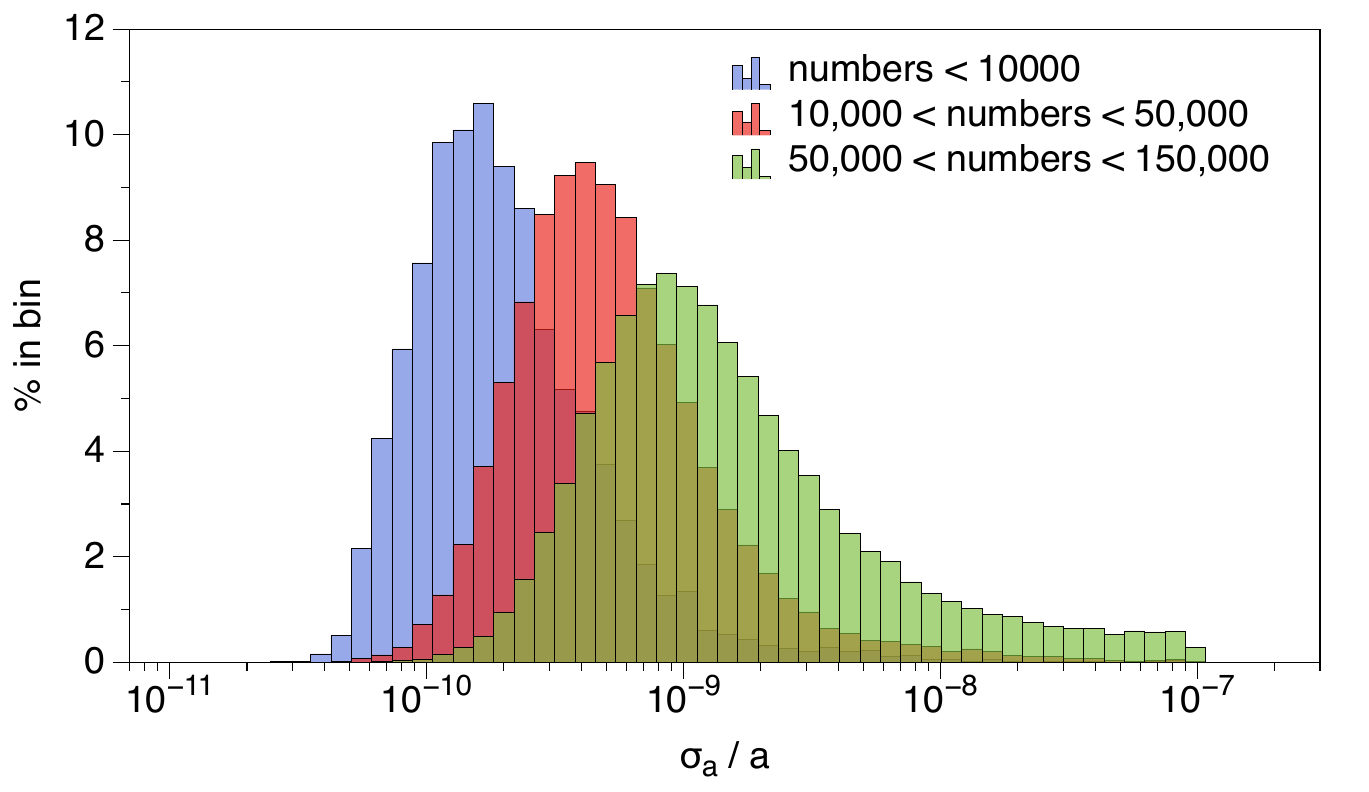}   
    \caption{Relative (formal) precision of the orbits given as $\sigma(a)/a$ over three main groups of asteroids. }    
    \label{fig:orb_precision}
\end{figure}
\begin{figure*}[htp!]
    \centering
    \includegraphics[width=0.49\linewidth]{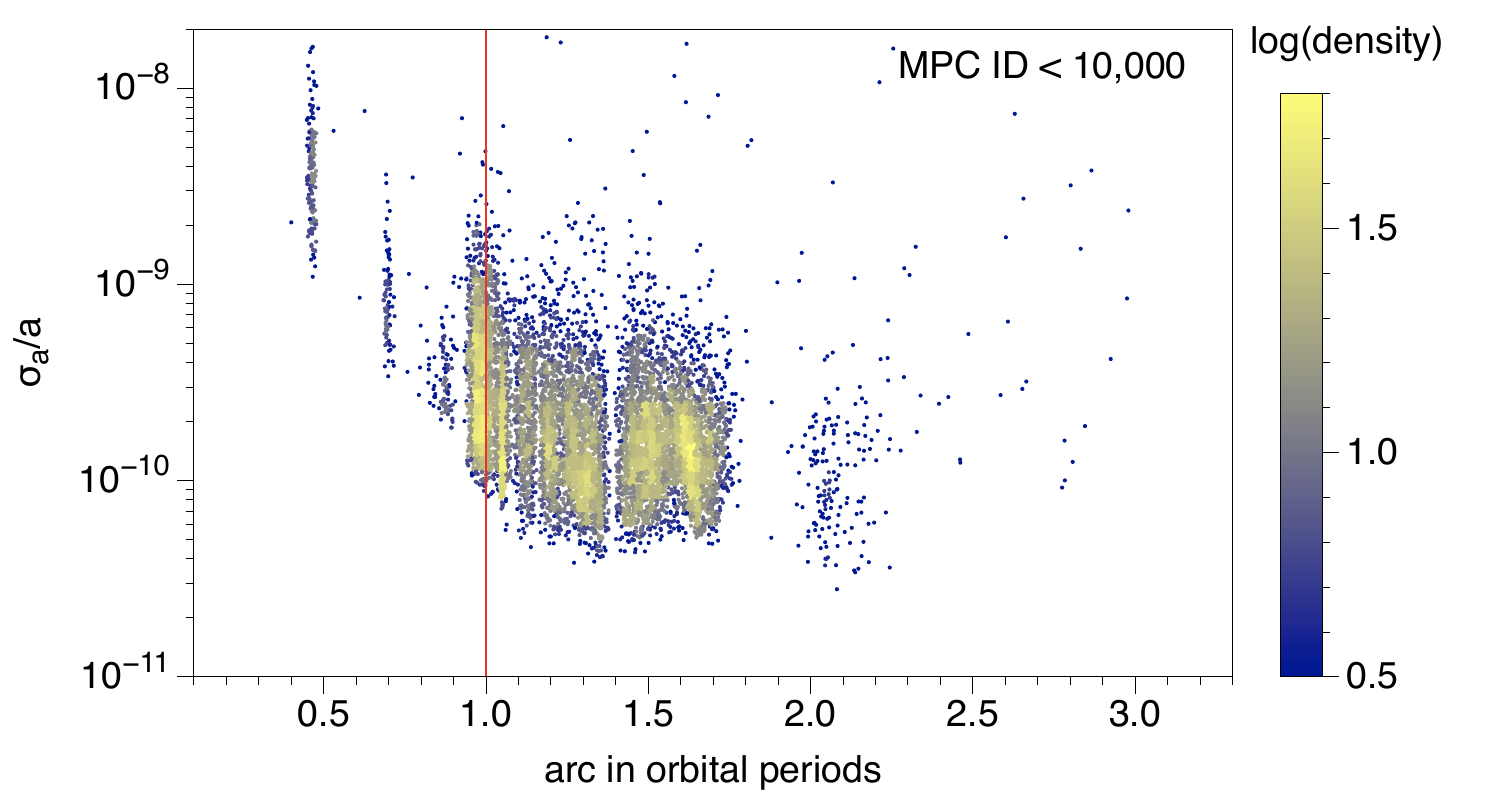}  
    \includegraphics[width=0.49\linewidth]{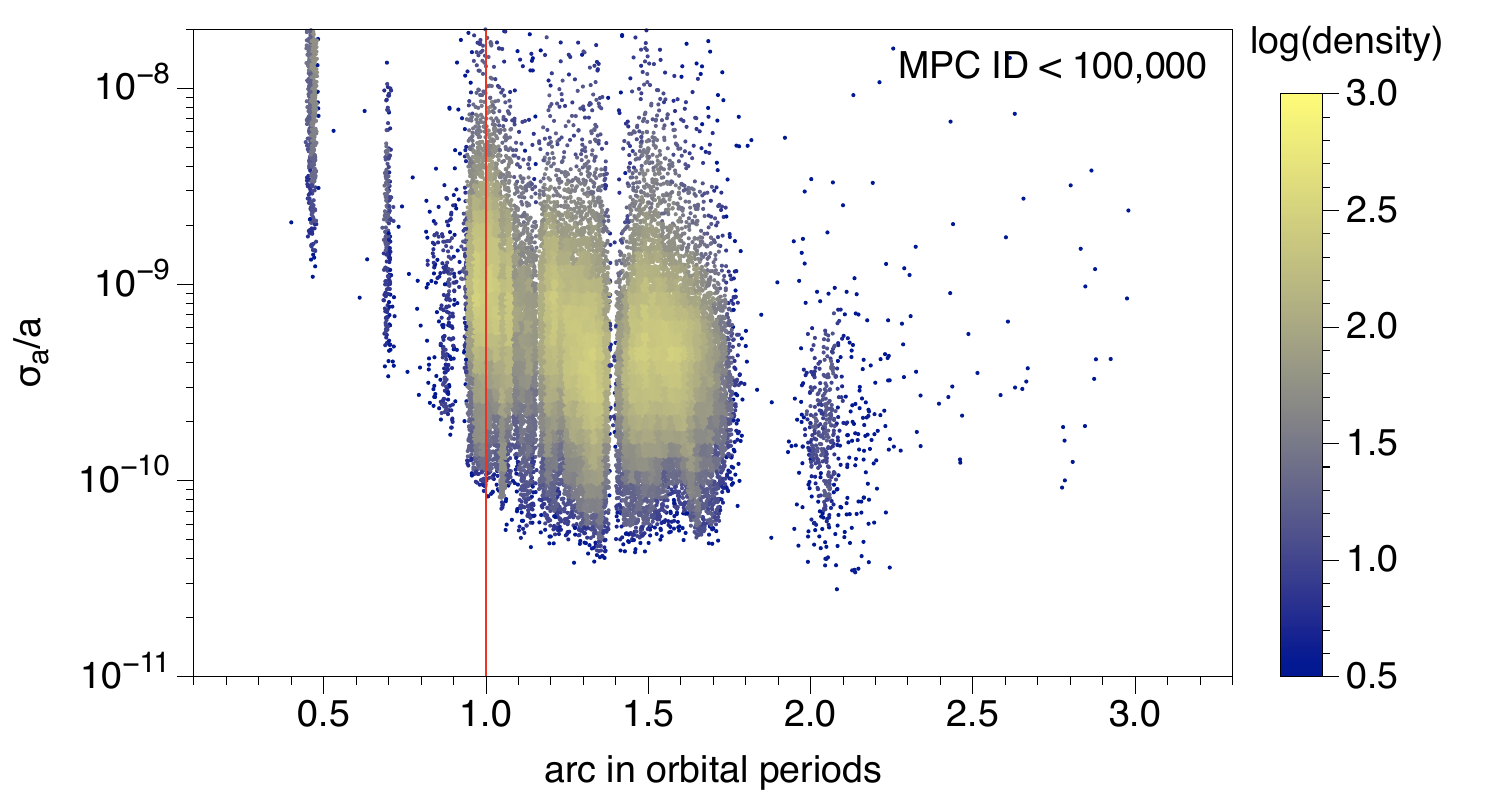}   
    \caption{Relative (formal) precision of the orbits given as $\sigma(a)/a$ as a function of the time coverage $\tau$ in orbital periods, for the first $10,000$ asteroids (left) and for the bulk of the solutions (right). The density is the number of orbits per bin of $\tau, \sigma(a)/a$. There are 15,000 equal-area bins in the box. The vertical red line at $\tau = 1$  or $ a = 3.15\text{ au}$ separates orbits with periods larger (left of the line) or less than the \gdrfour arclength, with the Trojans on the upper left and  the NEO scattered on the right.}   
    \label{fig:orb_density}
\end{figure*}

\begin{figure}[ht]
    \centering
    \includegraphics[width=0.94\linewidth]{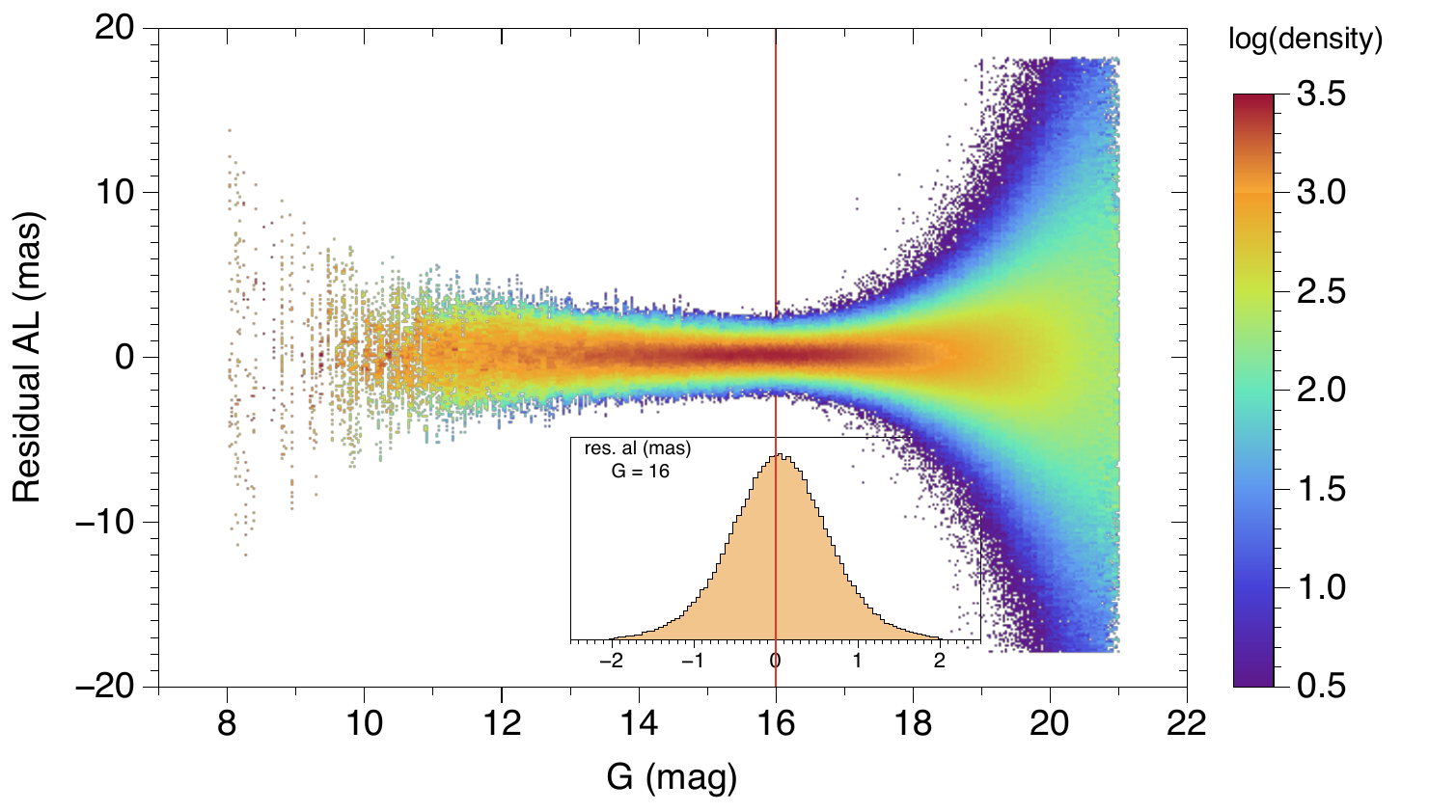}   
    \caption{Post-fit AL (AL) residuals vs. $G$ magnitude of the accepted observations for a selection of orbits among the first 75,000. The map consists of $50,000$ equal-area bins and the density is proportional to the number of residuals per bin. The effect of the non-uniform distribution in magnitude has been removed {for plotting with a number of residuals equal to $10^5$ within each bin of magnitude}. Inset : distribution of the residuals at $G \simeq 16$ showing the actual concentration within $\sim \pm 1$ mas.}    
    \label{fig:postfit_resid}
\end{figure}

\begin{figure*}[htb]
    \centering
    \includegraphics[width=0.495\linewidth]{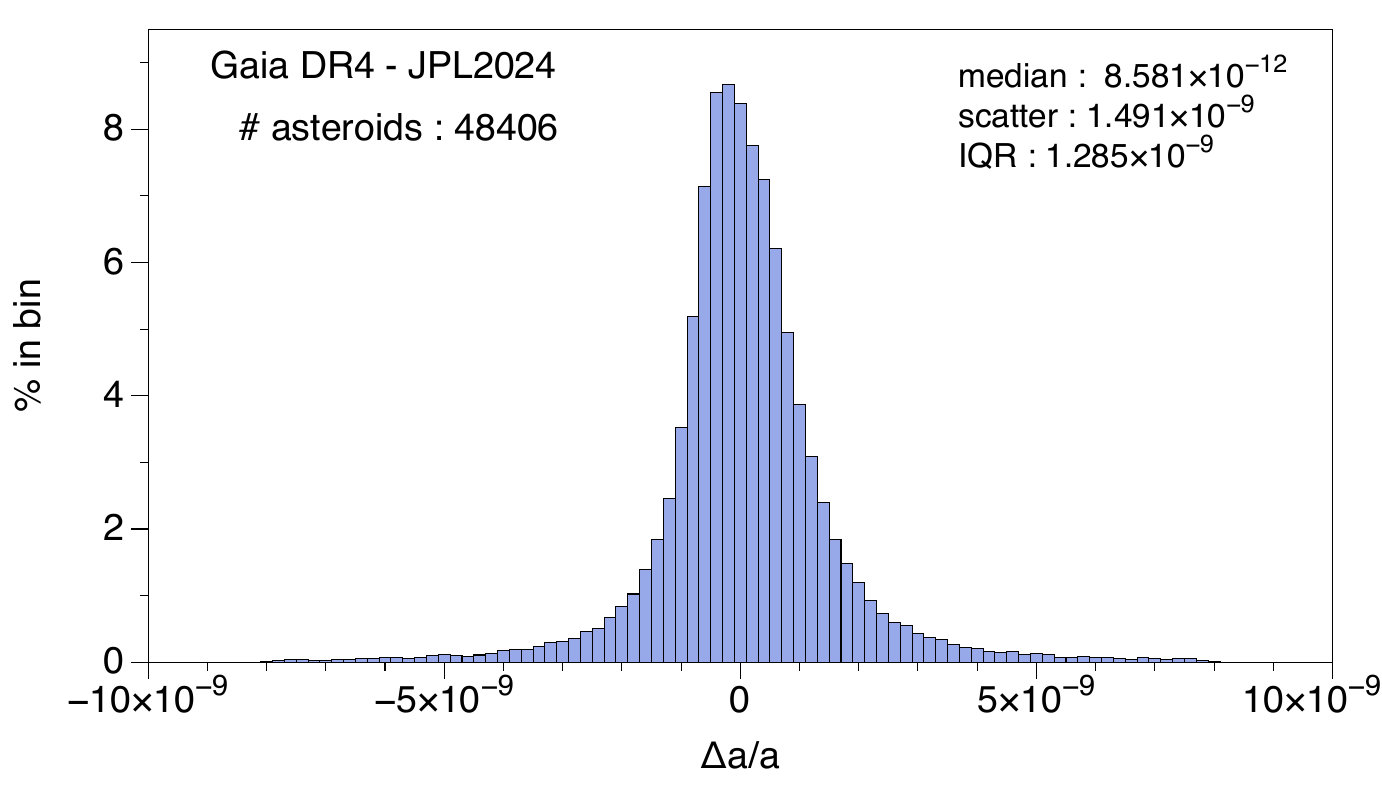}   
    \includegraphics[width=0.495\linewidth]{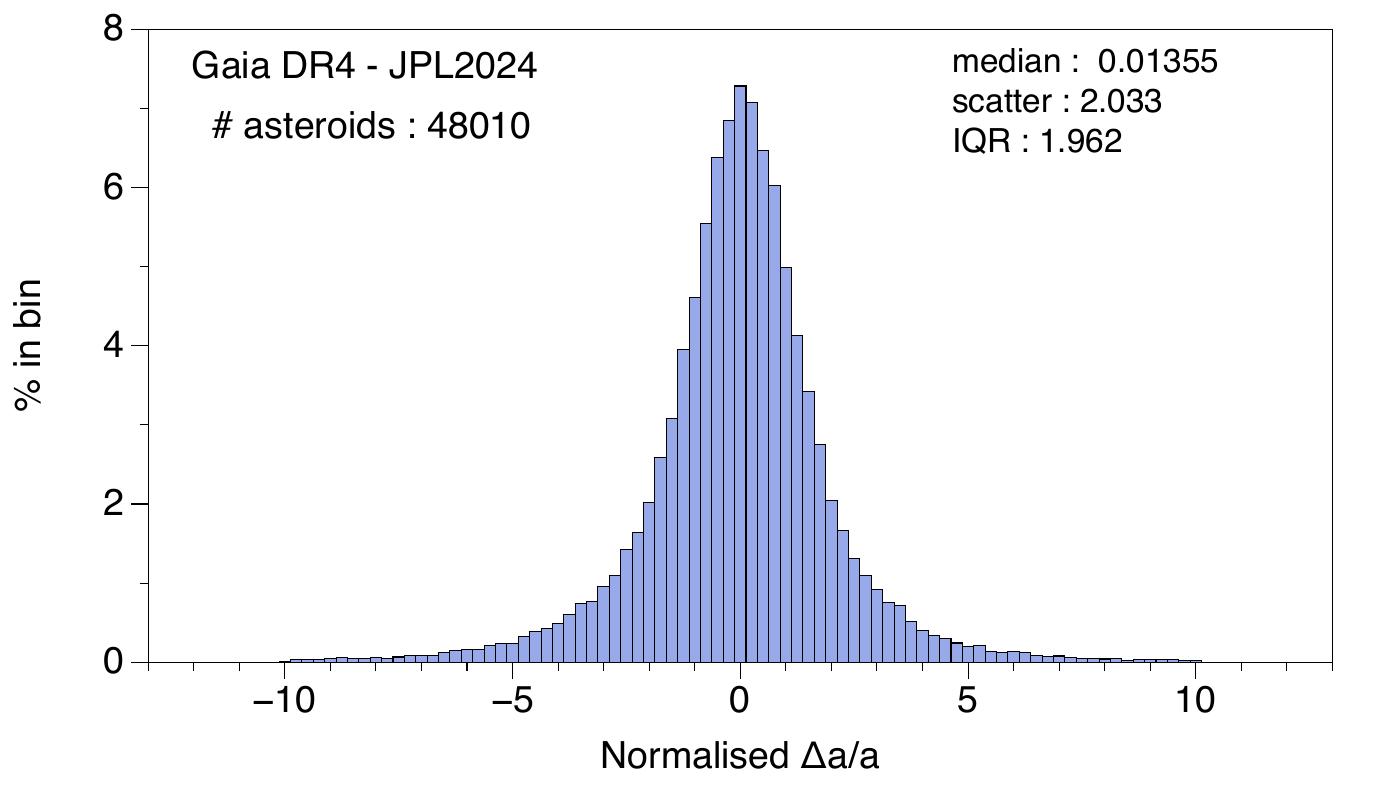}   
    \caption{Comparison of the \gdrfour orbital solution to the JPL orbital elements for the first $50,000$ numbered asteroids. Distribution of $\Delta a/a$ (filtered to $|\Delta a|/a < 1\times 10^{-8} $) on the left panel and its normalised distribution on the right (in $[-10, +10]$) , weighted with the quadratic mean of the reported uncertainties. The \gaia and JPL solutions are very similar, with no bias between them and an overall agreement to $\sim 1.5\times 10^{-9} \sim 0.5 \text{ km}$ {(inner Main Belt)}. However, the standard deviation of the normalised differences is markedly larger than $\sigma = 1$. }   
    \label{fig:orb_gais_jpl}
\end{figure*}

\subsection{Overall properties of the solution}
The principles applied to compute the orbits were already detailed in \gfpr \citep{David2023} and need not be repeated here, all the more since the overall principles are classical in this field. Limitations seen in the \gfpr solution have been largely corrected in this new solution, with a more complete dynamical model taking into account the perturbations of the most massive asteroids {\cite[masses listed in the \gdrfour on-line documentation,][]{gdr4doc_chap12}}, a refined integrator {(Gragg-Burlich-Stoer from Apache maths common)} and a use of the TCB times scale and the TCB-compatible constants all the way in the pipeline. As shown in  \autoref{tab:populations} there are about 430\,000 asteroids and comets in the \gdrfour, but not all of them have enough epochs of observation to compute an orbit. An orbital solution was attempted on every possible source, yielding $\sim$345\,000 converged solutions of which $\sim$277\,000 have a precision $\sigma(a)/a < 10^{-5}$. This is the set of {\sl{reliable}} orbits used in this paper to derive summary statistics and compare to the JPL orbital elements. 

Many of the asteroids discovered in the last decades are too small, or equivalently too faint,  to be detected repeatedly by \gaia on their whole orbital path, because of the \gaia detection limit at $ G = 20.7 \text{ mag}$. {Therefore, the completeness level (rate of orbital solutions per bin of 10,000 numbered asteroids) of the \gaia orbits sharply decreases with the size of the asteroids}. This is shown in \autoref{fig:orb_completeness} where the fraction of orbits obtained is represented for every bin of 10\,000 asteroids as a function of their MPC number. The census is almost complete for the first $\sim 120,000$ numbered asteroids and remains $ > 50\%$ for MPC numbers $ <$ 250\,000. The completeness then decreases regularly with higher numbers and very few are included in the \gaia orbital dataset beyond the first 500 \,000. 

The formal precisions of the orbits are shown in Figs.~\ref{fig:orb_precision} and \ref{fig:orb_density}. {The histograms provide a global distribution of the uncertainties for three separate groups with globally decreasing size from left to right.} The  trend clearly shows the effect of brightness on the uncertainty and the first group shows that the {median} formal precisions measured by $\sigma(a)/a$ is of the order of $10^{-10}$. {A more detailed view is provided in \autoref{fig:orb_density} with the dependency of the precision with the orbit coverage computed as $\tau = 5.5/a^{3/2}$,  where $\tau$ is the number of orbital periods included in an arc of 5.5 years, with $a$ in au.} One sees that as soon as the arc is just a small fraction larger than a complete orbit, the improvement with the coverage is very slow, whereas the gain is much more pronounced when the coverage is partial and grows towards a complete coverage. With \gdrfive {(double time coverage with respect to \gdrfour)} the Trojans orbits (leftmost group in the plots) should be nearly as good as the Main Belt Asteroids in \gdrfour. 

Fig.~\ref{fig:postfit_resid} shows the post-fit residuals at the CCD level after standard rejection of the outliers during the fit. A set of about 10\,000 orbits has been selected for the plot to get a good balance in magnitude. The number of residuals per bin of magnitude has been further normalised to work with a uniform distribution in magnitude. At $G \sim 16 \text{ mag}$ the average magnitude of the residuals is $\sim 0.5\,\text{mas}$ and $88\%$ are less than $1~\text{mas}$ in absolute value. The photon noise is not the dominant effect in the error model of the sources brighter than $G \sim 12$ and the distribution is no longer Gaussian (see also \citep{David2023}, Sect.~4.5).

\subsection{Comparison to JPL orbits}
Among the large sets of asteroid orbits available, only the JPL solution has a quality {comparable} to \gaia's, making it meaningful as  a reference solution for a comparison to the \gaia solution, as already explained in \gaia \citep{David2023}. However, it is important to note that {the recent solutions (apparently since 2024)} include \gfpr astrometry in the orbital fits and the weight of these data is not small given its precision being much better than the average positions available in the MPC data base. Therefore, the comparison is not really between two independent solutions, although the details of the dynamical model and the implementation are. In addition, JPL orbits are built over longer arcs than the \gdrfour, limited to \gaia-only data. 

One must be careful when dealing with the two solutions that \gaia is TCB-compatible while JPL is TDB-compatible, meaning that there is a systematic difference in semi-major axis to be accounted for,
\begin{equation}
 a_\gaia = (1+L_\mathrm{B})\ a_\mathrm{JPL}
\end{equation}
with $ L_\mathrm{B} = d_\mathrm{TCB}/d_\mathrm{TDB}-1 = 1.550519768\times 10^{-8}$.
Moreover, the ecliptic planes are not identical \citep[see][]{David2023}, but this has no effect on the comparison shown here, limited to the semi-major axes. 

The summary plots in Fig.~\ref{fig:orb_gais_jpl} show for the first 50\,000 numbered asteroids the relative difference in semi-major axis as $\Delta a/a$ (left plot) and the same with the normalised difference, computed with the quadratic combination of the estimated uncertainties. The agreement measured with a robust scatter of $\sim 1 \times 10^{-9}$ is outstanding, with the small reservation that \gaia and JPL astrometric data overlap. There is no discernible bias between the two solutions, a significant improvement with respect to the \gfpr case. Clearly there is a much better agreement between \gaia and JPL than what we have in Fig.~16 of \citep{David2023}, but this improvement is largely due to the use of the \gfpr astrometry in the JPL orbital solution, and not from a significant difference between the \gfpr and \gdrfour solutions: there are differences between these two solutions, but more on the number of orbits solved than on the solutions themselves, in particular for the first $50,000$ asteroids. {Although plots are not shown here, we did also a similar analysis using the same JPL orbital solutions as used for the validation of the \gfpr, recovering differences similar to \citet{David2023}, thus confirming that the main reason for the better agreement of \gaia solution with JPL comes primarily from the inclusions of \gfpr astrometry in their solutions.}

The normalised differences plot ideally should be a standard zero-mean unit variance normal distribution. The general feature agrees with a zero-mean normal distribution, but the robust standard deviation, taken as $\text{IQR}/1.35$,  is $50\%$ higher than  expected. {Difficult at this stage to trace the root causes, between an underestimate of the uncertainties and/or  small differences in the dynamical model, like the masses of the perturbing asteroids, the model employed to compute the photocentric offset for example or a small shift of the semi-major axes in the last numerical integrations needed to bring the two solutions to a common epoch.} For these reasons, the remaining somewhat too big scatter is not really a source of concern.

\subsection{Shapes, scattering properties and astrometry}
\label{sect:shapes}
\begin{figure}[ht]
\centering
\includegraphics[width=0.8\linewidth]{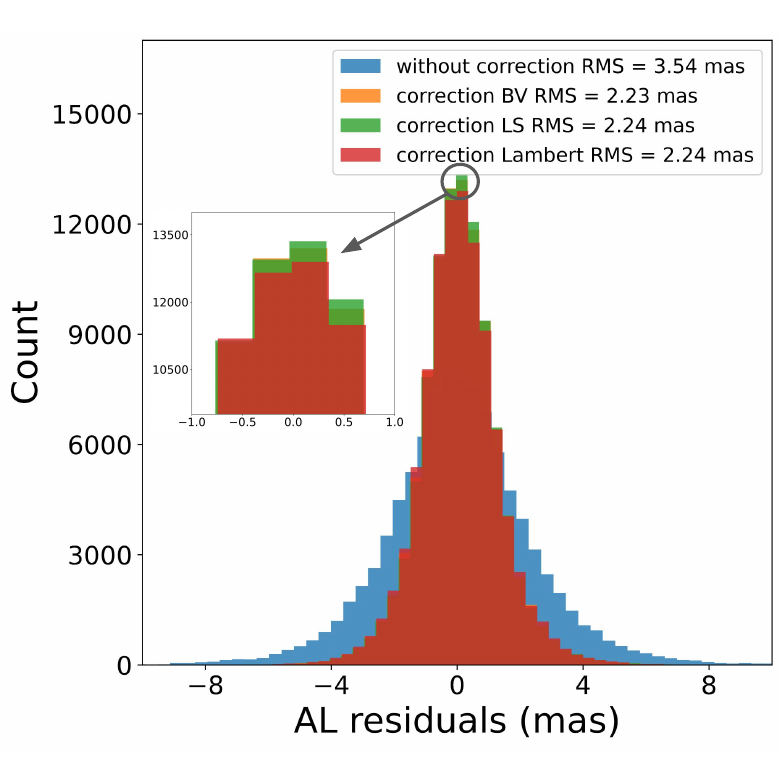}
\caption{Comparison of AL residuals after heliocentric orbital fitting for a random sample of asteroids with diameters greater than 50 km, with and without photocentre correction. Corrections are based on a spherical model using different scattering laws presented in \cite{hestroffer1998hipparcos}: BV refers to analytical expression from Buratti \& Veverka, LS denotes the Lommel–Seeliger law, and Lambert is a Lambertian sphere. The zoomed-in view is shown on the left.}
\label{img:res_photo}
\end{figure}

As previously demonstrated in the Gaia DR3 release \cite{DR3-DPACP-150}, photocentre offsets are present in Gaia astrometric measurements. As observations are not performed at opposition, the effect of phase is negligible only for distant Solar System objects.  We applied the photocentre correction described by \cite{hestroffer1998hipparcos} using a spherical model, to a randomly selected sample of {200 Main Belt} objects with diameters $>$50~km. {The median solar phase angle for the test objects is around 16 $^\circ$ and the median apparent size is $\sim$60~mas.} The diameters were obtained from the online service SsODNet \cite{ssodnet}. A comparison of the orbital fit residuals with and without the photocentre correction is presented in Fig.~\ref{img:res_photo}. The residuals are only weakly affected by the choice of light-scattering model, whereas the inclusion of the photocentre correction leads to a significant improvement. This confirms that applying a photocentre correction is important for Gaia data, as also suggested {by \citet{Fuentes-Muñoz_2024}}.

\begin{figure}[ht]
\centering
\includegraphics[width=\linewidth]{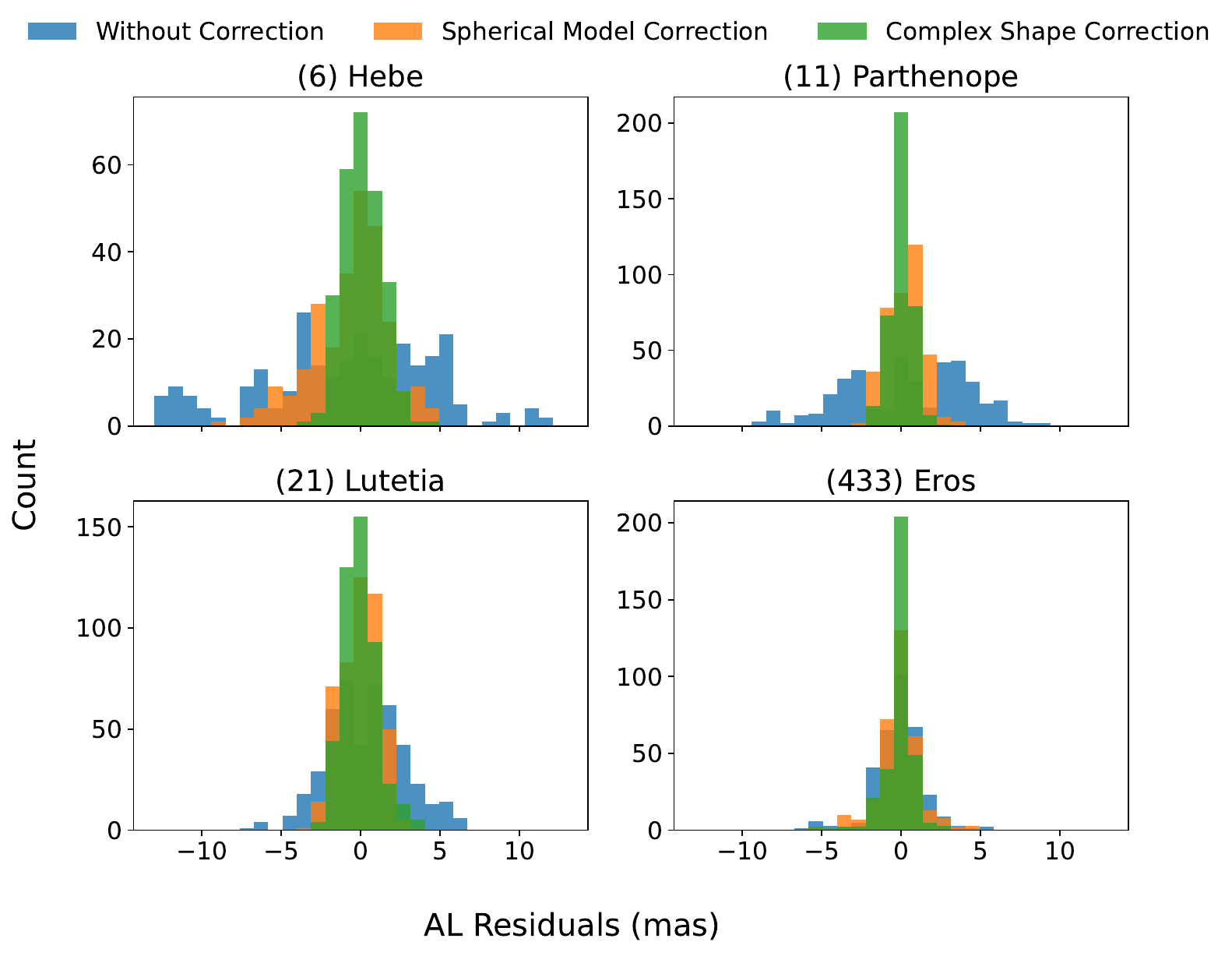}
\caption{Comparison of AL residuals after heliocentric orbital fitting for 4 example asteroids, with and without photocentre correction. The correction are based on a spherical model and non-convex shape model using Lommel-Seeliger Law.}
\label{img:shapecorrection}
\end{figure}

{To give a concrete example of the influence of shape, we show in} Figure~\ref{img:shapecorrection} the AL residuals for four asteroids—(6) Hebe, (11) Parthenope, (21) Lutetia, and (433) Eros {along with the AL RMS values and their apparent size in Table~\ref{tab:rms}}. The residuals are computed using three different approaches: no photocentre correction, a spherical-shape correction, and a correction based on a complex shape model from the DAMIT database \citep{DAMIT} (see \citealp{shapemodel}, \citealp{Sage}, and {\citealp{gaskell2008gaskell} for the individual models}). The corresponding photocentre correction is computed using the SAGE code \citep{Sage}. It is interesting to note that the spherical model improves the orbital fit for the test asteroids with a large apparent size. In addition, adopting a more complex shape model can lead to further improvements. \edit{For (11)~Parthenope, the complex shape perform especially well, probably indicating that it is globally appropriate in its large-scale features. In the case of the highly non-spherical shapes, such as Eros, the spherical model already provides a significant improvement, but of course a more complex one performs better. When using the shape model by the NEAR mission \citep{NEAR}, the RMS decreases by 40\%.}

\edit{A different case of shape--related effects, {i.e. binary asteroids, is} discussed in Sect.~\ref{sect:asteroid_satellites}.}

\section{Asteroid masses} 
\label{sect:masses}
\subsection{Method and goals}
With the coverage and astrometric accuracy of \gdrfour it was possible to attempt to determine the masses of a sample of the largest asteroids using only the observations resulting from the processing of the \gaia survey, although a more science-oriented work would have to consider all observations available in the MPC database. As this paper aims to illustrate the performances of \gaia, the restriction to a limited dataset is adopted.
\begin{table}
\centering

\label{tab:rms}
\caption{Effect of photocenter correction on the orbital fit.}
\begin{tabular}{lccccc}
\hline
Asteroids & $N$  & $\Delta$ & RMS & RMS$_{s}$ & RMS$_{c}$  \\ \hline
(6) Hebe   &262 &  126 & 5.51        & 2.44                  & 1.23                \\
(11) Parthenope &380 & 94.3    & 3.87         & 1.15                 & 0.67                \\
(21) Lutetia&467 & 54.2   & 2.43         & 1.20              & 1.11                \\
(433) Eros&329 & 15.5     & 1.57         & 1.33              & 0.91                \\\hline
\end{tabular}
\tablefoot{{Comparison of AL RMS values after heliocentric orbital fitting for 4 example asteroids, with and without photocentre correction. $_s$ and $_c$ stand for spherical model correction and complex shape correction respectively. $N$ is the number of DR4 observations and $\Delta$ is the mean apparent size (mas) across the observation arc.}}
\end{table}

The principles applied are classical for this purpose, with a dynamical determination adding the masses of the perturbers as free parameters adjusted to the observations together with the orbital elements. {Basically when there is a close approach between a large asteroid (the perturbers hereafter) and one  (the targets) whose orbits is fitted to the astrometric data, the mass of the perturber is added among the unknowns in the fit, and solved for alongside the orbital elements of the target. The approach must take place during the observational arc covered by the astrometric data and the perturber must be included in the list of perturbing asteroids of the dynamical model.}  {This investigation is very similar in its spirit to the recent solution of \citet{2025AJ....170..353F} including the \gfpr in a larger dataset, but totally independent in its implementation}. However, there are a few  significant differences in this new solution:  first, it is based on the more comprehensive astrometry of the \gdrfour instead of the \gfpr; {then we also exploit the ODs available in \gdrfour (\autoref{A:tables}). Such observations are never binned across scan, so they maintain the full 2D astrometry. Extensive testing has shown that they have a much lower astrometric accuracy ($\sim$50 mas in RA and Dec), independent of magnitude and available as one astrometric position in (RA, Dec) at each transit of the focal plane. There are typically 80 such detections for the  sources brighter than $G = 19$ mag, and this tally decreases gradually with fainter sources. Finally, the mass estimates are derived from a global fitting of a single mass value per each perturber} to the large set of astrometric positions of all the small targets potentially useful during the \gaia coverage between July 2014 and January 2020. The idea of using a global fit for \gaia data is already discussed in \citet{2007A&A...472.1017M}. This investigation anticipated that{ within \gaia data there will be many detected close encounters} with a perturber to estimate its mass, unlike the procedures used at that time exploiting a long arc of astrometric observations on either side of a single close encounter. The solution presented here is the concrete application of these earlier thoughts. 
\begin{figure*}[htb]
    \centering
    \includegraphics[width=0.75\linewidth]{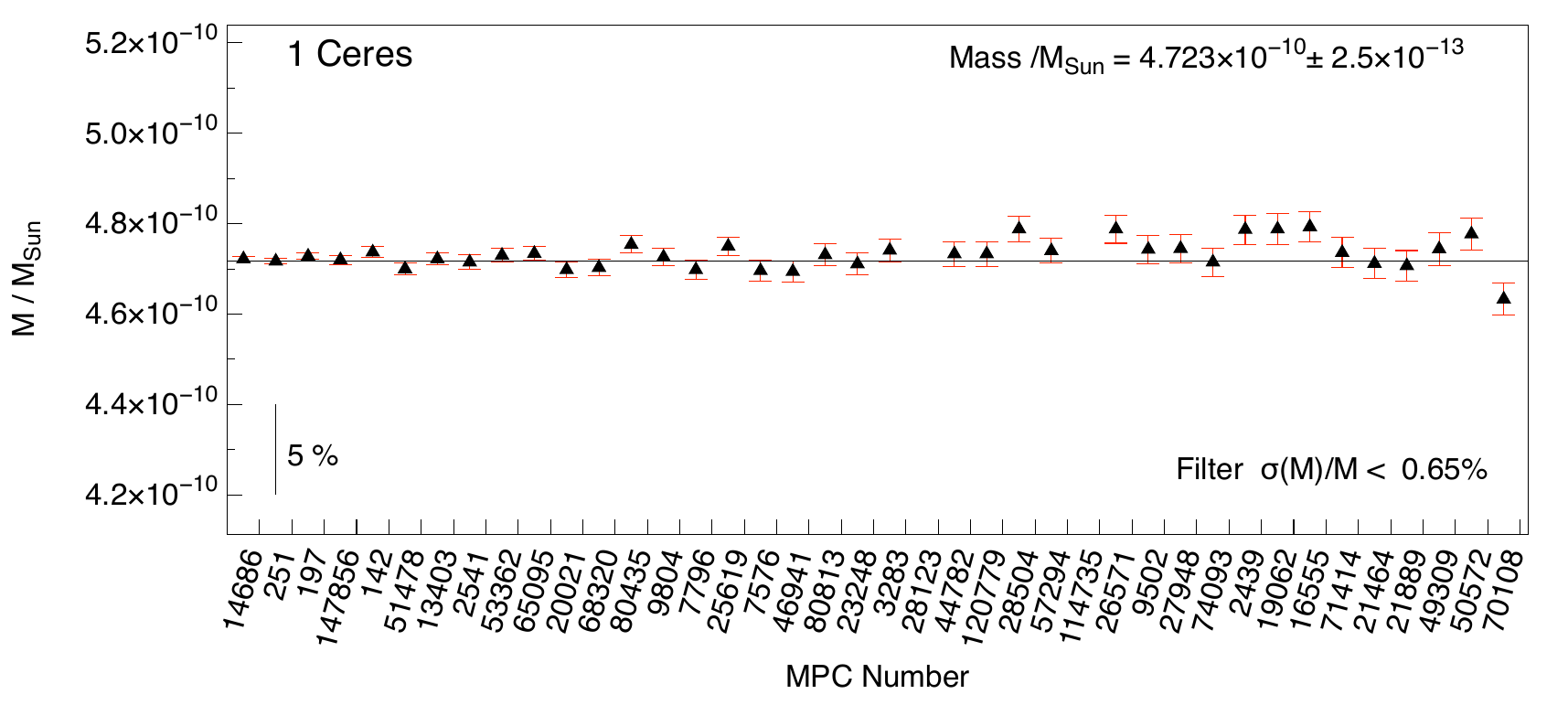}
    \includegraphics[width=0.75\linewidth]{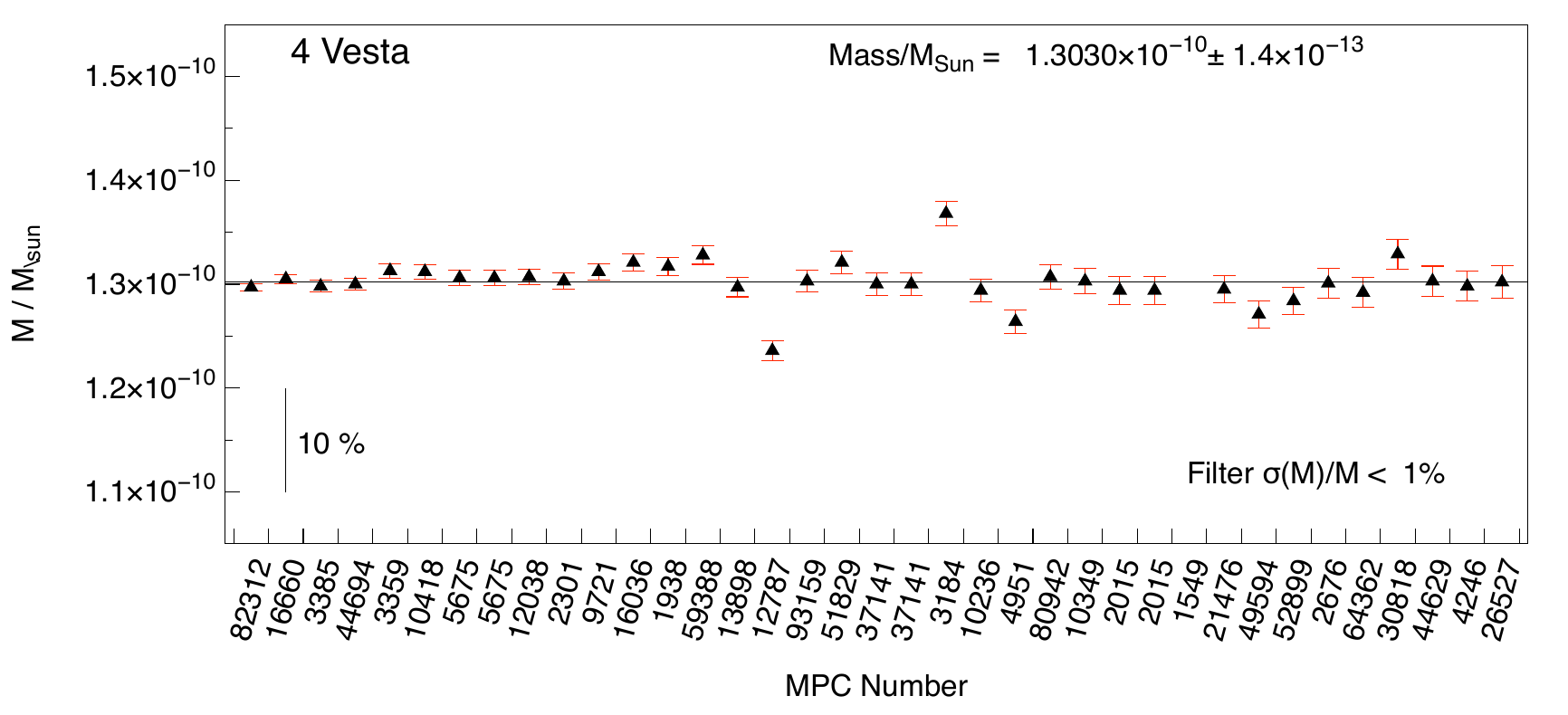}
    \caption{Solutions of the masses of Ceres and Vesta with the preliminary fit of one mass per close approach. The plots show the sorted best $\sim 40$  solutions for each planet with the asteroids involved in the encounters on the horizontal axis. The filter selected the solutions with $\sigma(M)/M <  x\%$ given in the plot. The summary statistics are weighted averages (weight\,$_i$ = $1/\sigma_i^{3/2}$ for the $i^{\text{th}}$ target) and propagated variance over the plotted values. This is not strictly equivalent to the global fit of Sect.~\ref{sect:global}, but remains very close.}    
    \label{fig:ceres_vesta}
\end{figure*}

\subsection{Selection of the targets} \label{sect:selection}
The population of asteroids is divided into two groups: the perturbers and the targets. The perturbers are the heaviest bodies whose gravitational pull is large enough to disturb the motion of the targets to such an extent that the effect is discernible in the orbital fit residuals, given the \gaia astrometric accuracy. {We select the perturbers within the first 2\,000 numbered asteroids with an initial mass based on the available current estimates or computed from the absolute magnitude and taxonomic class \citep{ssodnet} to infer a size and density \citep{carryDensityAsteroids2012}. In this step the quality of the mass is not critical as the selection boundaries of the gravitational perturbations are always wide enough to allow for poorly estimated masses. All the perturbers must have a mass estimate $\ge 0.5\times 10^{-14}\,M_\odot $, a value chosen to be less than the the sensitivity detectable with Gaia astrometry even during a very close approach. This limit is concluded from the uncertainty of the masses found for the most massive perturbers with already known masses.} All the other asteroids are potential targets provided that there is an orbital solution from the \gaia solar system processing. A close approach with a very faint asteroid not well observed by \gaia would be useless if no orbital solution is achievable. This input list of orbital elements has 277\,000 entries. The code {examines} all the pairs (one perturber, one target) to identify near encounters over the  \gdrfour arc. 
\begin{table*}[ht]
\caption{Masses estimates from \gdrfour astrometry of asteroids.} 
\centering
\small
\begin{tabular}{clrccr @{\hspace{0.6cm}}clrccr}
\toprule
IAU & name &$n_\text{tar.}$  & $M$ &$\sigma_M$  &$\sigma_M/M$ &IAU & name &$n_\text{tar.}$  & $M$ &$\sigma_M$  &$\sigma_M/M$ \\[3pt] 
 &&&$(M\odot)$& $(M\odot)$& (\%) &&&&$(M\odot)$&$(M\odot)$&(\%)\\
\midrule
       1 & Ceres         &   20 &    0.4723E-09 &    0.23E-12 &      0.05  &      103 & Hera          &    1 &    0.2906E-11 &    0.54E-12 &     18.5 \\ 
       2 & Pallas        &   20 &    0.1022E-09 &    0.12E-11 &      1.2  &      106 & Dione         &    2 &    0.1680E-11 &    0.19E-12 &     11.4 \\ 
       3 & Juno          &   20 &    0.1393E-10 &    0.72E-13 &      0.5  &      111 & Ate           &    2 &    0.7744E-12 &    0.13E-12 &     16.2 \\ 
       4 & Vesta         &   20 &    0.1306E-09 &    0.13E-12 &      0.1  &      112 & Iphigenia     &    1 &    0.2805E-12 &    0.43E-13 &     15.3 \\ 
       5 & Astraea       &    1 &    0.8548E-12 &    0.19E-12 &     22.3  &      115 & Thyra         &    1 &    0.4015E-12 &    0.19E-13 &      4.6 \\ 
       6 & Hebe          &    8 &    0.5520E-11 &    0.13E-12 &      2.3  &      124 & Alkeste       &    2 &    0.3771E-12 &    0.42E-13 &     11.0 \\ 
       7 & Iris          &    9 &    0.6428E-11 &    0.15E-12 &      2.3  &      128 & Nemesis       &    7 &    0.2490E-11 &    0.76E-13 &      3.1 \\ 
       8 & Flora         &    5 &    0.2355E-11 &    0.97E-13 &      4.1  &      129 & Antigone      &    2 &    0.2519E-11 &    0.40E-12 &     16.0 \\ 
       9 & Metis         &    7 &    0.3212E-11 &    0.58E-13 &      1.8  &      144 & Vibilia       &    3 &    0.1274E-11 &    0.15E-12 &     11.6 \\ 
      10 & Hygiea        &   20 &    0.4178E-10 &    0.98E-13 &      0.2  &      162 & Laurentia     &    1 &    0.1819E-11 &    0.29E-12 &     15.7 \\ 
      11 & Parthenope    &    9 &    0.2439E-11 &    0.70E-13 &      2.9  &      163 & Erigone       &    1 &    0.1474E-11 &    0.32E-12 &     21.7 \\ 
      13 & Egeria        &    3 &    0.4668E-11 &    0.18E-12 &      3.8  &      173 & Ino           &    1 &    0.1412E-11 &    0.71E-13 &      5.0 \\ 
      14 & Irene         &    4 &    0.2732E-11 &    0.31E-13 &      1.2  &      196 & Philomela     &    1 &    0.2015E-11 &    0.43E-12 &     21.4 \\ 
      15 & Eunomia       &   20 &    0.1694E-10 &    0.15E-12 &      0.9  &      230 & Athamantis    &    1 &    0.1159E-11 &    0.92E-13 &      7.9 \\ 
      16 & Psyche        &   17 &    0.1173E-10 &    0.12E-12 &      1.0  &      238 & Hypatia       &    2 &    0.1201E-11 &    0.98E-13 &      8.2 \\ 
      18 & Melpomene     &    2 &    0.1886E-11 &    0.13E-12 &      6.8  &      241 & Germania      &    2 &    0.3429E-11 &    0.32E-12 &      9.4 \\ 
      19 & Fortuna       &   20 &    0.4527E-11 &    0.11E-12 &      2.3  &      268 & Adorea        &    2 &    0.1907E-11 &    0.26E-12 &     13.9 \\ 
      20 & Massalia      &    4 &    0.3466E-11 &    0.61E-12 &     17.6  &      308 & Polyxo        &    2 &    0.2018E-11 &    0.33E-12 &     16.2 \\ 
      21 & Lutetia       &    1 &    0.6041E-12 &    0.10E-12 &     16.6  &      324 & Bamberga      &    7 &    0.4701E-11 &    0.29E-13 &      0.6 \\ 
      22 & Kalliope      &    2 &    0.3990E-11 &    0.74E-12 &     18.5  &      346 & Hermentaria   &    1 &    0.3285E-11 &    0.78E-12 &     23.7 \\ 
      29 & Amphitrite    &   20 &    0.7294E-11 &    0.10E-12 &      1.4  &      349 & Dembowska     &    1 &    0.2089E-11 &    0.38E-12 &     18.1 \\ 
      31 & Euphrosyne    &    4 &    0.9257E-11 &    0.13E-11 &     14.1  &      385 & Ilmatar       &    1 &    0.3251E-12 &    0.33E-13 &     10.2 \\ 
      34 & Circe         &    1 &    0.9941E-12 &    0.19E-12 &     19.1  &      387 & Aquitania     &    1 &    0.5465E-12 &    0.31E-13 &      5.6 \\ 
      39 & Laetitia      &    2 &    0.3893E-11 &    0.31E-12 &      7.9  &      389 & Industria     &    1 &    0.4587E-12 &    0.42E-13 &      9.2 \\ 
      40 & Harmonia      &    1 &    0.1335E-11 &    0.20E-12 &     15.2  &      409 & Aspasia       &    4 &    0.1755E-11 &    0.19E-12 &     11.1 \\ 
      41 & Daphne        &    2 &    0.3888E-11 &    0.78E-12 &     20.1  &      419 & Aurelia       &    2 &    0.7093E-12 &    0.33E-13 &      4.6 \\ 
      42 & Isis          &    1 &    0.1008E-11 &    0.84E-13 &      8.4  &      423 & Diotima       &   10 &    0.4505E-11 &    0.12E-12 &      2.6 \\ 
      45 & Eugenia       &    5 &    0.3198E-11 &    0.22E-12 &      6.8  &      441 & Bathilde      &    1 &    0.4424E-12 &    0.89E-13 &     20.1 \\ 
      46 & Hestia        &    4 &    0.7424E-12 &    0.12E-12 &     16.4  &      451 & Patientia     &    8 &    0.5781E-11 &    0.12E-12 &      2.2 \\ 
      48 & Doris         &    5 &    0.3396E-11 &    0.10E-12 &      3.0  &      455 & Bruchsalia    &    1 &    0.4126E-12 &    0.15E-13 &      3.5 \\ 
      49 & Pales         &    1 &    0.3149E-11 &    0.73E-12 &     23.2  &      481 & Emita         &    1 &    0.8636E-12 &    0.18E-12 &     20.9 \\ 
      52 & Europa        &   20 &    0.1343E-10 &    0.19E-12 &      1.4  &      494 & Virtus        &    1 &    0.3446E-11 &    0.86E-12 &     24.9 \\ 
      54 & Alexandra     &    4 &    0.2518E-11 &    0.31E-12 &     12.4  &      503 & Evelyn        &    1 &    0.6764E-12 &    0.74E-13 &     11.0 \\ 
      59 & Elpis         &    2 &    0.2290E-11 &    0.38E-12 &     16.4  &      506 & Marion        &    1 &    0.8576E-12 &    0.16E-12 &     18.3 \\ 
      65 & Cybele        &    3 &    0.8130E-11 &    0.16E-11 &     20.2  &      508 & Princetonia   &    1 &    0.1868E-11 &    0.20E-12 &     10.8 \\ 
      68 & Leto          &    1 &    0.3618E-11 &    0.31E-12 &      8.6  &      511 & Davida        &   20 &    0.1703E-10 &    0.82E-12 &      4.8 \\ 
      77 & Frigga        &    1 &    0.3231E-12 &    0.52E-13 &     16.0  &      532 & Herculina     &    4 &    0.5726E-11 &    0.53E-12 &      9.3 \\ 
      79 & Eurynome      &    2 &    0.2600E-12 &    0.84E-14 &      3.2  &      636 & Erika         &    1 &    0.3185E-12 &    0.54E-13 &     17.0 \\ 
      87 & Sylvia        &    4 &    0.7449E-11 &    0.26E-12 &      3.5  &      702 & Alauda        &    1 &    0.3716E-11 &    0.57E-12 &     15.3 \\ 
      88 & Thisbe        &   16 &    0.4444E-11 &    0.58E-13 &      1.3  &      704 & Interamnia    &   20 &    0.1615E-10 &    0.27E-12 &      1.6 \\ 
      89 & Julia         &    1 &    0.2400E-11 &    0.34E-12 &     14.3  &      758 & Mancunia      &    1 &    0.8697E-12 &    0.78E-13 &      9.0 \\ 
      93 & Minerva       &    3 &    0.3443E-11 &    0.24E-12 &      6.9  &      807 & Ceraskia      &    1 &    0.5884E-12 &    0.11E-12 &     18.9 \\ 
      96 & Aegle         &    3 &    0.1534E-11 &    0.30E-12 &     19.7  &     1330 & Spiridonia    &    1 &    0.1900E-11 &    0.33E-12 &     17.5 \\ 
     102 & Miriam        &    1 &    0.2652E-12 &    0.40E-13 &     15.2  &                          &      &               &             &          \\
  \bottomrule
  \end{tabular}
\tablefoot{Masses listed here have $\sigma_M/M$ $\leqslant  25\%$. Columns 3 and 9 give the number of target orbits fitted simultaneously with the mass in the global solution.} 
\label{tab:table_masses}
\end{table*}
An encounter is retained as  potentially efficient from a set of criteria to assess the magnitude of the orbital disturbance during the encounter. The change of the barycentric velocity allows us to estimate the relative change of the semi-major axis from the encounter, and this has proved to be a rather reliable indicator of the efficiency to select the events. 

This stage terminates with about 4\,000 passages of interest involving 355 perturbers.   Vesta and  Ceres together give nearly 25\% of these passages, and the second 25\% is composed of Pallas,  Psyche, Hygiea, Europa and Eunomia in this order, with > 150 encounters each. Then there is a regular decrease and 115 perturbers have only one or two encounters potentially useful. {Every passage is tested later in the mass determination and beyond Ceres, Vesta, Hygiea and few others, many of the selected passages prove in fact too weak to get at statistically significant mass of the perturber and are discarded before the global solution.}

The selection thresholds for the close encounters are set very liberally since the final selection for the global fit is done directly from the mass determination using only the simple fit of the mass of one perturber during the encounter(s) with a single target. {This initial selection aims at completeness, finding all the potentially favourable approaches, even   though many of these passages will be discarded later as inefficient to fit a mass}. Unlike the mass fitting of the next section, the search of promising encounters does not require a refined dynamical model and only the major planets are used for the perturbation. {We even found that trials with purely Keplerian orbits did not miss too many passages allowing us to repeat high speed trials during the development phase and the thresholds fine tuning. However the final selection used numerical integration thorough}.

\subsection{Mass fitting}\label{sect:massfitting}
\subsubsection{From individual close approaches}  \label{sect:single}
The mass estimation is a by-product of the orbit determination. The orbital fit of a target asteroid with potentially sensitive close approach(es) to one of the perturber is performed with the mass of the perturber asteroid as a supplementary parameter on top of the six initial conditions. This fit is attempted on all the selected pairs obtained in the previous step. The majority of these trials are not successful, with failure ranging from lack of convergence to preposterous solutions (eg negative masses) or solutions with very low confidence level. But despite this large loss, several hundreds of solutions are meaningful with relative uncertainty on masses below 25\% and even below 1\% for the most massive perturbers. We have checked that the estimated masses do not depend on the choice of the reference masses used at the start of the fit, {and even with the initial mass equal to zero, the fit converges to the same solution as with a good approximate initial mass.}

The cases of Ceres and Vesta are illustrated in Fig.~\ref{fig:ceres_vesta} showing the  best solutions, selected from $\sigma (M)/M <0.66\%$ (Ceres) or $ < 1\%$ (Vesta). Each point is a mass estimate derived with the orbit of a target approaching Ceres or Vesta sometime during the \gdrfour arc. One sees at once the remarkable consistency of  the individual solutions and their large numbers for these two planets. The plots also show that the formal uncertainties are in good agreement with the scatter between the estimated masses. From these plotted solutions, we have derived the weighted average and its uncertainty, shown in the plot. The numbers combined with their formal uncertainty are compatible with the mass estimates by the Dawn space mission {\citep{2011SSRv..163....3R, russell2012dawn, russell2016dawn} which are the most accurate mass estimates ever obtained for a minor planet ($M_{\text{Ceres}} = 4.719166\times 10^{-10} \pm 2.51\times 10^{-15}  \, M_\odot$, $M_{\text{Vesta}} = 1.3028912\times 10^{-10} \pm 5.03\times 10^{-16} \, M_\odot$)}. At least these high quality values from space exploration validate our approach and strongly support the absence of bias in the  solutions, a feature maybe more important than the precision to infer the bulk density.

\begin{figure*}[htb]
    \centering
    \includegraphics[width=0.49\linewidth]{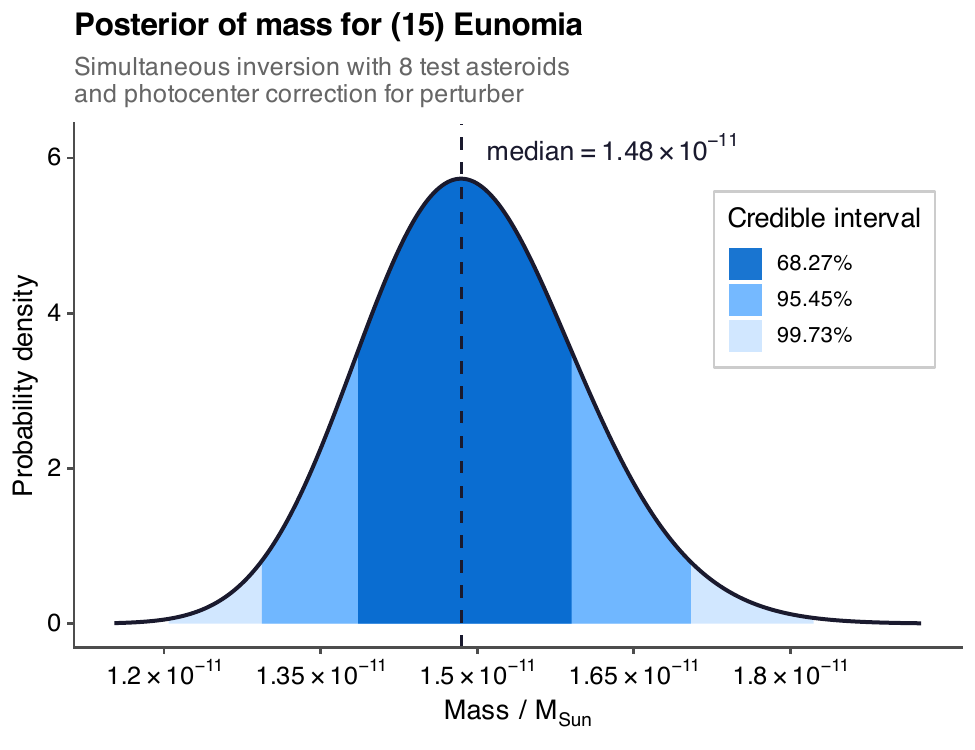}
    \includegraphics[width=0.49\linewidth]{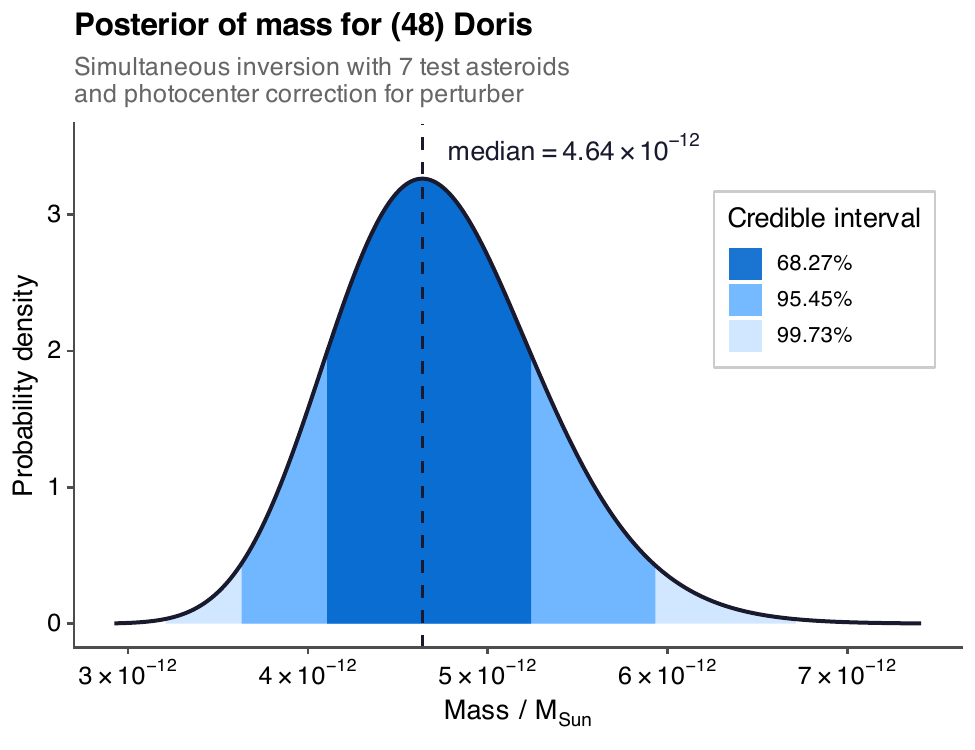}
    \caption{Posterior distributions for mass of (15) Eunomia and (48) Doris. (Left) The posterior resulting from a simultaneous fitting of the mass and orbit of Eunomia and the orbits of 8 test asteroids. The credible interval {equivalent} to $3\sigma$ is $1.20\times10^{-11} < M_{15}/M_\odot < 1.82\times10^{-11}$. (Right) The posterior resulting from a simultaneous fitting of the mass and orbit of Doris and the orbits of 7 test asteroids. The credible interval {equivalent} to $3\sigma$ is $3.21\times10^{-12} < M_{48}/M_\odot < 6.71\times10^{-12}$. The fitting procedures accounted for photocenter-barycenter offsets for Eunomia and Doris computed with high-resolution shape models.}
    \label{fig:eunomiadoris}
\end{figure*}

\subsubsection{Global solution} \label{sect:global}
At the end {of the previous fits one has for each perturber} a set of  close approaches which have yielded a mass with its uncertainty. These approaches can be ranked according to their efficiency, that is to say how well it allows us to estimate the mass. This generates the final list of efficient close encounters for each perturber with their strength for the mass determination. A straightforward weighted combination of the individual results would give the best estimate of the mass, assuming the individual results are unbiased and uncorrelated.  For Ceres and Vesta we have more than a hundred solutions, but much of the weight in the combination is brought by the first few tens, as expected from Fig.~\ref{fig:ceres_vesta}. {Therefore, instead of combining the $n_i$ individual results of the perturber $P_i$ into one mass, we have fitted the mass as a global parameter by estimating the $n_i$ orbits of the perturbed target asteroids and the mass $M_i$ in a global fit over the whole set of observations of the $n_i$  targets.} This has the advantage of automatically accounting for the possible correlation between individual solutions and avoids the design of a complex and difficult weighting scheme between the solutions with a single perturber.  There are $6\,n_i+1$ estimated parameters, but the condition matrix is composed of $n_i$ block matrices for the orbits and one full column for the unknown mass of the perturber. The size of the problem remains small with at most 20 to 30 targets for one perturber in the most extreme cases of Ceres, Vesta or Hygiea for example, and less than 15\,000 observations. The number of targets is generally much smaller, and many of the lighter perturbers have just a few targets, and some only one associated to a single good encounter. 

The dynamical model includes all the gravitational perturbations from the major planets, the 8 most massive asteroids, the relativistic modelling of the forces and a simple correction {based on a spherical Labertian sphere} \citep{kaaslainentanga2004} for the photocentre-barycentre offset . Obviously, the asteroid whose mass is searched is added on a case by case basis to the list of perturbing asteroids. { The goal is to find masses, not to improve the orbital solution of Sect.~\ref{sect:properties} and the dynamical model is not necessarily identical. For example, the number of perturbing asteroids included in the model is not critical for this purpose.}

The final result of this global fit is given in Table~\ref{tab:table_masses}, filtered to SNR > 4.  From visual inspection of the output, four solutions, all with good uncertainty, but with mild convergence issue, have been removed as being clearly wrong with masses comparable to that of Vesta :  (28) Bellona, (92) Undina, (200) Dynamene, (375) Ursula, all solved with a single encounter. To validate further the masses, we compute the density of each target.
While the uncertainty on diameter generally drives the uncertainty on density,  they do not present order of magnitude biases and can be used to identify suspicious mass estimates \citep{2012P&SS...73...98C}. We retrieve the diameter of each asteroid using the \texttt{SsODNet} service\footnote{\url{https://ssp.imcce.fr/forms/ssocard}} \citep{2023A&A...671A.151B}.
We identify seven:
(68) Leto, 
(103) Hera,
(162) Laurentia,
(163) Erigone,
(346) Hermentaria,
(494) Virtus,
(807) Ceraskia
whose density would be higher than 7000\,kg.m$^{-3}$
\citep[i.e., denser than iron meteorites,][]{1998M&PS...33.1231C}. They are maintained in the list for completeness, but must be considered as suspicious. These seven cases were all solved with a single encounter perturber-target.

The masses of Ceres  $(0.47227\times 10^{-09} \pm 0.23\times 10^{-12}) M_\odot$ and Vesta $(0.13056\times 10^{-09} \pm    0.13\times 10^{-12}) M_\odot$ are in excellent agreement with the NASA Dawn's values mentioned above, {within the range of $1.5$ and $2.3$ times our formal uncertainty respectively for Ceres and Vesta.} The mass of Juno is notoriously difficult to estimate because of the rare close approaches and large relative velocities, but with \gaia astrometry alone a solution better than $1\%$ in relative precision is obtained with 20 targets, in perfect agreement with the corresponding solution in Table 6 of \citet{2025AJ....170..353F}.  A fit over a larger number of targets does not significantly improve the solution, whereas it becomes numerically less well-conditioned. When a large number of targets are available, using something between the 15 and 25 best, turned out to be a good compromise. 

In general, with a few exceptions, our analysis, based on a global fitting, and the work of \citet{2025AJ....170..353F} are very similar, the latter having slightly better formal uncertainties thanks to the observations outside the \gdrfour arc. {More precisely, we have compared the 86 solutions in common, and by combining quadratically the two uncertainties, we find that 34 absolute differences of masses are less than one combined sigma, 19 are between 1 and 2 sigmas, 21 between 2 and 3 and 12 differences are larger than 3 sigma. }
But on top of this general remark, the very close agreement for many of the masses in common considerably strengthens the confidence one may have on their estimates. It also demonstrates the overwhelming role of the accurate \gaia measurements, since a (global) solution using only this arc and these astrometric data is nearly as good as one using all the astrometric measurements available from the MPC, including \gfpr. Very likely, with \gdrfive, in a few years, the \gaia weight will be even stronger.

The investigation of \citet{2023AJ....166...93L} built on the \gdrthree and classical astrometry gives masses from single encounters and usually only one and no more than two per perturber. The high-precision data being limited to the arc of \gdrthree, the solution is less accurate, but with several masses compatible with our or \citet{2025AJ....170..353F} estimates and the uncertainties given in these papers. {Two of their masses, (19) Fortuna with (58486) or (88) Thisbe with (26094), are very different from ours although they are given with a formal accuracy of $10\%$.}

\subsection{Independent analysis of (15) Eunomia and (48) Doris}

We take a closer look at the mass estimation for S-type asteroid (15) Eunomia and C-type asteroid (48) Doris through an independent analysis using methods different from those employed {in Sect.~\ref{sect:massfitting}}. Both asteroids have detailed shape models based on lightcurves and AO imaging \citep{2021A&A...654A..56V}, and are therefore well suited for detailed calculations of the photocenter-barycenter offsets without resorting to the spherical approximation used above. 
Another difference is that we carry out a simultaneous inversion where the orbits of the perturbing asteroid and the test asteroids are solved for simultaneously with the mass of the perturbing asteroid.

For computing the photocenter-barycenter offsets for Eunomia and Doris, we utilize the algorithms documented in the literature \citep[e.g.,][]{Muinonen2015,Muinonen2020,Muinonen2022}. We make use of the rotation periods, pole orientations, sizes, and high-resolution shape models by \cite{2021A&A...654A..56V}, For Eunomia, the Multiresolution PhotoClinometry by Deformation (MPCD) size and shape model is defined by 5\,826 vertices configured for 11648 triangles (average angular resolution of $\sim$2.4$^\circ$). For Doris, the highest-resolution size and shape model available is the All-Data Asteroid (ADAM) model that is defined by 578 vertices and 1\,152 triangles (angular resolution of $\sim$7.5$^\circ$). For a given reference epoch, the rotational phase is determined by a least-squares fit to the \gdrfour photometry, incorporating in the optimization both the rotational phase and the slope of a linear disk-integrated photometric phase function. The rms values obtained are 0.020~mag for Eunomia (all 47 photometric points included) and 0.036~mag for Doris (with 72 photometric points, of which 2 points omitted as outliers). The photometric slopes are 1.72$^\circ$ for Eunomia and 1.71$^\circ$
for Doris. According to \cite{2021A&A...654A..56V}, the geometric albedos of Eunomia (S-complex object) and Doris (C-complex object) are $\sim$0.187 and $\sim$0.066, respectively. Based on the work by \cite{MacLennan2026} and \cite{Pentikainen2026}, on one hand, Eunomia's photometric slope value is well within the values obtained for S-complex asteroids with \gaia DR3 photometry. On the other hand, Doris' photometric slope, similar to that of Eunomia, is low but not uncommon for C-complex asteroids. The photocenter-barycenter offsets are then computed for Eunomia and Doris by using the best-fit rotational phases and photometric slopes. For Eunomia and Doris, the offsets vary in the proximity of about 20~km and 10~km, respectively.

The dynamical model used for all the computations include the gravitational perturbations by all planets, the Moon, and Pluto \citep[DE440;][]{2021AJ....161..105P}, and the 16 most massive asteroids \citep[BC430;][]{2017AJ....154...76B}. We note that the perturbations by Eunomia and Doris where excluded when computing their orbits and masses. {Here, we} reject as outliers all observations that have Mahalanobis distances greater than 4. The orbit computations are carried out with the differential-correction algorithm provided by the OpenOrb package \cite{2009M&PS...44.1853G}, which also contains the Markov Chain Monte Carlo algorithm we use for mass estimation \citep[global adaptive scaling with adaptive Metropolis, or GASWAM;][]{2020A&A...633A..46S}.

We use 8 test asteroids for Eunomia (48773, 50079, 84116, 136049, 169975, 298026, 298413, and 298628), and 7 for Doris (11653, 12558,  71024, 72648, 102355, 138738, and 181181). We do not apply any photocenter-barycenter corrections to the test asteroids, because they are too small for any corrections to significantly affect the results. 

The results are shown in Fig.~\ref{fig:eunomiadoris}. For (15) Eunomia we find a mass {$(1.48^{+0.11}_{-0.10})\times10^{-11}\,M_\odot$}, where the credible interval {is equivalent} to $1\sigma$ (left plot in Fig.~\ref{fig:eunomiadoris}). The mass obtained here only with about 5.5 years of Gaia astrometry is well inline with the current best estimates in the literature based on extensive ground-based data \citep{2017AJ....154...76B}, and extensive ground-based data combined with Gaia DR2 astrometry \citep{2022A&A...658A..65S}. 

The resulting mass for (48)~Doris is {$(4.64^{+0.61}_{-0.53})\times10^{-12}\,M_\odot$}, where the credible interval {is equivalent} to $1\sigma$ (right plot in Fig.~\ref{fig:eunomiadoris}). Again, the mass obtained is {well inside the uncertainty range of the until-now best estimates in the literature \citep[e.g.,][]{2021A&A...654A..56V}.}

{The difference between the masses obtained here for Eunomia and Doris and the masses obtained with methods described in Sect.~\ref{sect:massfitting} and reported in Table~\ref{tab:table_masses} differ by less than $2\sigma$ and $3\sigma$, respectively. The differences in both nominal value and formal uncertainty are explained by the different choices in the numbers of test asteroids and in the methodological approaches.}

\section{Binary asteroids} \label{sect:asteroid_satellites}

\begin{figure*}[htpb]
    \centering
    \includegraphics[width=\linewidth]{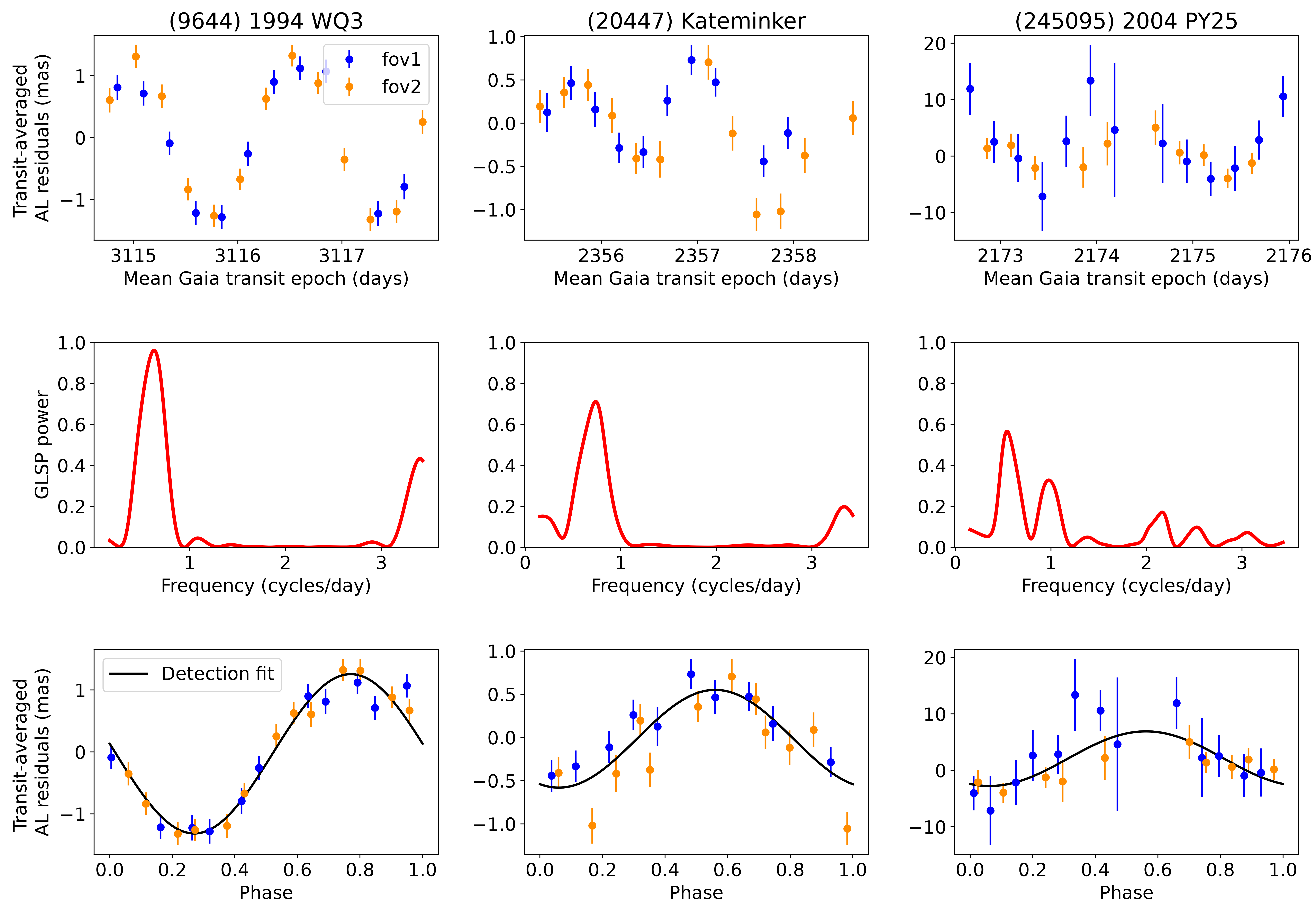}
    \caption{Examples of period detections for three asteroids in \gdrfour. Top: transit-averaged AL residuals as a function of mean Gaia transit epoch, for the WO analysed for each object; blue and orange points correspond to the two Gaia fields of view (fov1/fov2). Middle: Generalised Lomb-Scargle periodogram of the WO shown above, with the adopted period given by the frequency of highest power. Bottom: residuals phase-folded on the best-fit period, with the corresponding sinusoidal fit overplotted (black line). {The error bars represent the standard deviation per transit projected in the AL direction \citep[see Sec 2 in. ][]{liberato2026}.}}
    \label{fig:period_search_cand}
\end{figure*}

We analyse the whole data set of asteroids in \gdrfour looking for periodic fluctuations in the residuals potentially capable of revealing the presence of unknown satellites. The observed wobble is a projection of the photocenter shift in the AL (AL) direction, in other words, a ``minimum'' amplitude. The statistical approach to select significant signals is the same as that exploited for the \gfpr \citep{liberato2026}. We focus on a total sample of 62,898 objects with 10 consecutive transits in a 10-day maximum window of observation (WO). In Fig.~\ref{fig:period_search_cand} we show examples of periodicity detection in \gdrfour astrometric residuals for three favourable signals, with different, but significantly small astrometric errors and good period coverage. These aspects lead to a reliable period detection, represented by the highest peaks in the periodograms and in the phase-folded residuals. 

As some objects have more than one WO, we retain a total of 73\,242 WOs. 53\,841 of them are single-window objects (SWO), and 9\,057 are multiple-window objects (MWO). This sample represents $\sim$31\% more objects and $\sim$22\% more windows than in the FPR search. We adopt the same methods for the combination of the p-value for the MWO and the Benjamini-Hochberg (BH) selection as explained by \cite{liberato2026}.

Results are summarised in Table~\ref{tab:wo_dist}. In total, 2\,486 objects (3\,703 WOs) are statistically selected (see Appendix~\ref{sect:details_satellites} for details). Since the p-value adopted here is only based on a comparison with noise, it cannot be adopted as a single, strict filter. We thus set a False Discovery Rate of 75$\%$, allowing for some lower-probability signals which are, in part, probably spurious. Physical criteria, as explained further below, clean the sample. The number of selected objects represents, at this stage, an increase of more than 70\% with respect to the FPR (1\,448 objects), significantly larger than the increase in the number of analysed objects. This indicates that the \gdrfour astrometry and error model are probably better suited to represent the low-amplitude variations that we search for in the post-fit residuals, for a majority of the studied sample. 

\begin{figure}[htpb]
    \centering
    \includegraphics[width=\linewidth]{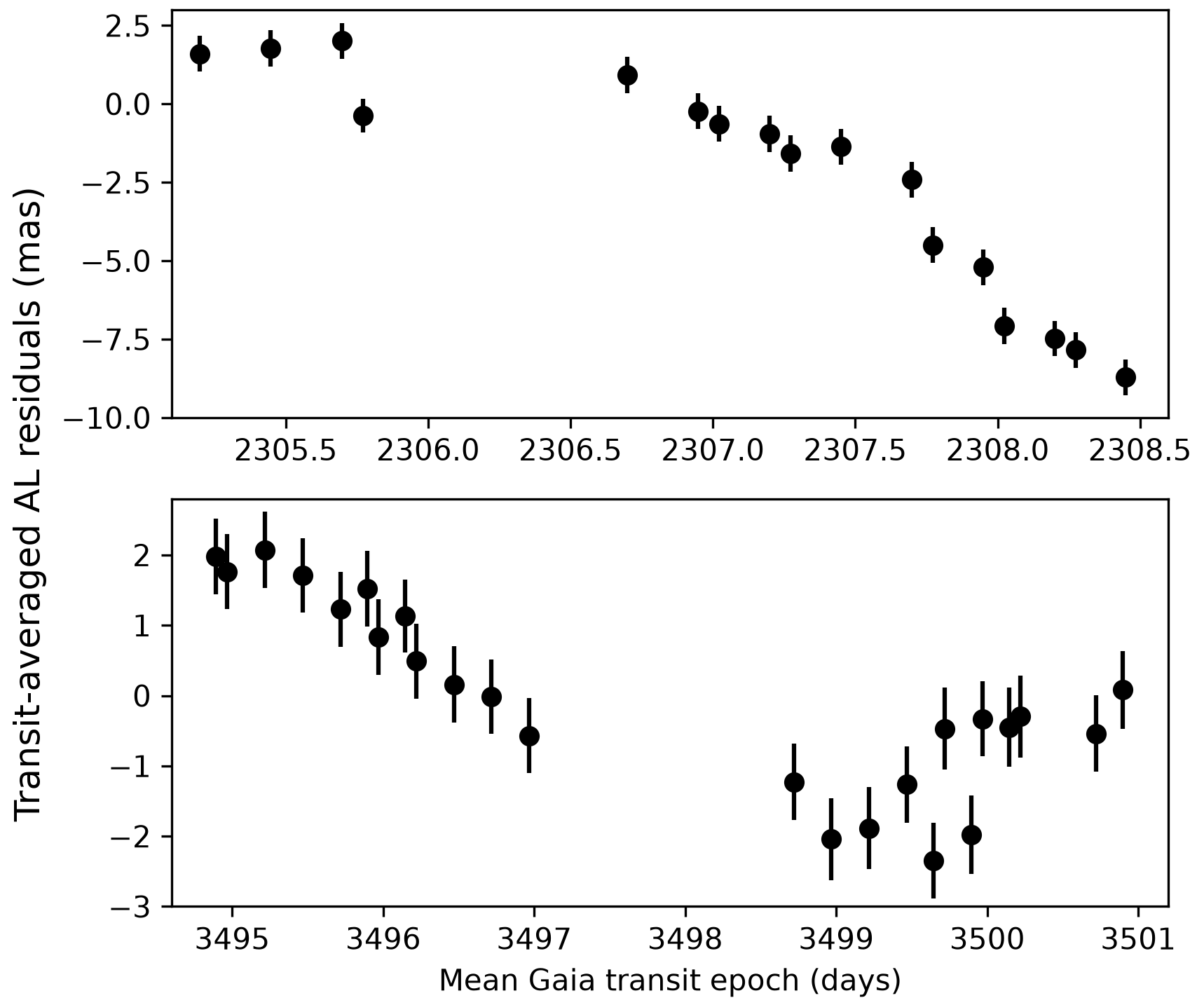}
    \caption{Transit-averaged AL residuals versus mean Gaia transit epoch for the wide binary (1509) Esclangona. Each plot shows one of the two WOs where linear trends were detected for this object.{ The visible linear trends are likely caused by the photocenter wobble due to the presence of the known satellite with an estimated orbital period of about 23 days, much longer than the length of these WOs.}}
    \label{fig:esclangona-trend}
\end{figure}

We also detect linear trends in more than one WO for 25 objects, presented in Tab.~\ref{tab:double_trendy_dr4}. They could represent a fraction of the wobble due to large separation binaries with periods that are too long to be represented within our limit of 10 days exploited here (Fig.~\ref{fig:esclangona-trend}). In fact, for instance, this sample contains the asteroids (317)~Roxane and (1509)~Esclangona, two known wide binaries. 

\begin{table}[b]
\caption{Distribution of WOs, objects and WOs per object in each group, along with the total number of WOs and objects in the DR4 minor bodies' analysed sample.} 
    
    \begin{tabular}{c c c c}
    
    \multirow{2}{1.5cm}{\# of WO per object} & \multirow{2}{*}{\# of WO} & \multirow{2}{*}{\# of objects} & \multirow{2}{2.5cm}{\# of objects selected with BH}\\
    & & &\\\hline
    1   & 53\,841 & 53\,841 & 1\,442\\
    $>$1& 19\,401 & 9\,057  & 1\,044\\\hline
    2 & 15\,794 & 7\,897 & 889\\
    3 & 3\,138 &  1\,046 & 140\\
    4 & 404 & 101 & 12\\
    5 & 65 & 13 & 3\\\hline
   total & 73\,242 & 62\,898 & 2\,486
    \end{tabular}
        \label{tab:wo_dist}
\end{table}

The physical interpretation of the results requires inverting the relation linking the system density (assuming equal-density and equal-albedo components) to the mass ratio  $q$, obtained from the use of Kepler's law and a simple wobble model \citep{hestroffer2010}: $\rho=F(\alpha,T,q;D)$ \citep[eq. 10 in][]{liberato2024}, where $\alpha$ and $T$ represent, respectively, the measured wobble amplitude and period, and $D$ is the surface-equivalent diameter of the two components. 
The function $F$ is then inverted numerically to compute the intervals of $q$ compatible with the measured wobble period and amplitude, a diameter taken from the literature, and a reasonable interval of density $\rho\in[0.8,5.5]\,g\,cm^{-3}$. The inversion of $F$ produced two possible solutions. As $\alpha$ represents a minimum wobble amplitude, a large range of $q$ values becomes possible. This also translates directly into a large range of possible separations $s$. {Since the true wobble can be larger, these are conservative admissible ranges rather than confidence intervals.}

Part of the sample of 2,468 statistically selected objects produces a physical solution, the others requiring a density outside the given range. This physical parameter selection (hereafter called the ''estimate of extremes'', EE) results in 378 binary candidates. This rather conservative selection is expected to drastically reduce the contamination by spurious detections, previously allowed by the statistical selection. 


For asteroids with known rotation axis direction, we can reasonably assume the coplanarity between the asteroid equator and the satellite orbit. The angle between the maximum photocenter displacement and the AL direction can thus be computed and used to derive the amplitude of the wobble from its observed AL projection. This approach (that we call PE for ''pole-constrained estimate'') produces narrower ranges of $s$ and $q$. For PE, we use a more sophisticated parameter estimation based on the Monte Carlo sampling of the $F$ equation. We assume for $T$ and $D$ a Gaussian a priori distribution with a width corresponding to the nominal errors, and a uniform distribution for $\rho$ over the same interval used by the EE.

When the AL direction is nearly perpendicular to the pole--oriented orbital plane, the WO is discarded, because the signal is probably spurious. Also, when WOs corresponding to different orientations of the scan plane are present, the values of $s$ and $q$ of each of the two possible intervals are merged (averaged) if they are equivalent within their error bars. If they are not equivalent, the solution associated with the smallest p-value is selected. When several pole solutions are present, the above procedure is repeated for all of them. This leads to a set of physical parameters for each pole. They are finally tested to identify the best-performing pole by comparing the number of merged WOs and the smallest p-value.

We exploit as a source of pole orientation for the 2\,486 statistically selected objects the DAMIT database \citep{DAMIT}, which provides pole orientation estimates for only 359 of them, {complemented by other 932 from the output} of the photometric inversion of asteroids in \gdrfour\ \citep{DR4-DPACP-272}. This sums to 1\,291 statistically selected objects with a known pole orientation (over 2\,486, $\sim$52\%). As a result, this allows us to select a single pole orientation that appears to better represent the observed wobble. The only exception is the asteroid (2713) Luxembourg, where two different pole solutions lead to separation and size ratio estimates of equivalent quality. Therefore, by the PE, we obtain a list of 494 selected objects. Among them, for the 153 objects also selected by the EE, we retain the PE parameter estimates.

Our final selection contains 718 objects (and 1\,200 WOs), consisting of 494 from PE and 224 from EE. Among them, 13 known binary asteroids are found, namely: (134421) 1998 QT2, (55637) Uni, (47171) Lempo, (31450) Stevepreston, (18301) Konyukhov, (9069) Hovland, (5232) Jordaens, (4337) Arecibo, (2871) Schober, (1967) Menzel, (1879) Broederstroom, (1770) Schlesinger and (720) Bohlinia. The final list of 705 binary asteroid candidates represents twice as many objects as those identified in previous searches and an overlap of about 70\% with respect to the \gfpr. {The only partial overlap has several reasons. We already mentioned above the error model changes, especially for G<16. The new astrometric uncertainties in \gdrfour led to different signal detections eventually beyond the statistical significance threshold adopted, especially for those that were marginal in \gfpr. Different rejection details also eliminated some borderline wobble detections. Hence, the set of \gdrfour binary candidates is complementary to those from previous releases.} The complete lists of candidates and WO properties are provided in the \gaia archive (see Appendix~\ref{A:tables}).

Figure~\ref{fig:amp_peri} summarises the parameter estimates of the signals detected in the WOs of our final sample. The Gaussian-like distribution with a mean around 0.7 mas shows the capabilities of Gaia in detecting signals measured at the limit of the astrometric precision. The measured wobble periods reach$\sim$100~h, due to the limited length of the WOs from Gaia. At the other extreme, the excess of suspicious short periods is not present when only the best significant MWOs (lowest p-value) for a given object are chosen.

\begin{figure}[tpb]
    \centering
    \includegraphics[width=\linewidth]{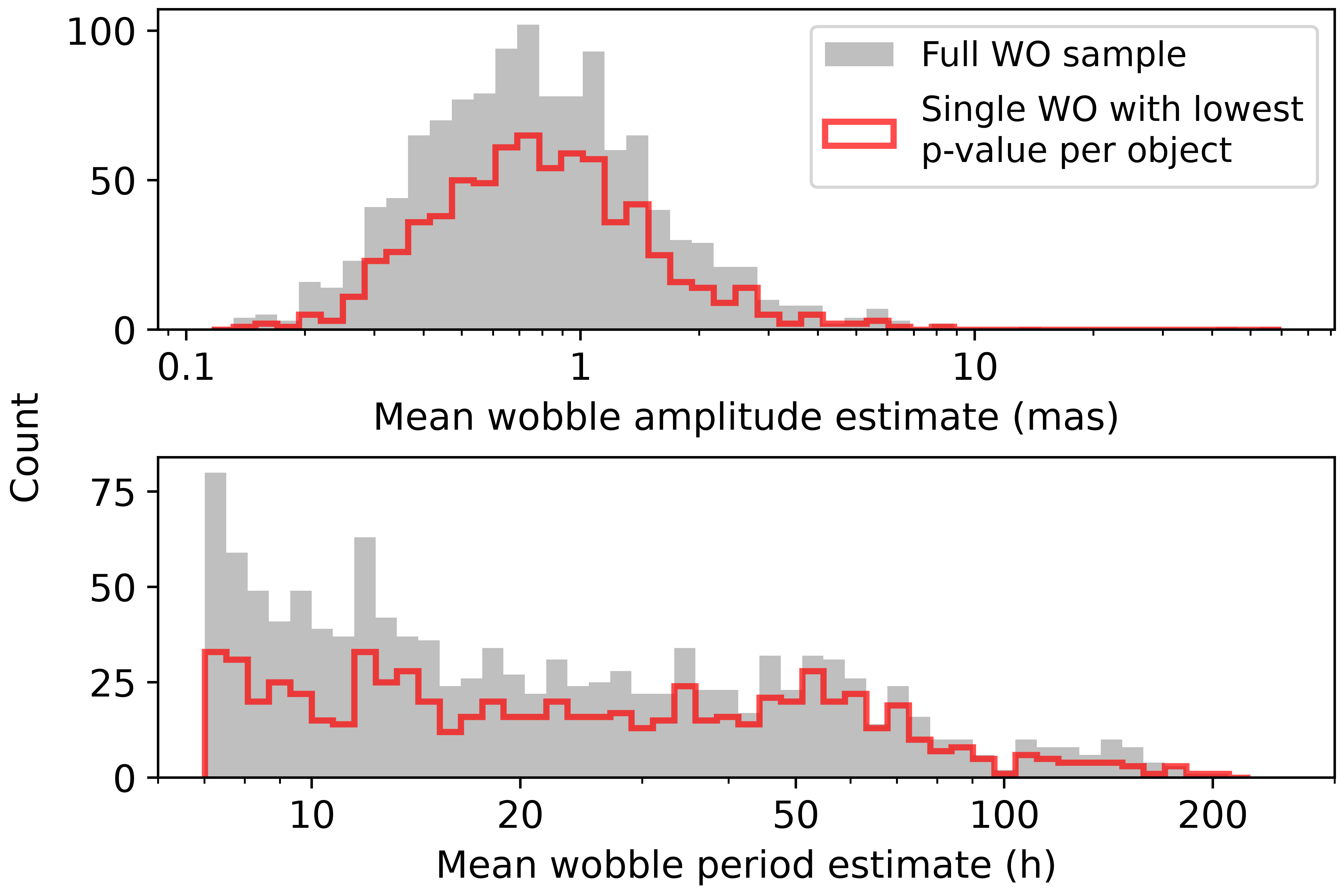}
    \caption{Distributions of the mean wobble amplitude (top) and mean wobble period (bottom) estimated for the 705 binary asteroid candidates. Grey: distribution of all 1\,200 WOs, i.e. every detection retained for MWOs regardless of its p-value, plus the single detection for each SWO. Red: distribution using only one WO per object from the lowest-p-value detection for MWO objects, and the only available detection for SWOs.}
    \label{fig:amp_peri}
\end{figure}


\begin{figure}[htpb]
    \centering
    \includegraphics[width=\linewidth]{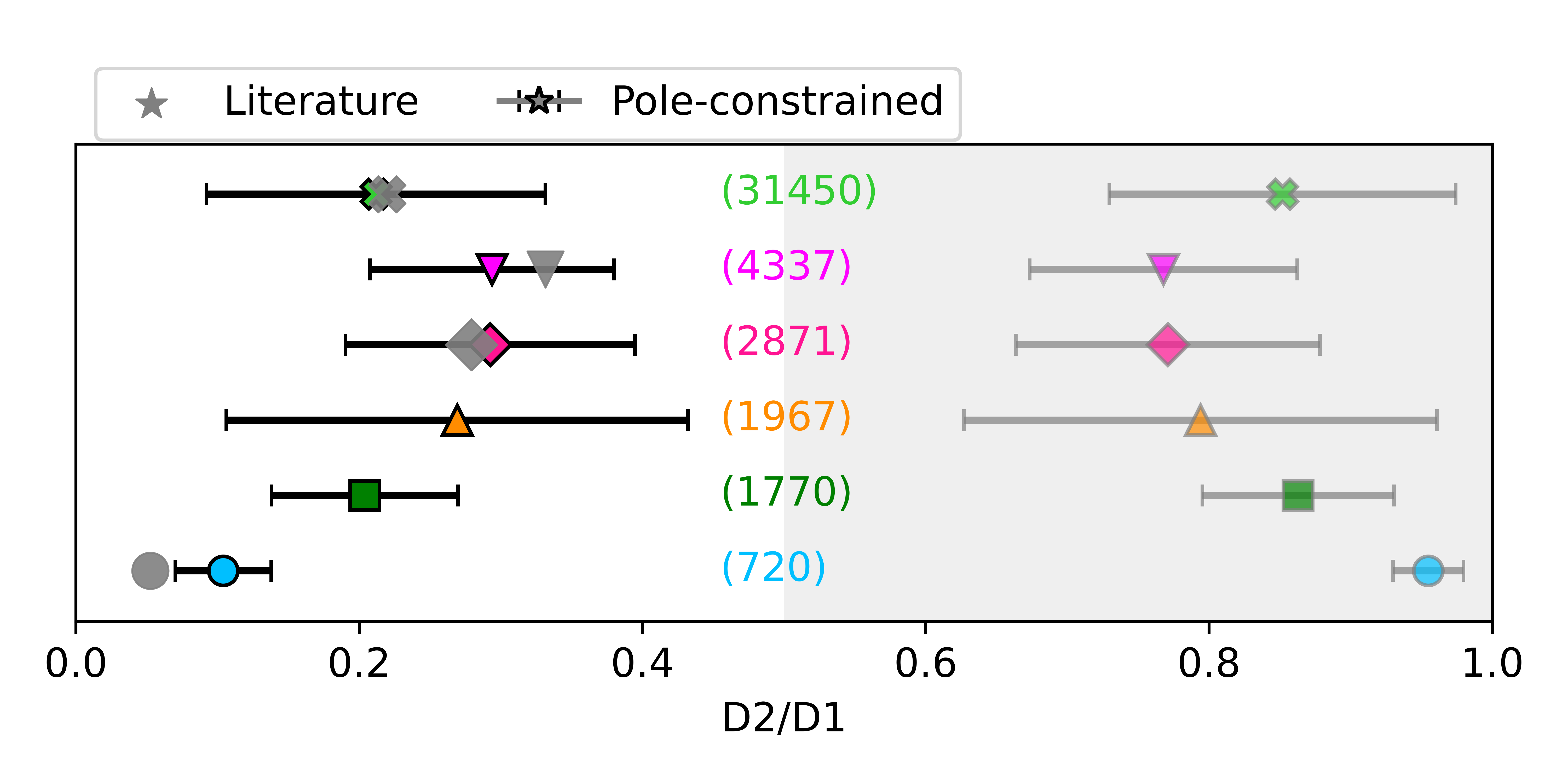}
    \caption{Size ratio intervals for the 6 selected known binaries with physical properties obtained with PE. The gray markers indicate the values from the literature. The black and gray bars with coloured markers show the mean and standard deviation estimates for the two possible intervals of size ratio. The objects (1770) and (1967) do not have size ratio estimates available in the literature.}
    \label{fig:kbin_sizeratio}
\end{figure}

 In Fig.~\ref{fig:kbin_sizeratio}, we show the two size ratio ($q$) ranges compatible with the detected wobble for the 6 known binaries having a pole solution, obtained through PE. The agreement between the literature values and our estimates is clear. Also, the values in the second interval, where size ratios exceed 0.5, are excluded by the match with the known parameters, although they are valid solutions in our model.
\begin{figure}[htpb]
    \centering
    \includegraphics[width=\linewidth]{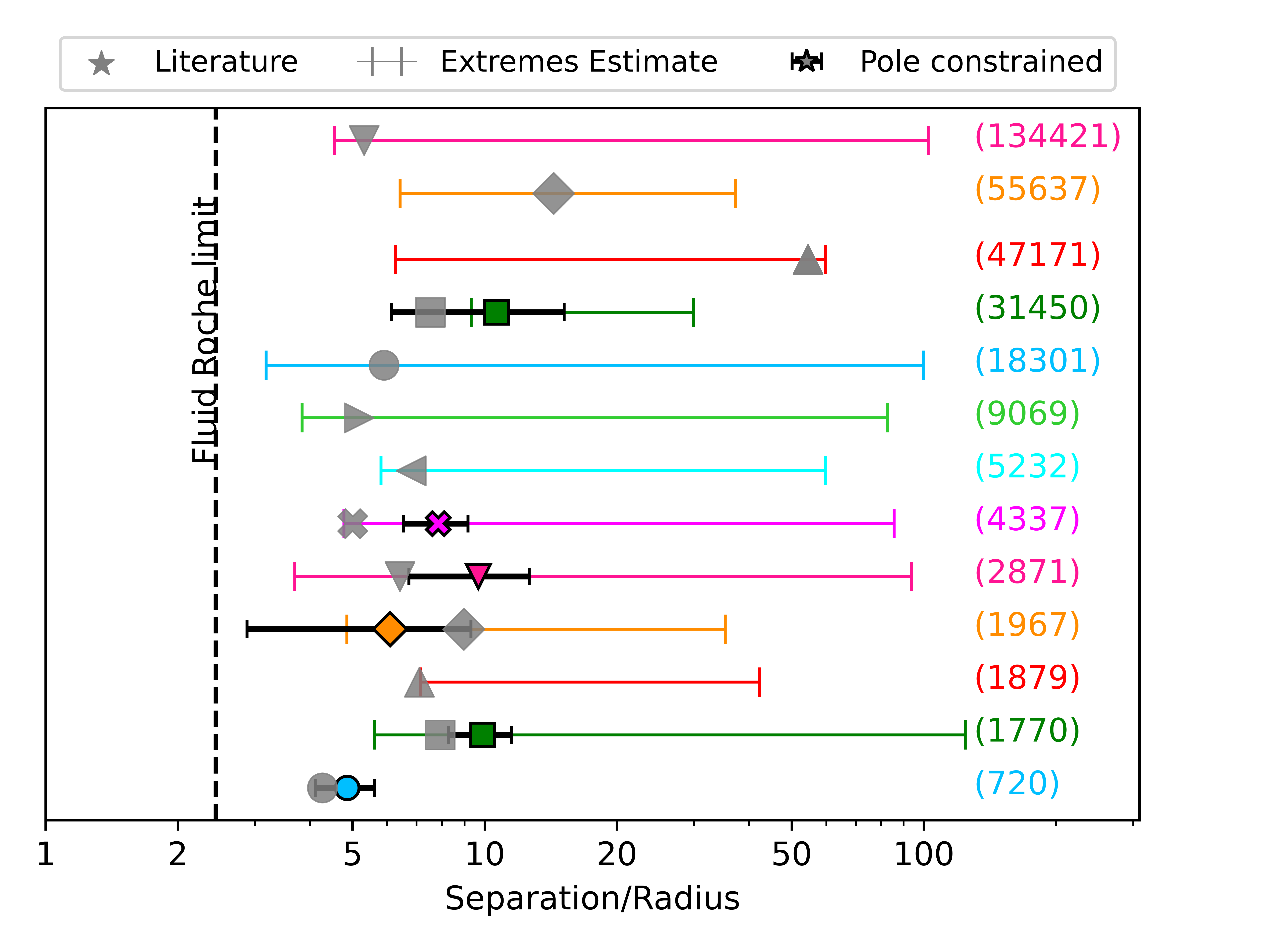}

    \caption{Separation of the known binaries with detected signals. The coloured bars show the results from the extremes estimate (EE), while the black bars with coloured markers show the mean and standard deviation estimates from the pole-constrained estimate (PE) for the interval of possible separations associated with the first interval of size ratios shown in Fig.~\ref{fig:kbin_sizeratio}. {The grey markers indicate the values from the literature, for most objects derived (with assumptions) from other parameters and provided without error bars. For two cases as (4337) and (720), the uncertainties are known, and too small be visible in this plot.}}
    \label{fig:kbin_separation}
\end{figure}
\begin{figure}[ht]
    \centering
    \includegraphics[width=\linewidth]{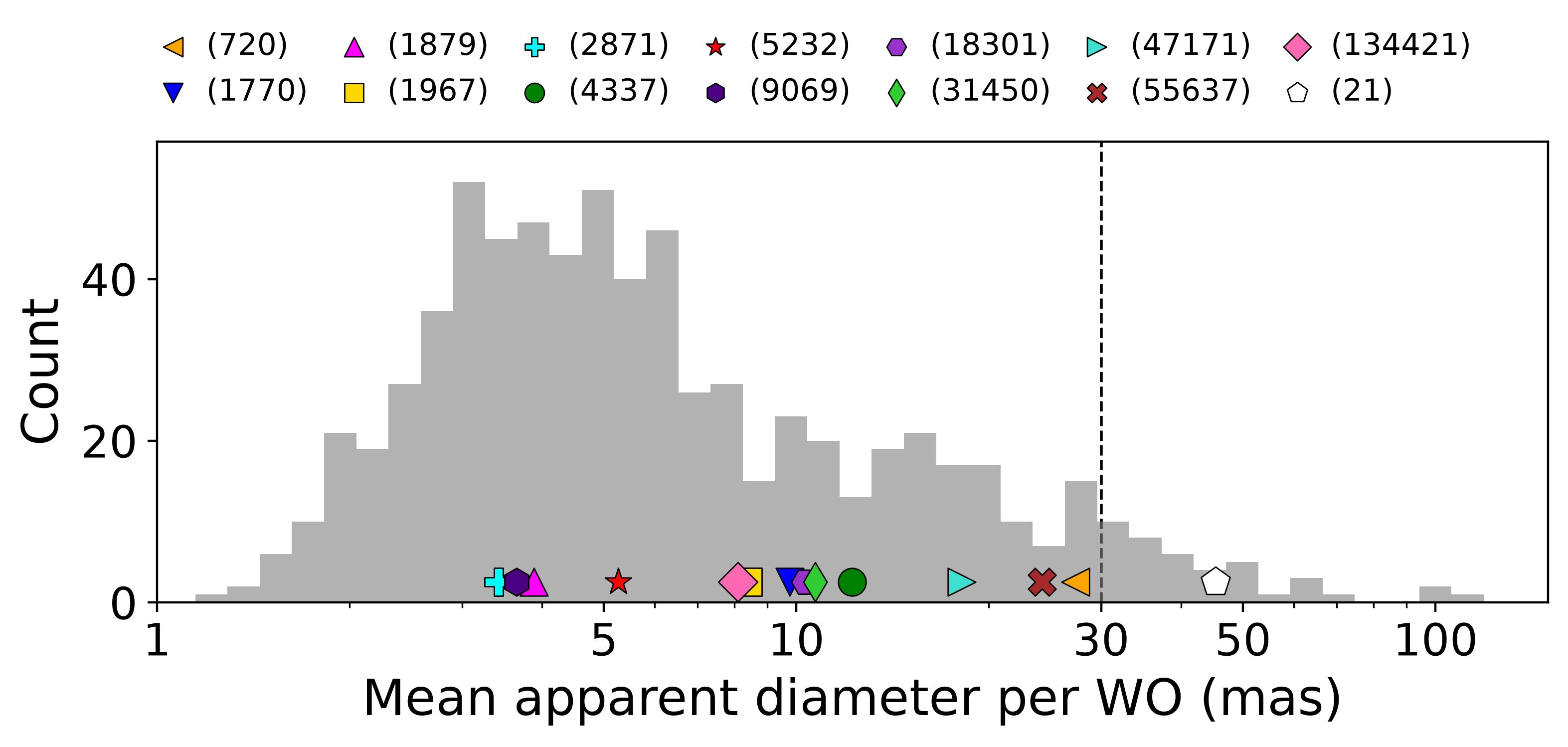}
    \caption{Distribution of the mean apparent diameter per WO for all 718 binary asteroid candidates in \gdrfour. For MWO objects, the apparent size corresponds to the WO with the lowest p-value detection; for SWOs, it is the only available detection. Coloured markers indicate the mean apparent sizes of the 13 known binaries in our sample in the associated WOs with selected signals,{ plus the single asteroid (21) Lutetia in white for comparison (see text)}. The dashed vertical line marks the apparent size at 30 mas, representing an empirical approximate limit for suspicious photocenter offset detection.}
    \label{fig:hist_appsize}
\end{figure}
{However, this comparison is affected in general by the lack of precision in the estimated parameters. For the known binaries, separations and sizes are not always well-determined, and their order of magnitude is usually inferred from other parameters with several assumptions \citep{JohnstonArchive}; in this case, no error bars are provided. Only (4337) and (720) currently have well--determined properties in this small sample, with uncertainties smaller than our standard deviations \citep{Liu24,gorshanov2025testing}.} In Fig.~\ref{fig:kbin_separation} we compare the separation estimates obtained with EE and PE with the values from the literature. We see that EE always encompasses the known binaries' values, showing that these estimates are reliable even if large. Furthermore, PE appears often compatible with the literature within 1-sigma, proving that this new implementation is robust and provides a more constrained interval of separations and size ratios than EE. 

\begin{figure*}[htpb]
    \centering
    \includegraphics[width=0.95\linewidth]{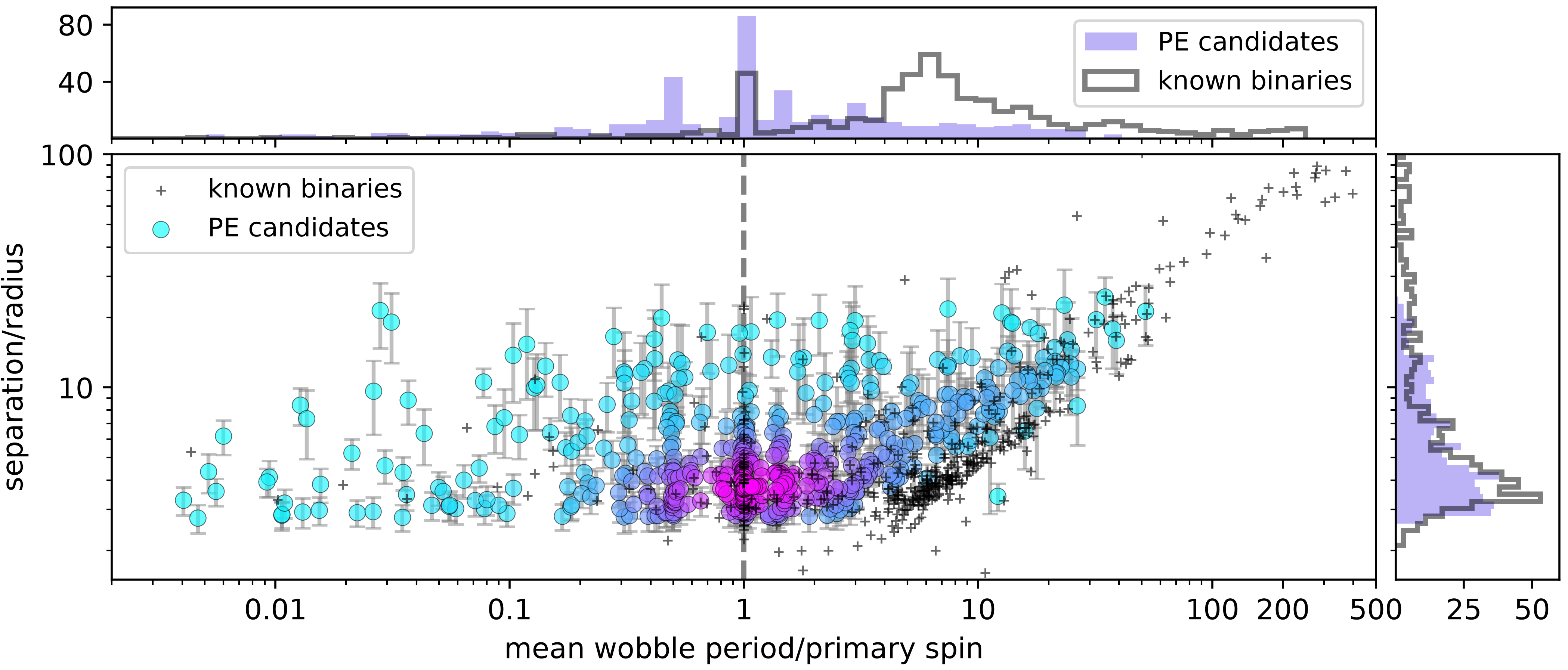}
    \caption{Distribution of the separation-to-radius ratio versus the ratio of the detected wobble average period to the primary spin period for the \gdrfour binary candidates, and the ratio of the orbital period of the satellite to the primary's spin period for the known binaries. The coloured circles represent the PE candidates (coloured by concentration of points) and the black crosses represent the subset of the known binary population with separation/radius up to 100. The vertical dashed line marks a 1:1 ratio between the periods, indicating possibly synchronous binaries. The top and right panels show the marginal distributions of each quantity for PE candidates (filled purple) and known binaries (outlined grey). Wobble period error bars were omitted for better visualisation.}
    
    \label{fig:sep_wob}
\end{figure*}

Figure~\ref{fig:hist_appsize} shows the distribution of the mean apparent diameter computed for each WO (assuming a spherical shape) for the primary of the 718 binary asteroid candidates. The bulk of the candidates lie between about 2 and 30 mas, with the distribution peaking around 3–6 mas and tailing off toward larger apparent diameters. The known binaries are distributed across most of this range, $\sim$4~mas--30~mas. {Beyond this limit, we enter a domain where the measured wobble amplitude is compatible with the expected photocenter offset variations due to large and irregular asteroid shapes, as discussed in \citet{liberato2026}.} The presence in that size range of (21)~Lutetia, an object without companions of sensible size \citep{bertini2012}, seems to support this interpretation. {This does not exclude that a satellite could be present for other large candidates in our sample, but confirms that a binary shape is not the only model compatible with the observed wobble.}

The comparison between the separation-to-radius ratio and the ratio between the mean detected wobble period (i.e., the satellite's orbital period) and the primary spin period is shown in Figure~\ref{fig:sep_wob}, for both the binaries from the PE processing and the known binary population. The separation ratios of our candidates appear capped at $~\sim$30, due to the limit on the WO length.
We also notice that a significant fraction of the known binaries cluster in a narrow range of relative separation, $\sim$3 to $\sim$6, with period ratios between $\sim$4--15. These are the small, fast-rotating binaries in the Near-Earth, Mars-crosser, or the inner main-belt populations, typically discovered through light-curve observations. Our method appears less sensitive to binaries in this configuration, likely due to the low number of consecutive transits within short time spans, the faintness of some objects in this regime, and the small wobble amplitude. Still, a number of our candidates match the distribution of the known binaries within error bars. 

A further feature of the distribution is the pronounced peak in period ratio around 1, seen in both the PE candidates and the known binaries. This feature is mainly associated with the presence of synchronous binaries, along with $\sim$20\% of likely photocenter-offset in single asteroids with apparent size $>$30~mas. A secondary peak at 0.5 is most likely due to detections of a period alias at half the real period.  Overall, our results from the PE candidates appear partially consistent with the known binary population, with a majority of our candidates being compatible with compact systems. The other candidates that we discover lie at separation ratios  8--20, a range where known binaries are comparatively rare, suggesting that Gaia may once again enable access to objects unreachable by other detection techniques.

\section{Planetary satellites} \label{sect:planet_satellites}

\subsection{The Uranian moon system}

\begin{figure*}[hbt]
\centering
\includegraphics[width=0.4\linewidth]{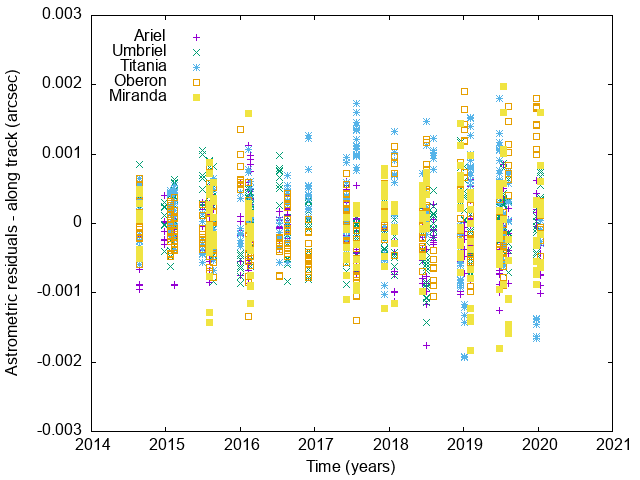}
\includegraphics[width=0.4\linewidth]{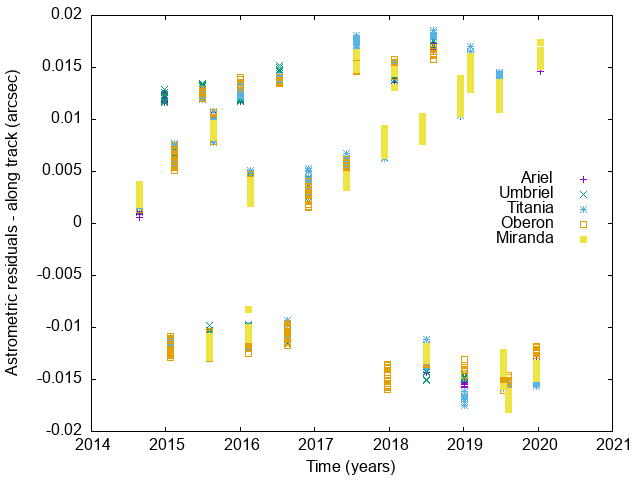}
\caption{Astrometric residuals for the five main Uranian moons using \gdrfour, in the AL direction. Left panel: inter-satellite residuals. Right panel: with respect to the DE442 ephemeris.}
\label{img:Uranian-moons}
\end{figure*}

While Gaia FPR already provided astrometric measurements of natural satellites, \gdrfour substantially expands the list of observed bodies. For the Uranian moon system, \gdrfour now provides astrometric positions of the five main moons: Miranda, Ariel, Umbriel, Titania and Oberon. In total, 1671 observations are now available. The \gdrfour data were analyzed using the NOE code \citep{Lainey2008}, {an N-body code that simultaneously integrates the equations of motion and the variational system, allowing the initial state vectors and physical parameters to be solved for. Observations can then be fitted individually or using inter-satellite coordinates, thereby removing errors in the planet's position}. The post-fit AL residuals are typically within 1-2~mas, which is several times better than the formal uncertainty {given by \gdrfour}. At opposition, this translates to 12-25~km error in the positions of these moons. Figure~\ref{img:Uranian-moons} shows post-fit residuals obtained using an inter-satellite fit (left panel). Such accuracy makes \gdrfour the most precise large dataset available for this system. It will be extremely valuable for constraining tidal effects within the system \citep{Lainey2016, Jacobson-Park2025}.

Interestingly, when residuals are plotted for each moon independently, a clear signal associated with the planetary ephemerides errors emerges. These differences typically reach $\sim$15~mas, even for the most up-to-date ephemerides DE442 published in 2024 from the update of DE440 \citep{Park2021}. They show that \gdrfour can be used to significantly improve the orbit of Uranus by at least an order of magnitude for the current epoch.

\subsection{The Neptunian moon system}

\begin{figure*}[hbt]
\centering
\includegraphics[width=0.4\linewidth]{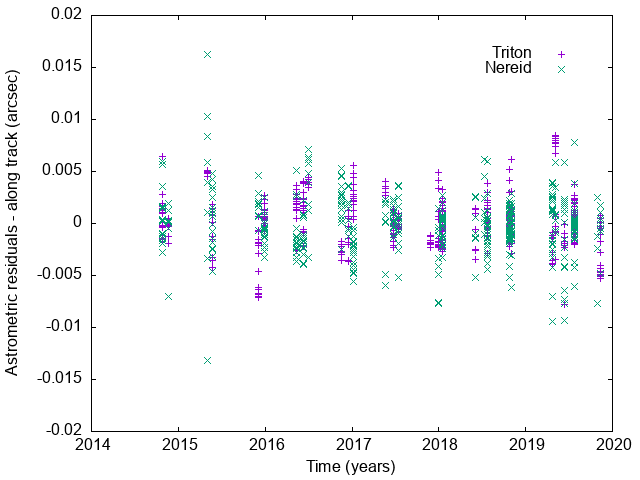}
\includegraphics[width=0.4\linewidth]{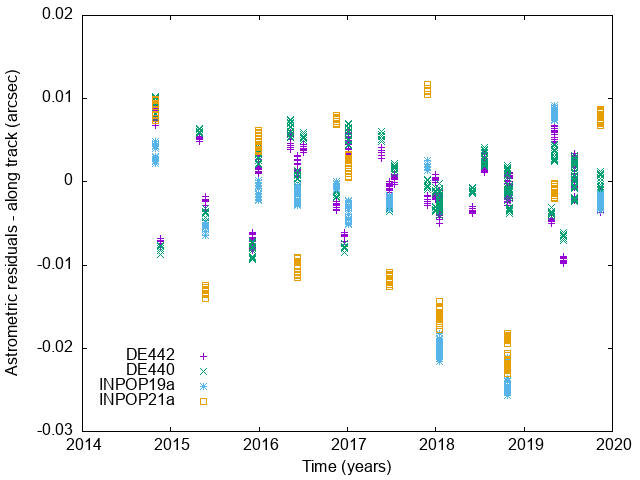}
\caption{Astrometric residuals for Triton and Nereid using \gdrfour, in the AL direction. Left panel: inter-satellite residuals. Right panel: Triton's residuals only, with respect to different planetary ephemerides.}
\label{img:Neptunian-moons}
\end{figure*}

\gdrfour similarly provides astrometric data for three of Neptune’s moons: Proteus, Triton, and Nereid. While the dataset for Proteus is extremely limited, 872 observations are available for the two other moons. The astrometric {precision} is once again remarkably high compared to typical astrometric surveys (within 10~mas for Nereid, AL). {As they are more precise, clear discrepancies emerge for Triton at the level of several mas. Like for the Uranian moons, the ephemeris of Neptune is once again a limitation. In particular, using successively DE440, DE442, INPOP19a and INPOP21a ephemerides (\citealp{2021AJ....161..105P}, \citealp{2019NSTIM.109.....F}, \citealp{2021Inpop21a}) significantly modifies the astrometric residuals as shown in Fig.~\ref{img:Neptunian-moons}. Similar to the Uranian case, this suggests that \gdrfour data can be used to improve Neptune ephemeris.}
\newline

{Again, we can overcome the error on the planetary ephemerides by using inter-satellite fitting. The larger astrometric uncertainty on Nereid, combined with the limitation of only two moons, makes the case a bit harder than with the Uranian system. We solve for both the initial state vectors of Triton and Nereid, as well as the mass of Neptune. The mass obtained for the primary is essentially determined from the Nereid data. It is equal to $6836523.303\,km^3 s^{-2}$ with a formal 1-sigma uncertainty $\sim$1 order of magnitude better than the current estimates $6836527 \pm 10.0$ \citep{Jacobson2009}. While a proper analysis would require solving for more parameters simultaneously, starting with the zonal harmonics and polar orientation of Neptune, it is already clear that \gdrfour is expected to significantly refine the mass estimates of the outermost giant planets in the Solar System.}

\subsection{Pluto-Charon}
\label{sect:pluto-charon}
In \gdrfour, a total of 822 observations are {identified as "Pluto" (not distinguished from Charon)}, corresponding to 107 transits. The G-mag being provided it can be used to identify, among those, the fainter detections (around 16th magnitude) yielding 26 Charon transits. Independently, we computed the a--priori offsets between Gaia astrometry and the barycentre of the Pluto--Charon system, and compared these with the predicted positions of Pluto and Charon relative to the centre-of-mass using the mutual orbit and mass ratio from \cite{buie12}. This astrometric approach recovered the same 26 Charon transits identified by magnitude-based selection. In addition, it identified 62 Pluto detections, including the 26 epochs for which Charon was also detected separately. Furthermore, we identified 19 transits for which the Pluto--Charon separation was smaller than 270 mas (approximately three {times Gaia resolution, in terms of Full Width Half Maximum of the spread function, AC}) and therefore classified these as unresolved (or partially resolved) system transits \citep{Liu24}. Overall, \gdrfour contains 26 transits of resolved Pluto--Charon pairs, 36 Pluto-only transits, and 19 unresolved Pluto--Charon system transits. 

\begin{figure}[h]
\centering
\includegraphics[width=0.9\linewidth]{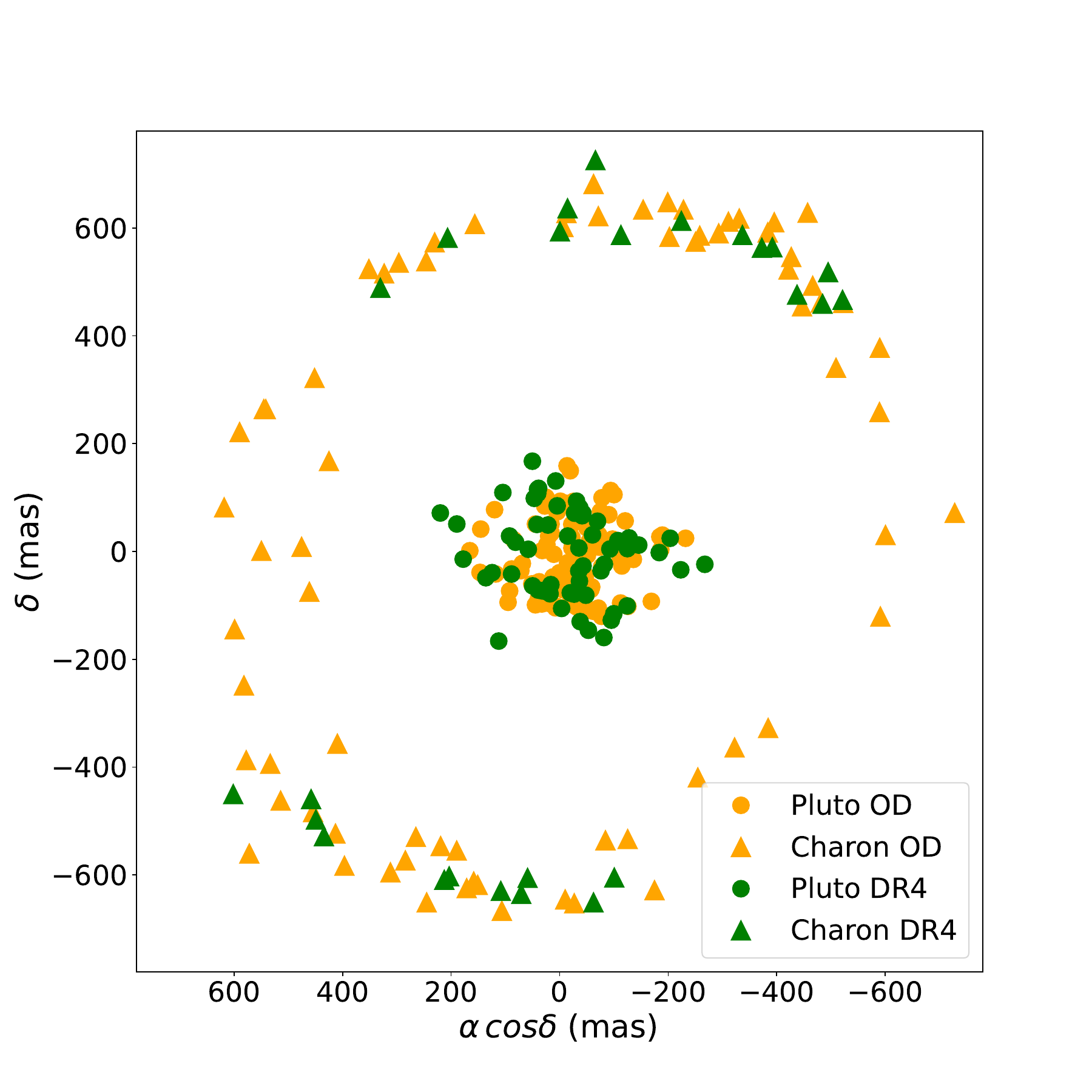}
\caption{Resolved \gdrfour and on-board astrometry (OD) of Pluto and Charon. The origin (0,0) corresponds to the barycentre. }
\label{img:pluto_charon}
\end{figure}

We also explored the data stored in the table of ODs (Appendix~\ref{A:tables}). From these data, we identified 71 pairs of Pluto and Charon detections {(transits on the focal plane in which both are separately observed)}, 16 Pluto-only transits and 1 outlier. Figure~\ref{img:pluto_charon} shows all Pluto--Charon transits from both DR4 and OD, color-coded by data source.

\begin{figure}[ht]
\centering
\includegraphics[width=0.8\linewidth]{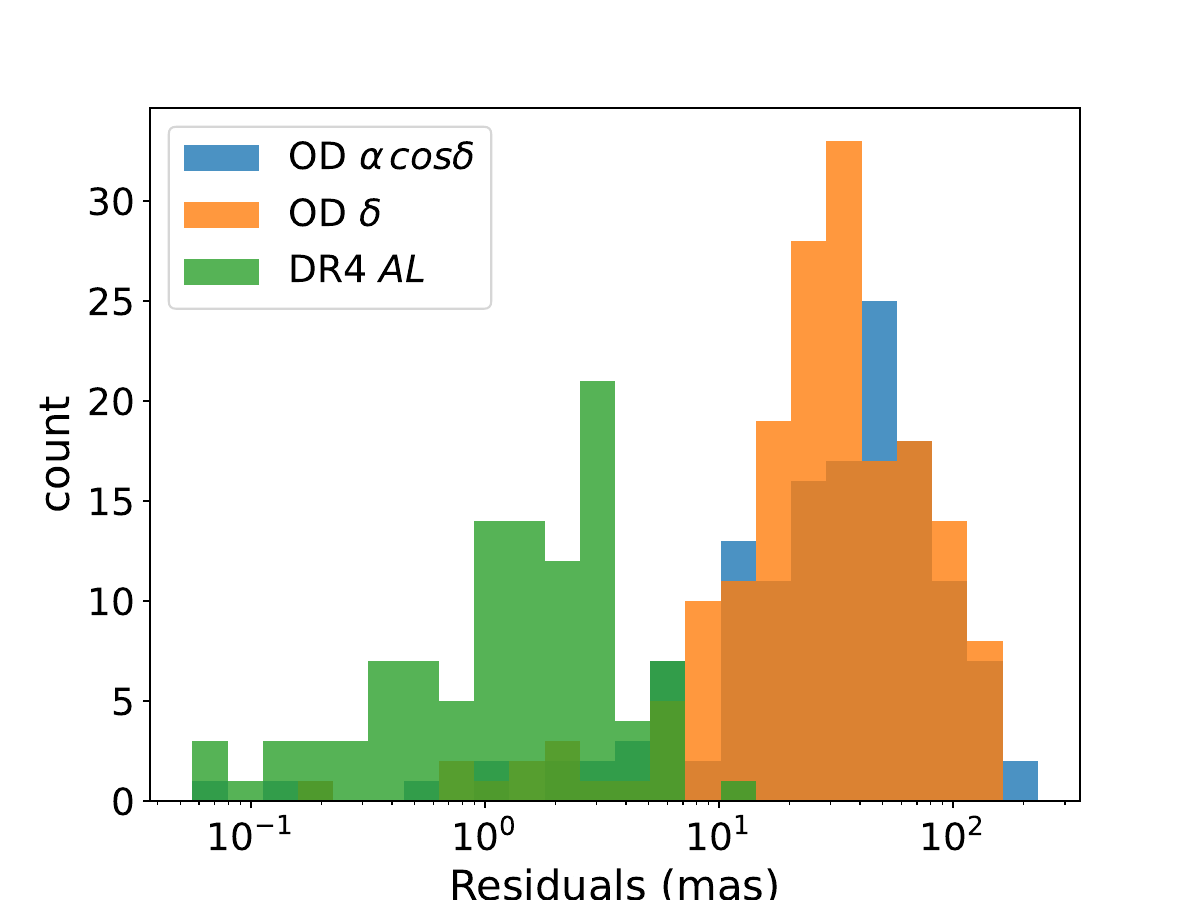}
\caption{Absolute residuals after fitting a mutual Pluto--Charon orbit using all astrometric data. ''OD'' stands for "onboard detections".}
\label{img:pluto_charon_res}
\end{figure}

We used the offsets between all identified transits and the Pluto system barycentre to fit a Keplerian orbit together with the mass ratio $q$ and flux ratio $f$, following the method presented in \cite{Liu24}. Besides, we used the 97 relative positions of all resolved Pluto--Charon transit pairs {(consecutive transits in which there's first Pluto then Charon)} to fit the mutual orbit directly. The results obtained with both approaches are presented in Table~\ref{tab:res}. The post-fit residuals of all astrometric data are shown in Figure \ref{img:pluto_charon_res}. The fitted solutions are remarkably {precise}, showing that Gaia can enable the {precise} derivation of mass ratio in astrometric or resolved binary systems. Nevertheless, these results differ slightly from the orbital solutions reported by \cite{buie12} and \cite{Marina24}. This discrepancy is expected because the \gaia measurements correspond to the photocenter of Pluto, or of the Pluto--Charon system (depending on the resolved or unresolved geometry), rather than their centres of mass. 
{As the solar phase angle is small (<2$^\circ$ during \gaia observations) the photocentre offset by an analytical spherical model is $\sim$0.3 mas in AL, smaller than the measurement uncertainty. Photocentre offsets caused would be caused mainly by the known surface albedo variations.}
\begin{table*}[hpbt]
\caption{Fitted orbital and physical parameters for the Pluto--{Charon} system, from all Gaia astrometry and from the relative astrometry, respectively. \tablefootmark{a}} 
\centering
\begin{tabular}{lllllll}
\toprule
Parameter  &\multicolumn{2}{c}{\cite{buie12}}  & \multicolumn{2}{c}{All (168 transits)} & \multicolumn{2}{c}{Relative (97 transits)} \\ 
\midrule
$P$ (day) & $6.3872273 $ & $ \pm 0.0000003$ & $6.387224$ & $ \pm 0.000003$ & $6.387117 $ & $ \pm 0.000007$ \\
$a$ (km) &$ 19573$ & $ \pm 2$ &$ 19584$ & $ \pm 3.4$ & $19535 $ & $ \pm 4$ \\
$i$ (deg) & $96.218$ & $ \pm 0.008$ & $95.133$ & $ \pm 0.028$ & $94.641$ & $ \pm 0.034$  \\
$\Omega$ (rad) &$ 3.89249$ & $ \pm 0.00012$ &$ 3.88862$ & $ \pm 0.0006$ & $3.8890$ & $ \pm 0.0006$ \\
$L$ (rad) & $4.50177$ & $ \pm 0.00018$  & $4.4943$ & $ \pm 0.003$ & $4.3980 $ & $ \pm 0.0073$\\
$q$ &$ 0.12205$ & $ \pm 0.00034$ &$ 0.12289 $ & $ \pm 0.00005$&  ~~~---  & ~~~--- \\
$f$ & ~~~--- & ~~~--- & $0.1062$ & $ \pm 0.0015$ & ~~~--- & ~~~---\\
\bottomrule
\end{tabular}
\tablefoot{ \tablefoottext{a}{The results are given for a reference epoch of JD = 2452600.5 (TDB) in the ICRF }}
\label{tab:res}
\end{table*}
For example, \cite{buie12} shows such effect in HST data. For \gaia astrometry, we estimate the {albedo-induced} photocentre displacement can reach $\sim$5~mas in AL by adopting surface albedo maps \cite{plutomap} (J. Desmars, private comm.), consistent with our post--fit residuals. This result suggests that a specific analysis of the photocenter shift could be performed in a dedicated study.


\section{Comets} 
\label{sect:comets}

\subsection{General properties}

\begin{figure}
    \centering
    \includegraphics[width=\linewidth]{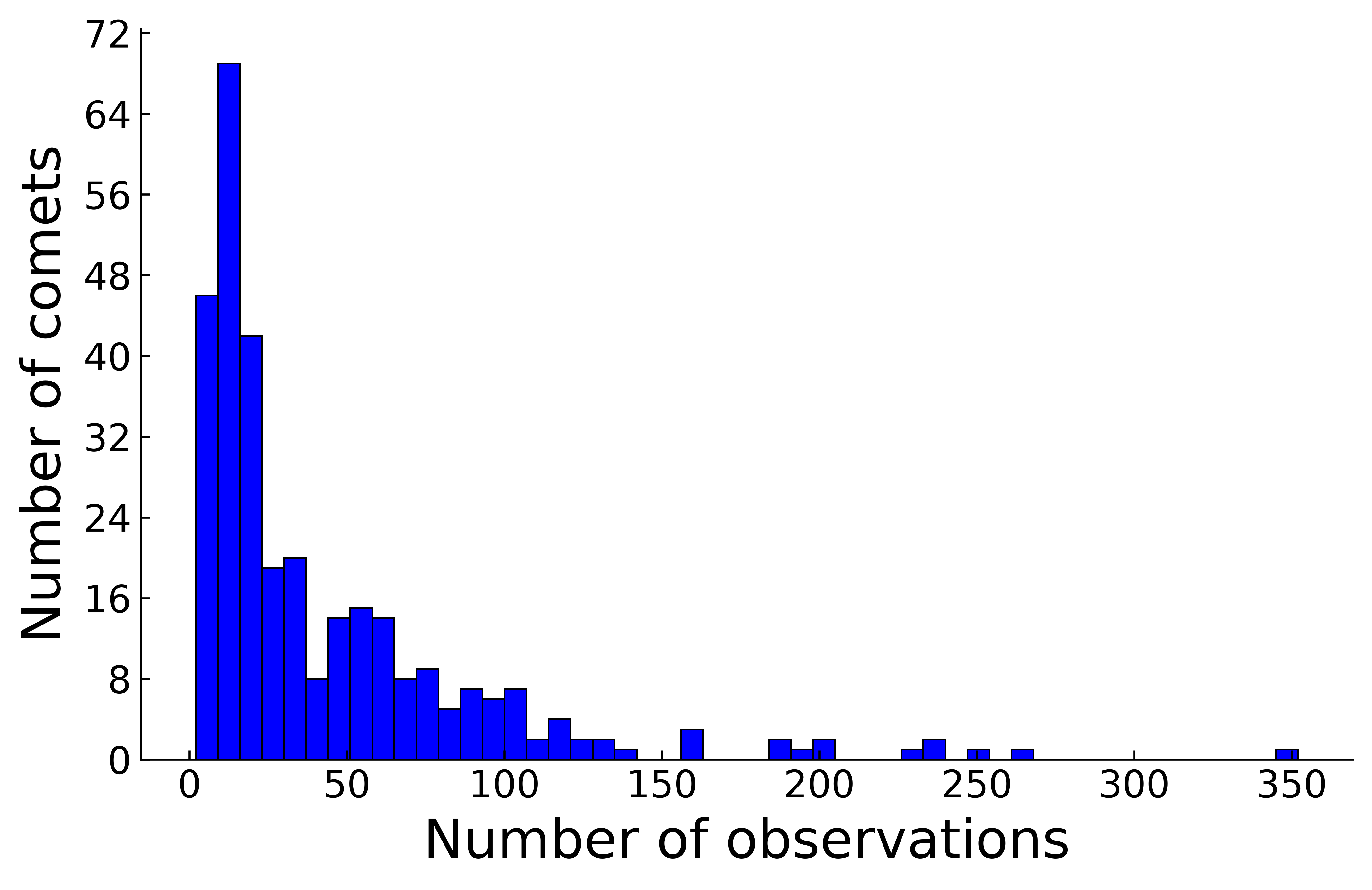}
    \caption{Distribution of the number of observations (individual astrometric measurements) for comets in \gdrfour.}
    \label{fig:comets_obs_distribution}
\end{figure}

\begin{figure}
    \centering
    \includegraphics[width=\linewidth]{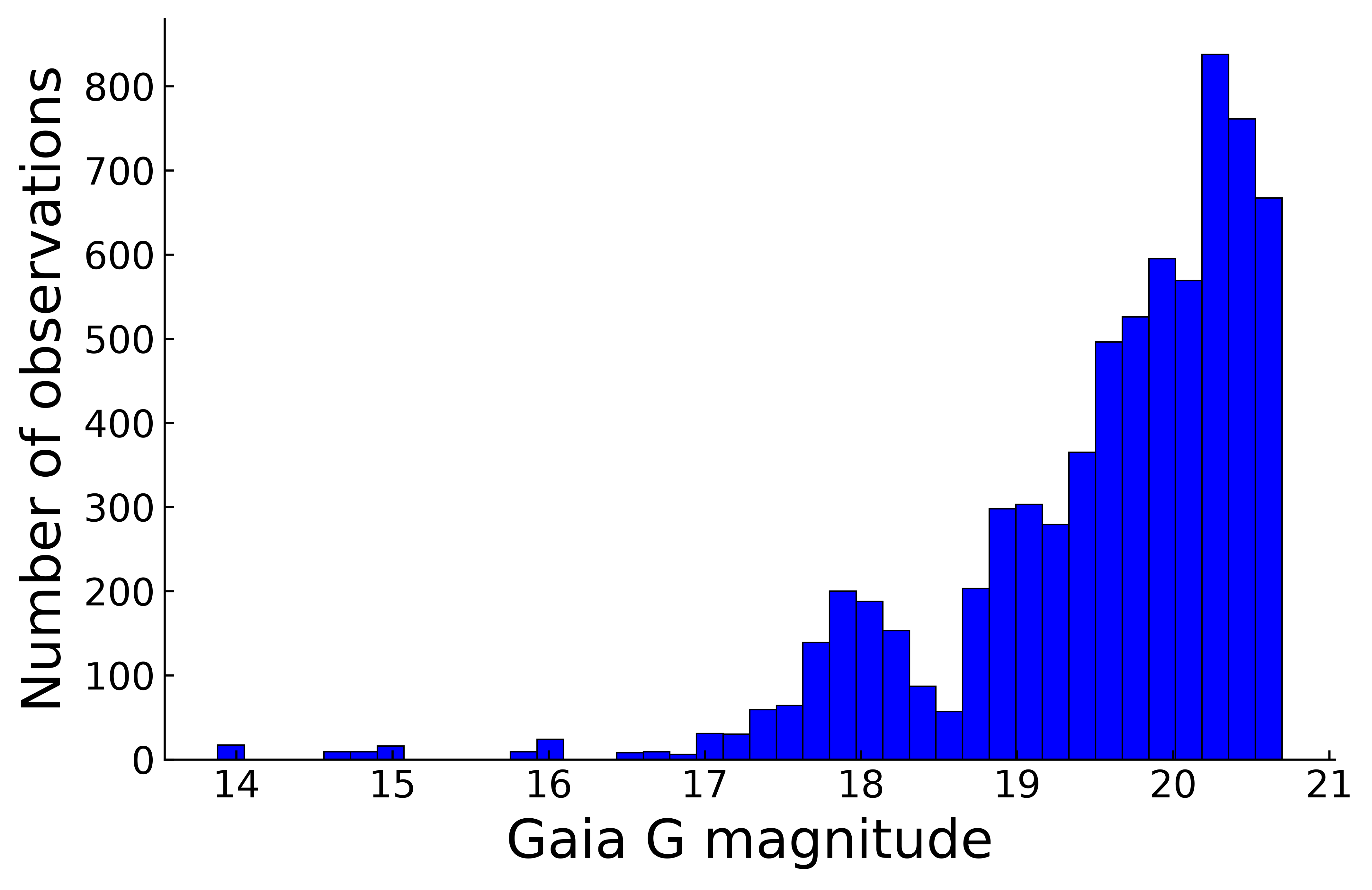}
    \caption{Histogram showing the distribution of G magnitudes for comet transits in \gdrfour.}
    \label{fig:comets_Gmag_distribution}
\end{figure}

As already mentioned in Sect.\ref{sect:general}, \gdrfour includes, for the first time, 13\,474 observations of $314$ comets, ranging from $2$ to $352$ of each of them (Fig.~\ref{fig:comets_obs_distribution}). The sample contains $186$ numbered periodic comets (e.g. $2P/\mathrm{Encke}$), $93$ non-periodic comets, identified by the prefix \emph{C/}, and $35$ unnumbered periodic comets, identified by the prefix \emph{P/}. Four of these $314$ objects are comet fragments, i.e. pieces produced during fragmentation events. Approximately $75\%$ of the comets have fewer than $60$ observations. 
More than $50\%$ of the observations have available G magnitudes (Fig.~\ref{fig:comets_Gmag_distribution}) from G$\sim$13 to 20.7, with the mean being $\sim$19. 

\begin{figure}
    \centering
    \includegraphics[width=\linewidth]{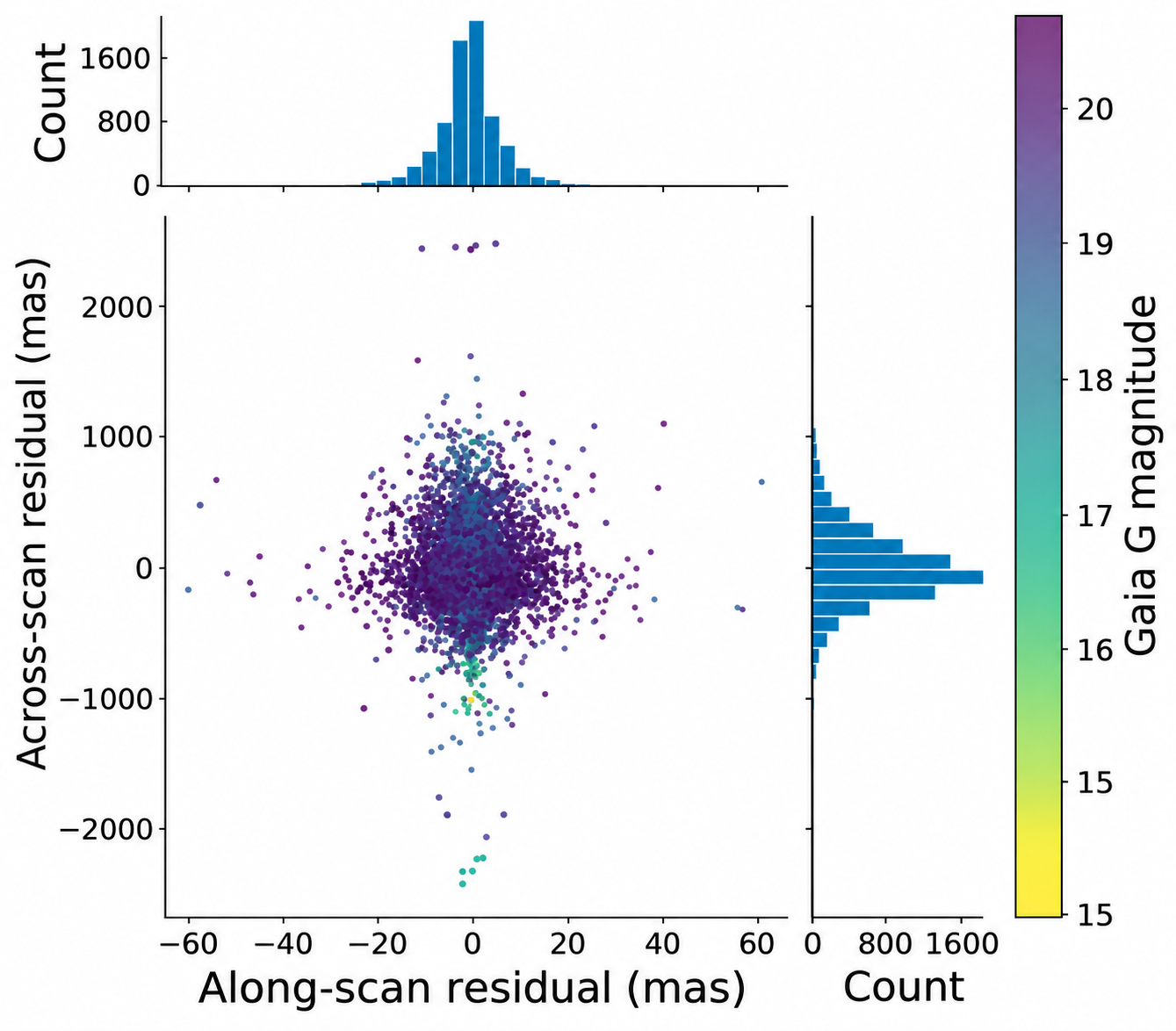}
    \caption{Observed-minus-computed residuals in the AL and AC directions. Each point is color-coded by Gaia G magnitude. The marginal histograms show the distribution of the AC residuals (top) and AC residuals (bottom).}
    \label{fig:comets_gaia_only_residuals}
\end{figure}

Because of the limited number and distribution of Gaia observations available for most comets, a Gaia-only orbital fit could be obtained for $123$ objects: $78$ numbered periodic comets, $38$ non-periodic comets, and $7$ unnumbered periodic comets. Figure~\ref{fig:comets_gaia_only_residuals} shows the AL and AC residuals for the observations selected by the fit. The AL and AC residuals are computed rotating the residuals in right ascension and declination by the scan angle. Figure~\ref{fig:comets_gaia_only_residuals} shows that the residuals are generally well centred around zero, with a much narrower distribution in the AL direction than in the AC direction, as happens for minor planets. Most AL residuals lie within a few tens of mas. No strong dependence on Gaia G magnitude is apparent, although the largest AC residuals are predominantly associated with brighter observations. Overall, the AL residuals are two or three orders of magnitude better than any residuals available from ground- or space- based observations of comets.

We then performed a global orbital fit by combining the Gaia observations with all observations available from the MPC.
{Unlike the asteroid population, cometary orbit determination presents additional challenges due to the often limited temporal coverage of the observations and the possible presence of non-gravitational accelerations. For this reason, a validation of \gdrfour cometary astrometry necessarily incorporates observations available from the Minor Planet Center (MPC). While the \gaia-only fits test the internal consistency of the \gaia measurements, the combined fits evaluate their compatibility with the existing astrometric record over longer observational arcs. The inclusion of ground-based observations is therefore intended specifically as a validation tool, rather than as an extension of the \gaia dataset.}
{For comet astrometry we adopt an orbital fitting procedure independent of the Gaia processing pipeline, which does not currently include a specific model for non-gravitational accelerations. For each comet, we use the orbit provided by the Minor Planet Center (MPC) as the initial solution and first fitted the Gaia observations alone. Before performing the fit, we queried the JPL Small-Body Database to determine whether non-gravitational parameters were available for the object. When available, these parameters were included as free parameters in the dynamical model, following the standard formalism of \citet{Marsden1973} and the asymmetric extension introduced by \citet{YeomansChodas1989}. This approach allows us to account for known non-gravitational effects when evaluating the astrometric residuals, while a systematic search for previously undetected non-gravitational accelerations remains outside the scope of this assessment of \gaia astrometry for comets.}

This strategy substantially increased the number of objects for which a successful fit could be obtained, from $123$ to $251$. The remaining unsuccessful fits are not caused by limitations in the \gaia data, but rather by issues affecting some comet records in the MPC database, such as missing observations, incomplete data, or unreliable reference orbits.

\begin{figure}
    \centering
    \includegraphics[width=\linewidth]{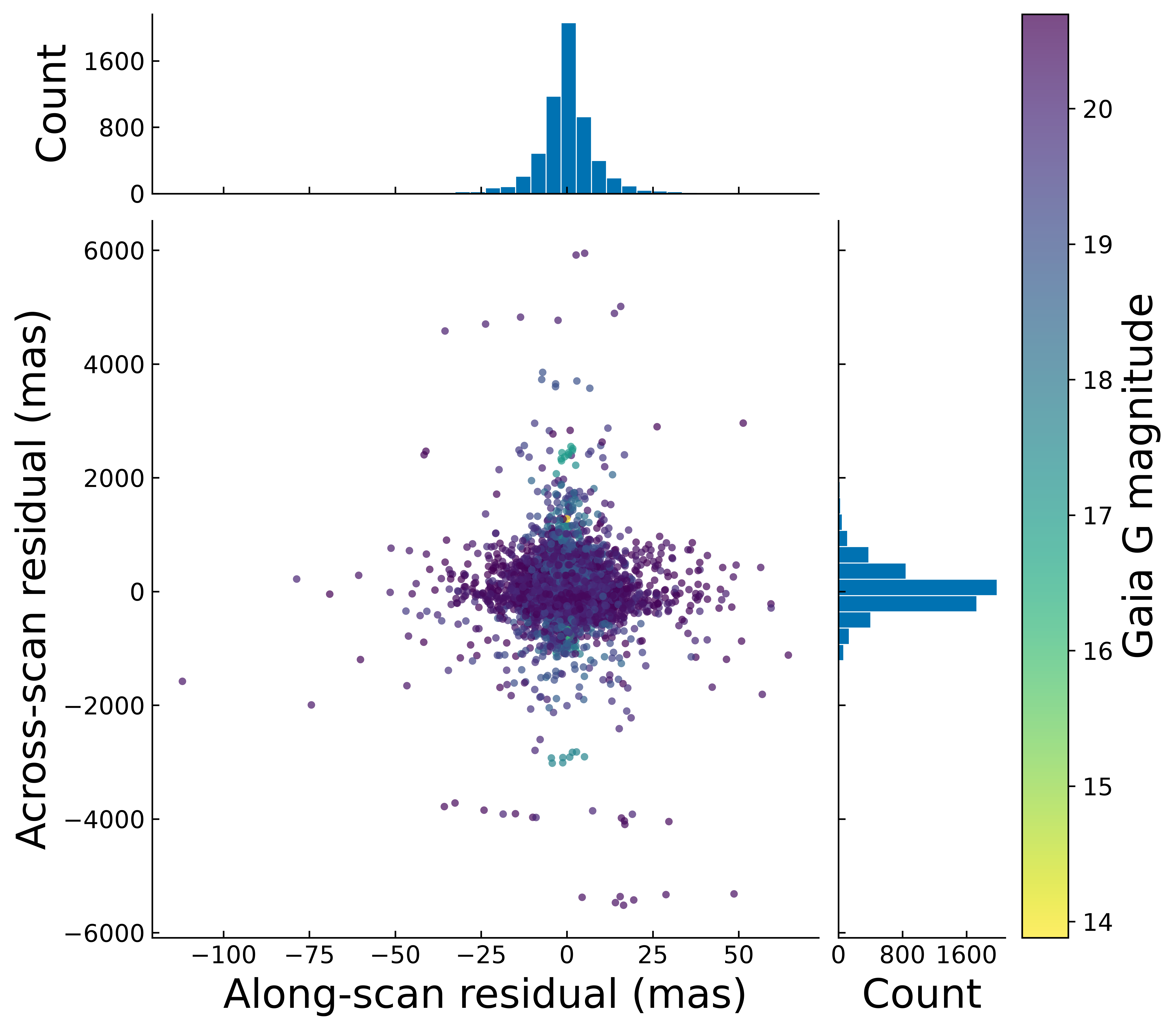}
    \caption{Post-fit residuals in the AL and AC directions for Gaia observations, obtained from the combined orbital fit using both Gaia and ground-based astrometry. Each point is color-coded according to its Gaia G magnitude. The marginal histograms show the distributions of the AL residuals (top) and AC residuals (right).}
    \label{fig:comets_residuals_all}
\end{figure}

\begin{figure}
    \centering
    \includegraphics[width=\linewidth]{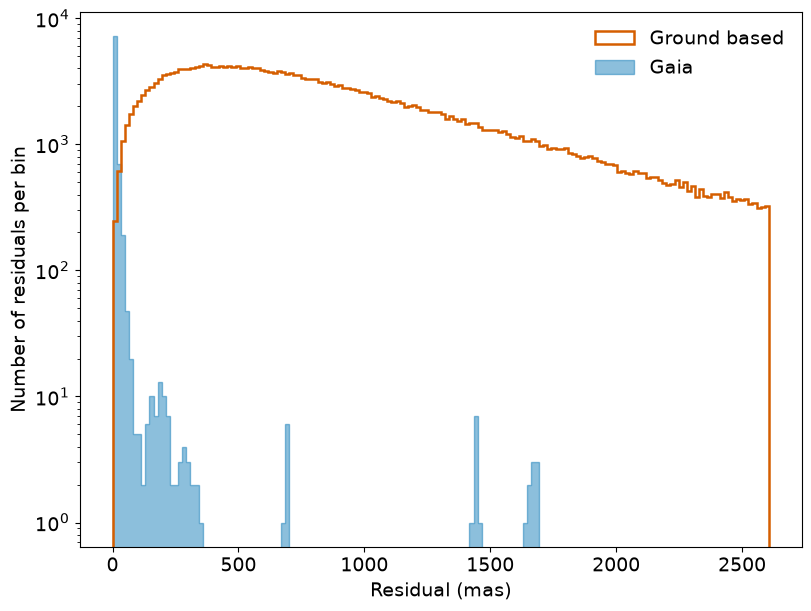}
    \caption{Histogram comparing the absolute values of the Gaia AL post-fit residuals (blue) with the quadratic sum of the post-fit residuals in right ascension and declination for all ground-based observations. Residuals are expressed in mas. For clarity, the largest residuals {probably corresponding to source mis-matches} are not shown; the plotted range contains the central 95\% of the ground-based distribution and at least 99\% of the Gaia distribution.}
    \label{fig:comets_residuals_Gaia_vs_groundbased}
\end{figure}

Figure~\ref{fig:comets_residuals_all} shows the AL and AC residuals for the observations selected by the fit when combining Gaia with all the available observations. The plot is very similar to the one showed in Fig.~\ref{fig:comets_gaia_only_residuals}, with the residuals well centred around zero, with a much narrower distribution in the AL direction than in the AC direction. The distributions of both the AL and AC residuals in Fig.~\ref{fig:comets_residuals_all} are more extended than in the Gaia-only fit, reflecting the larger number of successfully fitted objects and the greater number of observations included in the analysis.

Showing both sets of residuals provides two complementary tests of the Gaia astrometry. The Gaia-only solutions assess the internal consistency of the Gaia observations. The combined solutions instead test the compatibility of the Gaia measurements with the full set of ground- and space-based observations and evaluate their behaviour in a global orbital fit over a much longer observational arc. Together, the two figures (\ref{fig:comets_residuals_all} and \ref{fig:comets_gaia_only_residuals}) show that Gaia observations are both internally precise and consistent with the existing astrometric record.
\begin{figure*}[ht]
\centering
\includegraphics[width=0.4\textwidth]{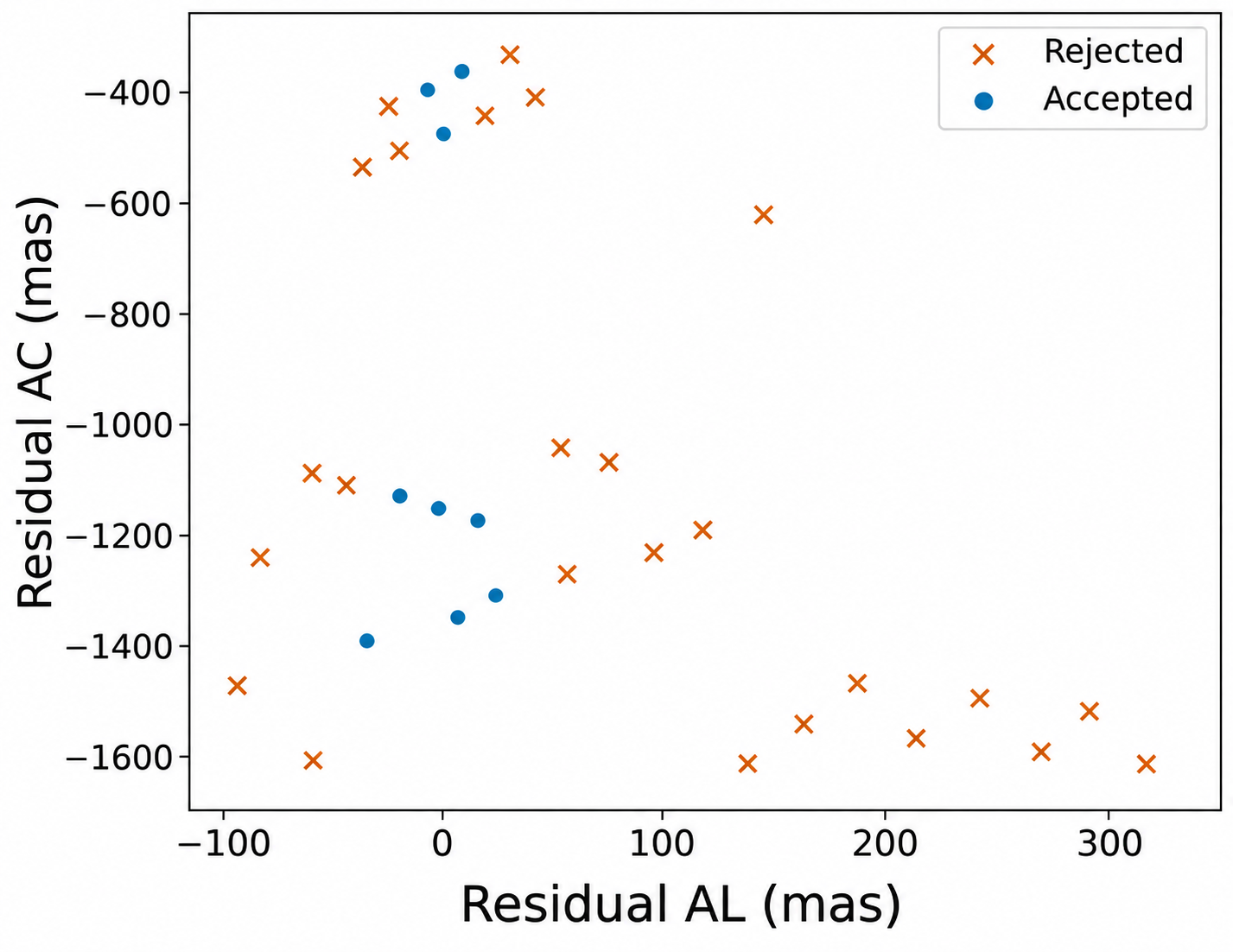}
\includegraphics[width=0.4\textwidth]{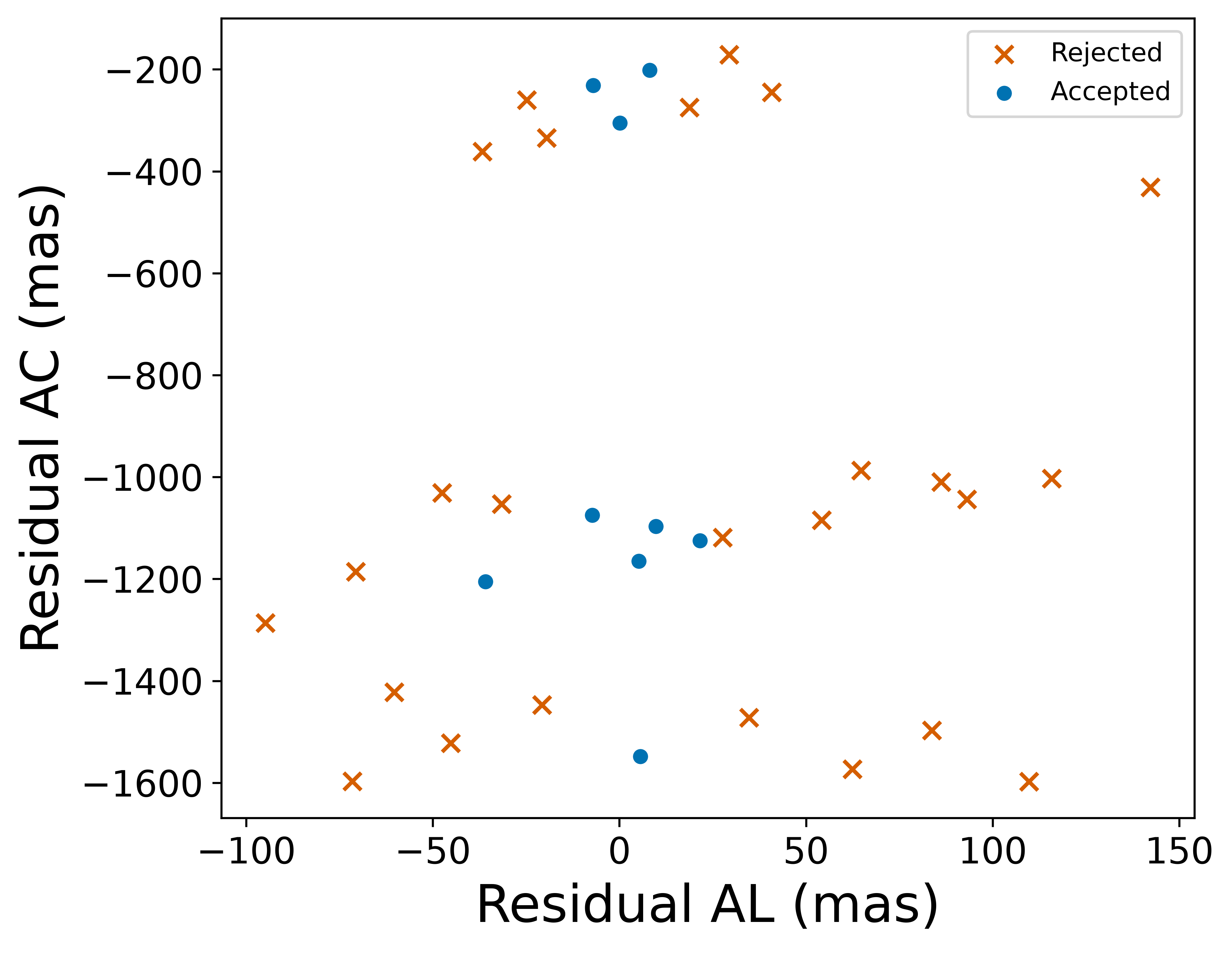}
\caption{Gaia-only astrometric residuals to orbital fit of $391P/Kowalski$ in AL (AL) and
AC (AC) coordinates, without (left) and with (right)
non-gravitational parameters included. Accepted
observations are shown as blue circles, rejected observations as orange
crosses. The AC residuals are essentially unchanged between the two
panels, while the AL residuals contract and center around zero when non-gravitational terms are
included. The large fraction of rejection is probably due to an error model not appropriate for this case, with possible cometary activity affecting the astrometry. This aspect deserves further investigations.}
\label{fig:391P_al_ac}
\end{figure*}
\begin{table*}[ht]
    \centering
\caption{Non-gravitational parameters for 391P, with and without Gaia astrometry.}
\label{tab:391P_ngr}
    \begin{tabular}{lccc}
    \hline\hline
    Solution & Parameter & Value & Significance \\
    \hline
    Without Gaia & $A_1$ & $(6.49 \pm 5.19)\times10^{-6}$ & $1.3\sigma$ \\
                 & $A_2$ & $(1.08 \pm 1.27)\times10^{-6}$ & $0.9\sigma$ \\
    \hline
    With Gaia    & $A_1$ & $(-5.12 \pm 0.28)\times10^{-5}$ & $18.5\sigma$ \\
                 & $A_2$ & $(6.95 \pm 0.58)\times10^{-6}$  & $12.1\sigma$ \\
    \hline
    \end{tabular}
\end{table*}
\begin{table}[ht]
\centering
\caption{AL (AL) and AC (AC) astrometric uncertainties for the $391P$ Gaia observations.}
\label{tab:391P_alac}
\begin{tabular}{lcc}
\hline\hline
 & AL (mas) & AC (mas) \\
\hline
Systematic & 0.05 & 2.3 \\
Random (median) & 6.0 (range 2.4--11.0) & 1224.9 (fixed) \\
Total (median) & 6.0 & 1224.9 \\
\hline
\end{tabular}
\end{table}

Figure~\ref{fig:comets_residuals_Gaia_vs_groundbased} compares the radial ground-based astrometric residuals, computed as
$\sqrt{(\Delta\alpha\cos\delta)^2 + (\Delta\delta)^2}$, with the absolute Gaia
AL residuals for the accepted observations of successfully fitted
comets. The logarithmic count scale highlights the substantial difference
between the two data sets: the Gaia residuals are strongly concentrated near
zero, typically at the level of a few tens of mas, whereas the
ground-based residuals extend to several hundred or several thousand
mas. 

\subsection{The case of 391P/Kowalski}

$391P/Kowalski$ is a short-period Jupiter-family comet discovered in 2006 and recovered at its subsequent apparition in 2019, allowing it to receive its permanent number. It follows a relatively low-eccentricity orbit with a perihelion distance of approximately $4.1$ au and an orbital period of about 10 years. 

To assess whether Gaia astrometry is required to detect non-gravitational
forces acting on comet $391P$, we compare orbital fits performed with and
without the Gaia observations included in the astrometric dataset,
both with a two-parameter radial/transverse non-gravitational model
\citep[][parameters $A_1$, $A_2$]{Marsden1973}.

Table~\ref{tab:391P_ngr} lists the fitted non-gravitational parameters and
their formal 1$\sigma$ uncertainties for the two solutions. Without Gaia,
neither $A_1$ nor $A_2$ is significantly different from zero. Including the
nine Gaia observations increases the significance of both parameters by
more than an order of magnitude, and reverses the sign of $A_1$.

The non-Gaia dataset comprises 265 observations spanning 2007--2025; the
nine accepted Gaia observations span a single apparition in 2017. Despite
their small number, the Gaia observations dominate the determination of
$A_1$ and $A_2$.

In the fit without Gaia, $A_1$
and $A_2$ are strongly correlated with each other ($\rho = -0.72$) and with
the orbital elements, in particular the semi-major axis $a$
($\rho_{A_2,a} = -0.82$) and the eccentricity components $\sim 0.75$ - $0.88$ for both parameters). This
indicates that, without Gaia, the non-gravitational and orbital parameters
are poorly separated: the fit can trade a change in $A_1$/$A_2$ for a
compensating change in the orbit with little cost in $\chi^2$, which is
consistent with the low formal significance obtained in this case.

When Gaia astrometry is included, the $A_1$-$A_2$ correlation drops to
$\rho = 0.04$, and the correlations of $A_2$ with the orbital elements
fall to $|\rho| \le 0.4$. The correlation of $A_1$ with $a$ and the
eccentricity terms remains moderate to strong ($\rho \sim 0.6$-$0.86$),
so some entanglement between $A_1$ and the orbit solution persists; the
reported uncertainty on $A_1$ already accounts for this correlation. The
sign reversal of $A_1$ between the two solutions is consistent with the
small shift in fitted semi-major axis induced by the Gaia astrometry
($\Delta a \sim 4\times10^{-6}$~au) propagating through this residual
correlation.

To understand the leverage exerted by the Gaia observations, we
decomposed the reported per-transit random and systematic error ellipses
(right ascension, declination, and their correlation coefficient) into
AL (AL) and AC (AC). The
results are summarized in Table~\ref{tab:391P_alac}.

The AC uncertainty is essentially constant across all 34 individual CCD
transits and is roughly 200 times larger than the AL uncertainty. The observed
AC residuals of the astrometric fit (up to $\sim$1600~mas) are consistent
with this quoted uncertainty at the $1$-$1.3\sigma$ level and therefore do
not indicate a modelling problem; they simply carry negligible statistical
weight in the fit.

The AL uncertainty, in contrast, is comparable to or smaller than the
ground-based astrometric uncertainties (typically several hundred mas) by
close to two orders of magnitude. As a result, even though the Gaia
observations represent only $\sim$3\% of the total astrometric dataset,
their AL residuals dominate the $\chi^2$ of the fit, and small
improvements in the AL residuals of these nine points are sufficient to
drive large changes in the best-fit non-gravitational parameters. 
{The substantial increase in the formal significance of $A_1$ and $A_2$ demonstrates the strong constraining power of Gaia's high-precision AL astrometry in the combined orbital solution. However, given the small number of high-weight Gaia observations and the sensitivity of the fitted parameters to the adopted astrometric error model, further investigation is needed to establish the robustness of the inferred non-gravitational accelerations}. Given that
this significance is dominated by a small number of very high-weight
observations, we caution that the residual AL scatter of the accepted
Gaia points relative to their $\sim$6~mas formal uncertainty should
continue to be monitored as additional observations become available.

Figure~\ref{fig:391P_al_ac} shows the Gaia-only AL and
AC residuals directly, without (left) and with (right) the
non-gravitational model included in the fit. The AC residuals (vertical
axis) span a similarly large range, roughly $-1600$ to $-200$~mas, in
both panels, consistent with their being dominated by the $\sim$1225~mas
formal AC uncertainty rather than by the force model. The AL residuals
(horizontal axis), by contrast, visibly contract and center around zero once non-gravitational
terms are included: the maximum accepted-plus-rejected AL residual drops
from $\sim$320~mas without non-gravs to $\sim$140~mas with non-gravs,
confirming that it is the AL direction that responds to and is
improved by the non-gravitational model.

{The case of 391P/Kowalski illustrates the potential of Gaia's high-precision astrometry to improve the determination of non-gravitational accelerations when combined with observations covering longer temporal baselines. The identification of previously undetected non-gravitational effects, including those potentially associated with dark comets, requires a dedicated investigation extending beyond the sample of known comets considered here. Similarly, assessing possible systematic effects of unmodeled non-gravitational accelerations on the orbital elements derived by the Gaia processing pipeline would require a broader analysis of the asteroid population. These investigations are beyond the scope of the present validation, but represent promising applications of \gdrfour astrometry.}

\section{Conclusions}
\label{sect:conclusions}
The result of the overall assessment of the quality of the astrometry in \gdrfour is presented, first, by the analysis of the fitted orbits, and of the distribution of residuals. Different independent tools have been used for the orbital fit: besides the pipeline processing, {\tt orbfit} (in Sect.~\ref{sect:general} and \ref{sect:comets}) and two other custom software packages have been employed (Sect.~\ref{sect:masses}) for the global solution and for specific single--object cases. Despite the criticalities associated to the high accuracy of \gaia astrometry, and the subtle differences than may hide in the dynamical and physical models (shape, photocenter shift), all of the them converge to the same positive conclusion about the astrometric quality. The only noticeable discrepancies arise when the model is not accurate enough to match \gaia precision, for instance in the absence of any photocenter--barycenter correction in the computation performed by the \gaia processing pipeline. This is shown to be of relatively high relevance when bright asteroids are considered, {in general for objects reaching several 10s of mas in apparent size. \gaia astrometry is also sensitive to complex shapes significantly departing from spherical, as in the case of (433)~Eros}. 

However, other physical properties of the asteroids stand out, enabling new paths of investigation. This is the case of asteroid masses. While \gfpr data were already used to compute masses, along with all the other available observations here we show for the first time that a very good performance is obtained even by \gaia data alone, despite the obvious limitations due to the restricted time span of the observations. The result is a list of 87 asteroid masses at better than 25\%, including at least 30 asteroids at 5\% level.

Natural satellite astrometry appears to be capable of bringing new constraints to the systems of Uranus and Neptune, that can be exploited directly to improve ephemerides. Particularly striking is the case of Neptune, where an impressive improvement in its mass is expected from the application of the best dynamical models for its moon orbits. The case of the Pluto--Charon system confirms the interest for satellite dynamics, and further strengthen the role of a correct model of the photocenter position (related to  Pluto's surface albedo features, in this case) for an appropriate exploitation of the astrometric accuracy.

For the first time, \gdrfour provides comet data and we show some overall properties. We note that intrinsic differences of the measurement quality may exist with respect to asteroids, especially since a mild activity and a formation of an coma, close to the solid body, may interfere with the astrometry. However, \gaia can also be relatively insensitive to such effects, especially if the central condensation stands out clearly from the surroundings. The result is the presence of some residuals that are clearly larger than the nominal error for comets, but within a bulk sample of data that remains typically two or three orders of magnitude better than the astrometry in the archives. The potential of comet astrometry is showcased impressively by the application to 391P/Kovalski, implying that detailed studies of the orbital fit can profitably exploit \gdrfour to refine the measurement of the effect of comet activity on their dynamics.

Finally, the capabilities of \gaia in discovering new asteroid satellites, thus reducing the current bias in our knowledge of the population, are demonstrated by the results of the most important and most fruitful search so far, resulting in a table of 718 candidates. A new approach to the determination of their physical parameters, when a rotation pole is available, permits a more direct comparison to the properties of known binaries that appear in the sample, confirming the solidity of the approach. 

In conclusion, \gaia totally fulfilled the expectations for the nominal mission. Some aspects, for which it was difficult to anticipate the performance (such as satellite or comet astrometry) also appear to be matching \gaia standards, opening new possibilities of investigation. The current scientific potential of the astrometry is solidly established. It will only be improved by the the next and final release that, with a new complete processing and calibration, will cover the whole 10--years of data, double than \gdrfour, but build on its solid ground.

\begin{acknowledgements}
This work presents results from the European Space Agency (ESA) space mission {\it Gaia}. {\it Gaia} data are being processed by the {\it Gaia} Data Processing and Analysis Consortium (DPAC). Funding for the DPAC is provided by national institutions, in particular the institutions participating in the {\it Gaia} Multilateral Agreement (MLA). The {\it Gaia} mission website is \url{https://www.cosmos.esa.int/gaia}. The {\it Gaia} archive website is \url{https://archives.esac.esa.int/gaia}. The detailed list of acknowledgements for the {\it Gaia} mission and data processing can be found in \citet{DR4-DPACP-297} and at \url{https://gea.esac.esa.int/archive/documentation/GDR4/Miscellaneous/sec_acknowl}. Instructions for how to acknowledge the use of {\it Gaia} data are given at \url{https://www.cosmos.esa.int/web/gaia-users/credits}. 

L. Liberato and P. Tanga acknowledge support by the project GaiaMoons of the Agence Nationale de la Recherche (France), grant ANR-22-CE49-0002.
This work made use of LTE's SsODNet VO service (\url {https://ssp.imcce.fr/webservices/ssodnet/}) and of the following software: 
Astropy, a community-developed core Python package for Astronomy \citep[\url{http://www.astropy.org}]{ astropy:2013, astropy:2018},
astroquery, an astronomical web-querying package in Python \citep[\url{https://astroquery.readthedocs.io/en/latest/}]{2019AJ....157...98G},
Jupyter (\url{https://jupyter.org/}), 
Matplotlib \citep[\url{https://matplotlib.org}]{Hunter:2007},
SciPy \citep[\url{https://www.scipy.org}]{scipy:2020}, 
NumPy \citep[\url{https://numpy.org}]{numpy:2020},
and TOPCAT \citep[\url{http://www.starlink.ac.uk/topcat/}]{taylorTOPCATSTILStarlink2005}.

\end{acknowledgements}

\bibliographystyle{aa} 
\bibliography{general, dpac, orbits, pvp, dr4-papers} 

@article{DR3-DPACP-150,
author = {{Tanga}, P. and {Pauwels}, T. and {Mignard}, F. and {Muinonen}, K. and {Cellino}, A. and {David}, P. and {Hestroffer}, D. and {Spoto}, F. and {Berthier}, B. and {Guiraud}, J. and {Roux}, W and {Carry}, B. and {Delbo}, M ans {Dell'Oro}, A. and {Fouron}, C and {Galluccio}, L and {Jonckheere}, A and  {Klioner}, S. A. and {Lefustec}, Y and {Liberato}, L},
title = "{Gaia Data Release 3: The Solar System survey}",
         year = 2023,
        month = jun,
       volume = {674},
          eid = {A12},
        pages = {A12},
          doi = {10.1051/0004-6361/202243796},
archivePrefix = {arXiv},
       eprint = {2206.05561},
 primaryClass = {astro-ph.EP},
       adsurl = {https://ui.adsabs.harvard.edu/abs/2023A&A...674A..12T},
journal = {\aap}
}

@article{DR2-DPACP-32,
	Adsurl = {https://ui.adsabs.harvard.edu/abs/2018A&A...616A..13G},
	Archiveprefix = {arXiv},
	Author = {{Gaia Collaboration} and {Spoto}, F. and {Tanga}, P. and {Mignard}, F. and {Berthier}, J. and {Carry}, B. and {Cellino}, A.},
	Doi = {10.1051/0004-6361/201832900},
	Eid = {A13},
	Eprint = {1804.09379},
	Journal = {\aap},
	Month = aug,
	Pages = {A13},
	Primaryclass = {astro-ph.EP},
	Title = {{Gaia Data Release 2: Observations of solar system objects}},
	Volume = {616},
	Year = 2018}

@article{DR1-DPACP-18,
	Adsurl = {http://adsabs.harvard.edu/abs/2016A%26A...595A...1G},
	Archiveprefix = {arXiv},
	Author = {{Gaia~Collaboration} and {Prusti}, T. and {de Bruijne}, J.H.J. and {Brown}, A.G.A. and {Vallenari}, A. and {Babusiaux}, C. and {Bailer-Jones}, C.A.L. and {Bastian}, U. and {Biermann}, M. and {Evans}, D.W. and {Eyer}, L. and {Jansen}, F. and {Jordi}, C. and {Klioner}, S.A. and {Lammers}, U. and {Lindegren}, L. and {Luri}, X. and {Mignard}, F. and {Milligan}, D.J. and {Panem}, C. and {Poinsignon}, V. and {Pourbaix}, D. and {Randich}, S. and {Sarri}, G. and {Sartoretti}, P. and {Siddiqui}, H.I. and {Soubiran}, C. and {Valette}, V. and {van Leeuwen}, F. and {Walton}, N.A. and {Aerts}, C. and {Arenou}, F. and {Cropper}, M. and {Drimmel}, R. and {H{\o}g}, E. and {Katz}, D. and {Lattanzi}, M.G. and {O'Mullane}, W. and {Grebel}, E.K. and {Holland}, A.D. and {Huc}, C. and {Passot}, X. and {Bramante}, L. and {Cacciari}, C. and {Casta\~{n}eda}, J. and {Chaoul}, L. and {Cheek}, N. and {De Angeli}, F. and {Fabricius}, C. and {Guerra}, R. and {Hern\'{a}ndez}, J. and {Jean-Antoine-Piccolo}, A. and {Masana}, E. and {Messineo}, R. and {Mowlavi}, N. and {Nienartowicz}, K. and {Ord\'{o}\~{n}ez-Blanco}, D. and {Panuzzo}, P. and {Portell}, J. and {Richards}, P.J. and {Riello}, M. and {Seabroke}, G.M. and {Tanga}, P. and {Th\'{e}venin}, F. and {Torra}, J. and {Els}, S.G. and {Gracia-Abril}, G. and {Comoretto}, G. and {Garcia-Reinaldos}, M. and {Lock}, T. and {Mercier}, E. and {Altmann}, M. and {Andrae}, R. and {Astraatmadja}, T.L. and {Bellas-Velidis}, I. and {Benson}, K. and {Berthier}, J. and {Blomme}, R. and {Busso}, G. and {Carry}, B. and {Cellino}, A. and {Clementini}, G. and {Cowell}, S. and {Creevey}, O. and {Cuypers}, J. and {Davidson}, M. and {De Ridder}, J. and {de Torres}, A. and {Delchambre}, L. and {Dell'Oro}, A. and {Ducourant}, C. and {Fr\'{e}mat}, Y. and {Garc\'{i}a-Torres}, M. and {Gosset}, E. and {Halbwachs}, J.-L. and {Hambly}, N.C. and {Harrison}, D.L. and {Hauser}, M. and {Hestroffer}, D. and {Hodgkin}, S.T. and {Huckle}, H.E. and {Hutton}, A. and {Jasniewicz}, G. and {Jordan}, S. and {Kontizas}, M. and {Korn}, A.J. and {Lanzafame}, A.C. and {Manteiga}, M. and {Moitinho}, A. and {Muinonen}, K. and {Osinde}, J. and {Pancino}, E. and {Pauwels}, T. and {Petit}, J.-M. and {Recio-Blanco}, A. and {Robin}, A.C. and {Sarro}, L.M. and {Siopis}, C. and {Smith}, M. and {Smith}, K.W. and {Sozzetti}, A. and {Thuillot}, W. and {van Reeven}, W. and {Viala}, Y. and {Abbas}, U. and {Abreu Aramburu}, A. and {Accart}, S. and {Aguado}, J.J. and {Allan}, P.M. and {Allasia}, W. and {Altavilla}, G. and {\'{A}lvarez}, M.A. and {Alves}, J. and {Anderson}, R.I. and {Andrei}, A.H. and {Anglada Varela}, E. and {Antiche}, E. and {Antoja}, T. and {Ant\'{o}n}, S. and {Arcay}, B. and {Atzei}, A. and {Ayache}, L. and {Bach}, N. and {Baker}, S.G. and {Balaguer-N\'{u}\~{n}ez}, L. and {Barache}, C. and {Barata}, C. and {Barbier}, A. and {Barblan}, F. and {Baroni}, M. and {Barrado y Navascu\'{e}s}, D. and {Barros}, M. and {Barstow}, M.A. and {Becciani}, U. and {Bellazzini}, M. and {Bellei}, G. and {Bello Garc\'{i}a}, A. and {Belokurov}, V. and {Bendjoya}, P. and {Berihuete}, A. and {Bianchi}, L. and {Bienaym\'{e}}, O. and {Billebaud}, F. and {Blagorodnova}, N. and {Blanco-Cuaresma}, S. and {Boch}, T. and {Bombrun}, A. and {Borrachero}, R. and {Bouquillon}, S. and {Bourda}, G. and {Bouy}, H. and {Bragaglia}, A. and {Breddels}, M.A. and {Brouillet}, N. and {Br\"{u}semeister}, T. and {Bucciarelli}, B. and {Budnik}, F. and {Burgess}, P. and {Burgon}, R. and {Burlacu}, A. and {Busonero}, D. and {Buzzi}, R. and {Caffau}, E. and {Cambras}, J. and {Campbell}, H. and {Cancelliere}, R. and {Cantat-Gaudin}, T. and {Carlucci}, T. and {Carrasco}, J.M. and {Castellani}, M. and {Charlot}, P. and {Charnas}, J. and {Charvet}, P. and {Chassat}, F. and {Chiavassa}, A. and {Clotet}, M. and {Cocozza}, G. and {Collins}, R.S. and {Collins}, P. and {Costigan}, G. and {Crifo}, F. and {Cross}, N.J.G. and {Crosta}, M. and {Crowley}, C. and {Dafonte}, C. and {Damerdji}, Y. and {Dapergolas}, A. and {David}, P. and {David}, M. and {De Cat}, P. and {de Felice}, F. and {de Laverny}, P. and {De Luise}, F. and {De March}, R. and {de Martino}, D. and {de Souza}, R. and {Debosscher}, J. and {del Pozo}, E. and {Delbo}, M. and {Delgado}, A. and {Delgado}, H.E. and {di Marco}, F. and {Di Matteo}, P. and {Diakite}, S. and {Distefano}, E. and {Dolding}, C. and {Dos Anjos}, S. and {Drazinos}, P. and {Dur\'{a}n}, J. and {Dzigan}, Y. and {Ecale}, E. and {Edvardsson}, B. and {Enke}, H. and {Erdmann}, M. and {Escolar}, D. and {Espina}, M. and {Evans}, N.W. and {Eynard Bontemps}, G. and {Fabre}, C. and {Fabrizio}, M. and {Faigler}, S. and {Falc\~{a}o}, A.J. and {Farr\`{a}s Casas}, M. and {Faye}, F. and {Federici}, L. and {Fedorets}, G. and {Fern\'{a}ndez-Hern\'{a}ndez}, J. and {Fernique}, P. and {Fienga}, A. and {Figueras}, F. and {Filippi}, F. and {Findeisen}, K. and {Fonti}, A. and {Fouesneau}, M. and {Fraile}, E. and {Fraser}, M. and {Fuchs}, J. and {Furnell}, R. and {Gai}, M. and {Galleti}, S. and {Galluccio}, L. and {Garabato}, D. and {Garc\'{i}a-Sedano}, F. and {Gar\'{e}}, P. and {Garofalo}, A. and {Garralda}, N. and {Gavras}, P. and {Gerssen}, J. and {Geyer}, R. and {Gilmore}, G. and {Girona}, S. and {Giuffrida}, G. and {Gomes}, M. and {Gonz\'{a}lez-Marcos}, A. and {Gonz\'{a}lez-N\'{u}\~{n}ez}, J. and {Gonz\'{a}lez-Vidal}, J.J. and {Granvik}, M. and {Guerrier}, A. and {Guillout}, P. and {Guiraud}, J. and {G\'{u}rpide}, A. and {Guti\'{e}rrez-S\'{a}nchez}, R. and {Guy}, L.P. and {Haigron}, R. and {Hatzidimitriou}, D. and {Haywood}, M. and {Heiter}, U. and {Helmi}, A. and {Hobbs}, D. and {Hofmann}, W. and {Holl}, B. and {Holland}, G. and {Hunt}, J.A.S. and {Hypki}, A. and {Icardi}, V. and {Irwin}, M. and {Jevardat de Fombelle}, G. and {Jofr\'{e}}, P. and {Jonker}, P.G. and {Jorissen}, A. and {Julbe}, F. and {Karampelas}, A. and {Kochoska}, A. and {Kohley}, R. and {Kolenberg}, K. and {Kontizas}, E. and {Koposov}, S.E. and {Kordopatis}, G. and {Koubsky}, P. and {Kowalczyk}, A. and {Krone-Martins}, A. and {Kudryashova}, M. and {Kull}, I. and {Bachchan}, R.K. and {Lacoste-Seris}, F. and {Lanza}, A.F. and {Lavigne}, J.-B. and {Le Poncin-Lafitte}, C. and {Lebreton}, Y. and {Lebzelter}, T. and {Leccia}, S. and {Leclerc}, N. and {Lecoeur-Taibi}, I. and {Lemaitre}, V. and {Lenhardt}, H. and {Leroux}, F. and {Liao}, S. and {Licata}, E. and {Lindstr{\o}m}, H.E.P. and {Lister}, T.A. and {Livanou}, E. and {Lobel}, A. and {L\"{o}ffler}, W. and {L\'{o}pez}, M. and {Lopez-Lozano}, A. and {Lorenz}, D. and {Loureiro}, T. and {MacDonald}, I. and {Magalh\~{a}es Fernandes}, T. and {Managau}, S. and {Mann}, R.G. and {Mantelet}, G. and {Marchal}, O. and {Marchant}, J.M. and {Marconi}, M. and {Marie}, J. and {Marinoni}, S. and {Marrese}, P.M. and {Marschalk\'{o}}, G. and {Marshall}, D.J. and {Mart\'{i}n-Fleitas}, J.M. and {Martino}, M. and {Mary}, N. and {Matijevi\v{c}}, G. and {Mazeh}, T. and {McMillan}, P.J. and {Messina}, S. and {Mestre}, A. and {Michalik}, D. and {Millar}, N.R. and {Miranda}, B.M.H. and {Molina}, D. and {Molinaro}, R. and {Molinaro}, M. and {Moln\'{a}r}, L. and {Moniez}, M. and {Montegriffo}, P. and {Monteiro}, D. and {Mor}, R. and {Mora}, A. and {Morbidelli}, R. and {Morel}, T. and {Morgenthaler}, S. and {Morley}, T. and {Morris}, D. and {Mulone}, A.F. and {Muraveva}, T. and {Musella}, I. and {Narbonne}, J. and {Nelemans}, G. and {Nicastro}, L. and {Noval}, L. and {Ord\'{e}novic}, C. and {Ordieres-Mer\'{e}}, J. and {Osborne}, P. and {Pagani}, C. and {Pagano}, I. and {Pailler}, F. and {Palacin}, H. and {Palaversa}, L. and {Parsons}, P. and {Paulsen}, T. and {Pecoraro}, M. and {Pedrosa}, R. and {Pentik\"{a}inen}, H. and {Pereira}, J. and {Pichon}, B. and {Piersimoni}, A.M. and {Pineau}, F.-X. and {Plachy}, E. and {Plum}, G. and {Poujoulet}, E. and {Pr\v{s}a}, A. and {Pulone}, L. and {Ragaini}, S. and {Rago}, S. and {Rambaux}, N. and {Ramos-Lerate}, M. and {Ranalli}, P. and {Rauw}, G. and {Read}, A. and {Regibo}, S. and {Renk}, F. and {Reyl\'{e}}, C. and {Ribeiro}, R.A. and {Rimoldini}, L. and {Ripepi}, V. and {Riva}, A. and {Rixon}, G. and {Roelens}, M. and {Romero-G\'{o}mez}, M. and {Rowell}, N. and {Royer}, F. and {Rudolph}, A. and {Ruiz-Dern}, L. and {Sadowski}, G. and {Sagrist\`{a} Sell\'{e}s}, T. and {Sahlmann}, J. and {Salgado}, J. and {Salguero}, E. and {Sarasso}, M. and {Savietto}, H. and {Schnorhk}, A. and {Schultheis}, M. and {Sciacca}, E. and {Segol}, M. and {Segovia}, J.C. and {Segransan}, D. and {Serpell}, E. and {Shih}, I-C. and {Smareglia}, R. and {Smart}, R.L. and {Smith}, C. and {Solano}, E. and {Solitro}, F. and {Sordo}, R. and {Soria Nieto}, S. and {Souchay}, J. and {Spagna}, A. and {Spoto}, F. and {Stampa}, U. and {Steele}, I.A. and {Steidelm\"{u}ller}, H. and {Stephenson}, C.A. and {Stoev}, H. and {Suess}, F.F. and {S\"{u}veges}, M. and {Surdej}, J. and {Szabados}, L. and {Szegedi-Elek}, E. and {Tapiador}, D. and {Taris}, F. and {Tauran}, G. and {Taylor}, M.B. and {Teixeira}, R. and {Terrett}, D. and {Tingley}, B. and {Trager}, S.C. and {Turon}, C. and {Ulla}, A. and {Utrilla}, E. and {Valentini}, G. and {van Elteren}, A. and {Van Hemelryck}, E. and {van Leeuwen}, M. and {Varadi}, M. and {Vecchiato}, A. and {Veljanoski}, J. and {Via}, T. and {Vicente}, D. and {Vogt}, S. and {Voss}, H. and {Votruba}, V. and {Voutsinas}, S. and {Walmsley}, G. and {Weiler}, M. and {Weingrill}, K. and {Werner}, D. and {Wevers}, T. and {Whitehead}, G. and {Wyrzykowski}, \L{}. and {Yoldas}, A. and {\v{Z}erjal}, M. and {Zucker}, S. and {Zurbach}, C. and {Zwitter}, T. and {Alecu}, A. and {Allen}, M. and {Allende Prieto}, C. and {Amorim}, A. and {Anglada-Escud\'{e}}, G. and {Arsenijevic}, V. and {Azaz}, S. and {Balm}, P. and {Beck}, M. and {Bernstein}, H.-H. and {Bigot}, L. and {Bijaoui}, A. and {Blasco}, C. and {Bonfigli}, M. and {Bono}, G. and {Boudreault}, S. and {Bressan}, A. and {Brown}, S. and {Brunet}, P.-M. and {Bunclark}, P. and {Buonanno}, R. and {Butkevich}, A.G. and {Carret}, C. and {Carrion}, C. and {Chemin}, L. and {Ch\'{e}reau}, F. and {Corcione}, L. and {Darmigny}, E. and {de Boer}, K.S. and {de Teodoro}, P. and {de Zeeuw}, P.T. and {Delle Luche}, C. and {Domingues}, C.D. and {Dubath}, P. and {Fodor}, F. and {Fr\'{e}zouls}, B. and {Fries}, A. and {Fustes}, D. and {Fyfe}, D. and {Gallardo}, E. and {Gallegos}, J. and {Gardiol}, D. and {Gebran}, M. and {Gomboc}, A. and {G\'{o}mez}, A. and {Grux}, E. and {Gueguen}, A. and {Heyrovsky}, A. and {Hoar}, J. and {Iannicola}, G. and {Isasi Parache}, Y. and {Janotto}, A.-M. and {Joliet}, E. and {Jonckheere}, A. and {Keil}, R. and {Kim}, D.-W. and {Klagyivik}, P. and {Klar}, J. and {Knude}, J. and {Kochukhov}, O. and {Kolka}, I. and {Kos}, J. and {Kutka}, A. and {Lainey}, V. and {LeBouquin}, D. and {Liu}, C. and {Loreggia}, D. and {Makarov}, V.V. and {Marseille}, M.G. and {Martayan}, C. and {Martinez-Rubi}, O. and {Massart}, B. and {Meynadier}, F. and {Mignot}, S. and {Munari}, U. and {Nguyen}, A.-T. and {Nordlander}, T. and {Ocvirk}, P. and {O'Flaherty}, K.S. and {Olias Sanz}, A. and {Ortiz}, P. and {Osorio}, J. and {Oszkiewicz}, D. and {Ouzounis}, A. and {Palmer}, M. and {Park}, P. and {Pasquato}, E. and {Peltzer}, C. and {Peralta}, J. and {P\'{e}turaud}, F. and {Pieniluoma}, T. and {Pigozzi}, E. and {Poels}, J. and {Prat}, G. and {Prod'homme}, T. and {Raison}, F. and {Rebordao}, J.M. and {Risquez}, D. and {Rocca-Volmerange}, B. and {Rosen}, S. and {Ruiz-Fuertes}, M.I. and {Russo}, F. and {Sembay}, S. and {Serraller Vizcaino}, I. and {Short}, A. and {Siebert}, A. and {Silva}, H. and {Sinachopoulos}, D. and {Slezak}, E. and {Soffel}, M. and {Sosnowska}, D. and {Strai\v{z}ys}, V. and {ter Linden}, M. and {Terrell}, D. and {Theil}, S. and {Tiede}, C. and {Troisi}, L. and {Tsalmantza}, P. and {Tur}, D. and {Vaccari}, M. and {Vachier}, F. and {Valles}, P. and {Van Hamme}, W. and {Veltz}, L. and {Virtanen}, J. and {Wallut}, J.-M. and {Wichmann}, R. and {Wilkinson}, M.I. and {Ziaeepour}, H. and {Zschocke}, S.},
	Doi = {10.1051/0004-6361/201629272},
	Eid = {A1},
	Eprint = {1609.04153},
	Journal = {\aap},
	Month = nov,
	Pages = {A1},
	Primaryclass = {astro-ph.IM},
	Title = {{The Gaia mission}},
	Volume = 595,
	Year = 2016}

@article{DR4-DPACP-297,
	author = {{Gaia Collaboration} and {Brown}, A. and {Vallenari}, A.},
	title = "{Gaia Data Release 4: content and properties}",
	year = 2026,
	journal = {submitted}
}

@article{DR4-DPACP-271,
	author = {  {Galluccio}, L. {Galinier}, M and {Delbo}, M. },
	title = "{Gaia Data Release 4: Reflectance spectra and taxonomy of Solar System small bodies}",
	year = 2026,
	journal = {submitted}
}

@article{DR4-DPACP-272,
	author = {{Cellino}, A. and {Galluccio}, L. and {Muinonen}, K. and {Tanga}, P.},
	title = "{Gaia Data Release 4: Physical properties of small Solar System bodies from G, BP, and RP photometry}",
	year = 2026,
	journal = {submitted}
}

@article{DR4-DPACP-263,
	author = {{Gaia Collaboration} and {Spoto}, F. and {Galinier}, M. and {Galluccio}, L.},
	title = {Gaia Data Release 4: Asteroid families as seen by Gaia},
	year = {2026},
	journal = {submitted}
}

@MISC{gdr4doc_chap12,
       author = {{Muinonen}, K. and {et al.}},
        title = "{Gaia DR4 documentation Chapter 12: Solar System Objects}",
 howpublished = {Gaia DR4 documentation, European Space Agency; Gaia Data Processing and Analysis Consortium. Online at \url{ https://gea.esac.esa.int/archive/documentation/GDR4/index.html}},
         year = 2026,
        month = dec,
          eid = {12},
        pages = {12},
       adsurl = {https://ui.adsabs.harvard.edu/abs/2026gdr4.reptE..12M}
}

@article{MacLennan2026,
	author = {{MacLennan}, Eric M. and {Pentikäinen}, Hanna and {Uvarova}, Elizaveta and {Muinonen}, Karri and {Penttilä}, Antti and {Wilawer}, Emil and {Oszkiewicz}, Dagmara A. and {Cellino}, Alberto and {Tanga}, Paolo and {Wang}, Xiaobin and {Virkki}, Anne},
	title = {Asteroid characterization using Gaia Data Release 3 - I. Shapes, spins, and scattering properties},
	DOI= "10.1051/0004-6361/202556031",
	url= "https://doi.org/10.1051/0004-6361/202556031",
	journal = {\aap},
	year = 2026,
	volume = 707,
	pages = "A131",
}

@article{Pentikainen2026,
	author = {{Pentikäinen}, Hanna and {MacLennan}, Eric M. and {Penttilä}, Antti and {Muinonen}, Karri and {Oszkiewicz}, Dagmara A. and {Cellino}, Alberto and {Tanga}, Paolo and {Wang}, Xiaobin and {Siltala}, Lauri},
	title = {Asteroid characterization using Gaia Data Release 3 - II. Taxonomic classification},
	DOI= "10.1051/0004-6361/202556127",
	url= "https://doi.org/10.1051/0004-6361/202556127",
	journal = {\aap},
	year = 2026,
	volume = 707,
	pages = "A132",
}

@ARTICLE{Muinonen2022,
    
AUTHOR={{Muinonen}, Karri  and Uvarova, Elizaveta  and Martikainen, Julia  and Penttilä, Antti  and Cellino, Alberto  and Wang, Xiaobin },
           
TITLE={Asteroid Photometric Phase Functions From Bayesian Lightcurve Inversion},
          
JOURNAL={Frontiers in Astronomy and Space Sciences},
          
VOLUME={Volume 9 - 2022},
  
YEAR={2022},
  
URL={https://www.frontiersin.org/journals/astronomy-and-space-sciences/articles/10.3389/fspas.2022.821125},
  
DOI={10.3389/fspas.2022.821125},
  
ISSN={2296-987X}}

@article{Muinonen2020,
	author = {{Muinonen}, K. and {Torppa}, J. and {Wang}, X.-B. and {Cellino}, A. and {Penttilä}, A.},
	title = {Asteroid lightcurve inversion with Bayesian inference},
	DOI= "10.1051/0004-6361/202038036",
	url= "https://doi.org/10.1051/0004-6361/202038036",
	journal = {\aap},
	year = 2020,
	volume = 642,
	pages = "A138",
}

@article{Muinonen2015,
	author = {{Muinonen}, K. and {Lumme}, K.},
	title = {Disk-integrated brightness of a Lommel-Seeliger   scattering ellipsoidal asteroid},
	DOI= "10.1051/0004-6361/201526456",
	url= "https://doi.org/10.1051/0004-6361/201526456",
	journal = {\aap},
	year = 2015,
	volume = 584,
	pages = "A23",
	month = "",
}

@article{carryDensityAsteroids2012,
  title = {Density of Asteroids},
  shorttitle = {Solar {{System}} Science before and after {{Gaia}}},
  author = {Carry, B.},
  year = {2012},
  month = dec,
  journal = {Planetary and Space Science},
  volume = {73},
  number = {1},
  pages = {98--118},
  issn = {0032-0633},
  doi = {10.1016/j.pss.2012.03.009}
}

@article{hestroffer1998hipparcos,
  title={The HIPPARCOS solar system objects catalogues},
  author={Hestroffer, D and Morando, B and Hog, E and Kovalevsky, J and Lindegren, L and Mignard, F},
  journal={Astronomy and Astrophysics, v. 334, p. 325-336 (1998)},
  volume={334},
  pages={325--336},
  year={1998}
}

@Article{Hunter:2007,
  Author    = {Hunter, J. D.},
  Title     = {Matplotlib: A 2D graphics environment},
  Journal   = {Computing in Science \& Engineering},
  Volume    = {9},
  Number    = {3},
  Pages     = {90--95},
  publisher = {IEEE COMPUTER SOC},
  doi       = {10.1109/MCSE.2007.55},
  year      = 2007
}

@article{taylorTOPCATSTILStarlink2005,
  title = {{{TOPCAT}} \& {{STIL}}: {{Starlink Table}}/{{VOTable Processing Software}}},
  shorttitle = {{{TOPCAT}} \& {{STIL}}},
  author = {Taylor, M. B.},
  year = {2005},
  month = dec,
  journal={Astronomical Data Analysis XIV proceedings},
  volume = {347},
  pages = {29}
}

@article{astropy:2013,
Adsurl = {http://adsabs.harvard.edu/abs/2013A26A...558A..33A},
Archiveprefix = {arXiv},
Author = {{Astropy Collaboration} and {Robitaille}, T.~P. and {Tollerud}, E.~J. and {Greenfield}, P. and {Droettboom}, M. and {Bray}, E. and {Aldcroft}, T. and {Davis}, M. and {Ginsburg}, A. and {Price-Whelan}, A.~M. and {Kerzendorf}, W.~E. and {Conley}, A. and {Crighton}, N. and {Barbary}, K. and {Muna}, D. and {Ferguson}, H. and {Grollier}, F. and {Parikh}, M.~M. and {Nair}, P.~H. and {Unther}, H.~M. and {Deil}, C. and {Woillez}, J. and {Conseil}, S. and {Kramer}, R. and {Turner}, J.~E.~H. and {Singer}, L. and {Fox}, R. and {Weaver}, B.~A. and {Zabalza}, V. and {Edwards}, Z.~I. and {Azalee Bostroem}, K. and {Burke}, D.~J. and {Casey}, A.~R. and {Crawford}, S.~M. and {Dencheva}, N. and {Ely}, J. and {Jenness}, T. and {Labrie}, K. and {Lim}, P.~L. and {Pierfederici}, F. and {Pontzen}, A. and {Ptak}, A. and {Refsdal}, B. and {Servillat}, M. and {Streicher}, O.},
Doi = {10.1051/0004-6361/201322068},
Eid = {A33},
Eprint = {1307.6212},
Journal = {\aap},
Month = oct,
Pages = {A33},
Primaryclass = {astro-ph.IM},
Title = {{Astropy: A community Python package for astronomy}},
Volume = 558,
Year = 2013}

@ARTICLE{astropy:2018,
       author = {{Astropy Collaboration} and {Price-Whelan}, A.~M. and
         {Sip{\H{o}}cz}, B.~M. and {G{\"u}nther}, H.~M. and {Lim}, P.~L. and
         {Crawford}, S.~M. and {Conseil}, S. and {Shupe}, D.~L. and
         {Craig}, M.~W. and {Dencheva}, N. and {Ginsburg}, A. and {Vand
        erPlas}, J.~T. and {Bradley}, L.~D. and {P{\'e}rez-Su{\'a}rez}, D. and
         {de Val-Borro}, M. and {Aldcroft}, T.~L. and {Cruz}, K.~L. and
         {Robitaille}, T.~P. and {Tollerud}, E.~J. and {Ardelean}, C. and
         {Babej}, T. and {Bach}, Y.~P. and {Bachetti}, M. and {Bakanov}, A.~V. and
         {Bamford}, S.~P. and {Barentsen}, G. and {Barmby}, P. and
         {Baumbach}, A. and {Berry}, K.~L. and {Biscani}, F. and {Boquien}, M. and
         {Bostroem}, K.~A. and {Bouma}, L.~G. and {Brammer}, G.~B. and
         {Bray}, E.~M. and {Breytenbach}, H. and {Buddelmeijer}, H. and
         {Burke}, D.~J. and {Calderone}, G. and {Cano Rodr{\'\i}guez}, J.~L. and
         {Cara}, M. and {Cardoso}, J.~V.~M. and {Cheedella}, S. and {Copin}, Y. and
         {Corrales}, L. and {Crichton}, D. and {D'Avella}, D. and {Deil}, C. and
         {Depagne}, {\'E}. and {Dietrich}, J.~P. and {Donath}, A. and
         {Droettboom}, M. and {Earl}, N. and {Erben}, T. and {Fabbro}, S. and
         {Ferreira}, L.~A. and {Finethy}, T. and {Fox}, R.~T. and
         {Garrison}, L.~H. and {Gibbons}, S.~L.~J. and {Goldstein}, D.~A. and
         {Gommers}, R. and {Greco}, J.~P. and {Greenfield}, P. and
         {Groener}, A.~M. and {Grollier}, F. and {Hagen}, A. and {Hirst}, P. and
         {Homeier}, D. and {Horton}, A.~J. and {Hosseinzadeh}, G. and {Hu}, L. and
         {Hunkeler}, J.~S. and {Ivezi{\'c}}, {\v{Z}}. and {Jain}, A. and
         {Jenness}, T. and {Kanarek}, G. and {Kendrew}, S. and {Kern}, N.~S. and
         {Kerzendorf}, W.~E. and {Khvalko}, A. and {King}, J. and {Kirkby}, D. and
         {Kulkarni}, A.~M. and {Kumar}, A. and {Lee}, A. and {Lenz}, D. and
         {Littlefair}, S.~P. and {Ma}, Z. and {Macleod}, D.~M. and
         {Mastropietro}, M. and {McCully}, C. and {Montagnac}, S. and
         {Morris}, B.~M. and {Mueller}, M. and {Mumford}, S.~J. and {Muna}, D. and
         {Murphy}, N.~A. and {Nelson}, S. and {Nguyen}, G.~H. and
         {Ninan}, J.~P. and {N{\"o}the}, M. and {Ogaz}, S. and {Oh}, S. and
         {Parejko}, J.~K. and {Parley}, N. and {Pascual}, S. and {Patil}, R. and
         {Patil}, A.~A. and {Plunkett}, A.~L. and {Prochaska}, J.~X. and
         {Rastogi}, T. and {Reddy Janga}, V. and {Sabater}, J. and
         {Sakurikar}, P. and {Seifert}, M. and {Sherbert}, L.~E. and
         {Sherwood-Taylor}, H. and {Shih}, A.~Y. and {Sick}, J. and
         {Silbiger}, M.~T. and {Singanamalla}, S. and {Singer}, L.~P. and
         {Sladen}, P.~H. and {Sooley}, K.~A. and {Sornarajah}, S. and
         {Streicher}, O. and {Teuben}, P. and {Thomas}, S.~W. and
         {Tremblay}, G.~R. and {Turner}, J.~E.~H. and {Terr{\'o}n}, V. and
         {van Kerkwijk}, M.~H. and {de la Vega}, A. and {Watkins}, L.~L. and
         {Weaver}, B.~A. and {Whitmore}, J.~B. and {Woillez}, J. and
         {Zabalza}, V. and {Astropy Contributors}},
        title = "{The Astropy Project: Building an Open-science Project and Status of the v2.0 Core Package}",
      journal = {\aj},
         year = 2018,
        month = sep,
       volume = {156},
       number = {3},
          eid = {123},
        pages = {123},
          doi = {10.3847/1538-3881/aabc4f},
archivePrefix = {arXiv},
       eprint = {1801.02634},
 primaryClass = {astro-ph.IM},
       adsurl = {https://ui.adsabs.harvard.edu/abs/2018AJ....156..123A}
}

@ARTICLE{scipy:2020,
       author = {{Virtanen}, Pauli and {Gommers}, Ralf and {Oliphant},
         Travis E. and {Haberland}, Matt and {Reddy}, Tyler and
         {Cournapeau}, David and {Burovski}, Evgeni and {Peterson}, Pearu
         and {Weckesser}, Warren and {Bright}, Jonathan and {van der Walt},
         St{\'e}fan J.  and {Brett}, Matthew and {Wilson}, Joshua and
         {Jarrod Millman}, K.  and {Mayorov}, Nikolay and {Nelson}, Andrew
         R.~J. and {Jones}, Eric and {Kern}, Robert and {Larson}, Eric and
         {Carey}, CJ and {Polat}, {\.I}lhan and {Feng}, Yu and {Moore},
         Eric W. and {Vand erPlas}, Jake and {Laxalde}, Denis and
         {Perktold}, Josef and {Cimrman}, Robert and {Henriksen}, Ian and
         {Quintero}, E.~A. and {Harris}, Charles R and {Archibald}, Anne M.
         and {Ribeiro}, Ant{\^o}nio H. and {Pedregosa}, Fabian and
         {van Mulbregt}, Paul and {Contributors}, SciPy 1. 0},
        title = "{SciPy 1.0: Fundamental Algorithms for Scientific
                  Computing in Python}",
      journal = {Nature Methods},
      year = "2020",
      volume={17},
      pages={261--272},
      adsurl = {https://rdcu.be/b08Wh},
      doi = {https://doi.org/10.1038/s41592-019-0686-2},
}

@ARTICLE{numpy:2020,
  author  = {Harris, Charles R. and Millman, K. Jarrod and
            van der Walt, Stéfan J and Gommers, Ralf and
            Virtanen, Pauli and Cournapeau, David and
            Wieser, Eric and Taylor, Julian and Berg, Sebastian and
            Smith, Nathaniel J. and Kern, Robert and Picus, Matti and
            Hoyer, Stephan and van Kerkwijk, Marten H. and
            Brett, Matthew and Haldane, Allan and
            Fernández del Río, Jaime and Wiebe, Mark and
            Peterson, Pearu and Gérard-Marchant, Pierre and
            Sheppard, Kevin and Reddy, Tyler and Weckesser, Warren and
            Abbasi, Hameer and Gohlke, Christoph and
            Oliphant, Travis E.},
  title   = {Array programming with {NumPy}},
  journal = {Nature},
  year    = {2020},
  volume  = {585},
  pages   = {357–362},
  doi     = {10.1038/s41586-020-2649-2}
}

@ARTICLE{2019AJ....157...98G,
       author = {{Ginsburg}, Adam and {Sip{\H{o}}cz}, Brigitta M. and {Brasseur}, C.~E. and {Cowperthwaite}, Philip S. and {Craig}, Matthew W. and {Deil}, Christoph and {Guillochon}, James and {Guzman}, Giannina and {Liedtke}, Simon and {Lian Lim}, Pey and et al.},
        title = "{astroquery: An Astronomical Web-querying Package in Python}",
      journal = {\aj},
         year = 2019,
        month = mar,
       volume = {157},
       number = {3},
          eid = {98},
        pages = {98},
          doi = {10.3847/1538-3881/aafc33},
archivePrefix = {arXiv},
       eprint = {1901.04520},
 primaryClass = {astro-ph.IM},
       adsurl = {https://ui.adsabs.harvard.edu/abs/2019AJ....157...98G}
}

@article{David2023, title={Gaia Focused Product Release: Asteroid orbital solution. Properties and assessment}, ISSN={0004-6361, 1432-0746}, DOI={10.1051/0004-6361/202347270},  journal={Astronomy and Astrophysics}, author={David, P. and Mignard, F. and Hestroffer, D. and Tanga, P.}, year={2023},   
  volume = {680},
  pages = {A37}
}

@incollection{hestroffer2010,
  title={The Gaia mission and the asteroids},
  author={Hestroffer, Daniel and Cellino, Alberto and Tanga, Paolo and others},
  booktitle={Dynamics of Small Solar System Bodies and Exoplanets},
  pages={251--340},
  year={2010},
  publisher={Springer}
}

@article{bertini2012,
  title={Search for satellites near (21) Lutetia using OSIRIS/Rosetta images},
  author={Bertini, Ivano and Sabolo, Walter and Gutierrez, Pedro J and Marzari, Francesco and Snodgrass, Colin and Tubiana, Cecilia and Moissl, Richard and Pajola, Maurizio and Lowry, Stephen C and Barbieri, Cesare and others},
  journal={Planetary and Space Science},
  volume={66},
  number={1},
  pages={64--70},
  year={2012},
  publisher={Elsevier}
}

@article{liberato2024,
  title={Binary asteroid candidates in Gaia DR3 astrometry},
  author={Liberato, Luana and Tanga, Paolo and Mary, David and Minker, Kate and Carry, Beno{\^\i}t and Spoto, Federica and Bartczak, Przemyslaw and Sicardy, Bruno and Oszkiewicz, Dagmara and Desmars, Josselin},
  journal={A\&A},
  volume={688},
  pages={A50},
  year={2024},
  publisher={EDP Sciences}
}

@ARTICLE{liberato2026,
       author = {{Liberato}, L. and {Tanga}, P. and {Mary}, D. and {Lallemand}, R. and {Liu}, Z. and {Carry}, B. and {Desmars}, J. and {Hestroffer}, D. and {Minker}, K. and {Siakas}, A.},
        title = "{Follow the wobble: Statistical methods to detect astrometric binary asteroids in Gaia FPR}",
      journal = {\aap},
         year = 2026,
        month = jul,
       volume = {711},
          eid = {A299},
        pages = {A299},
          doi = {10.1051/0004-6361/202659515},
archivePrefix = {arXiv},
       eprint = {2605.22702},
 primaryClass = {astro-ph.EP},
       adsurl = {https://ui.adsabs.harvard.edu/abs/2026A&A...711A.299L}
}

@ARTICLE{buie12,
       author = {{Buie}, Marc W. and {Tholen}, David J. and {Grundy}, William M.},
        title = "{The Orbit of Charon is Circular}",
      journal = {\aj},
         year = 2012,
        month = jul,
       volume = {144},
       number = {1},
          eid = {15},
        pages = {15},
          doi = {10.1088/0004-6256/144/1/15},
       adsurl = {https://ui.adsabs.harvard.edu/abs/2012AJ....144...15B}
}

@ARTICLE{Marina24,
       author = {{Brozovi{\'c}}, Marina and {Jacobson}, Robert A.},
        title = "{Post-new-horizons Orbits and Masses for the Satellites of Pluto}",
      journal = {\aj},
         year = 2024,
        month = jun,
       volume = {167},
       number = {6},
          eid = {256},
        pages = {256},
          doi = {10.3847/1538-3881/ad39f0},
       adsurl = {https://ui.adsabs.harvard.edu/abs/2024AJ....167..256B}
}

@ARTICLE{Liu24,
       author = {{Liu}, Ziyu and {Hestroffer}, Daniel and {Desmars}, Josselin and {David}, Pedro},
        title = "{Asteroid (4337) Arecibo: Two ice-rich bodies forming a binary. Based on Gaia astrometric data}",
      journal = {\aap},
         year = 2024,
        month = aug,
       volume = {688},
          eid = {L23},
        pages = {L23},
          doi = {10.1051/0004-6361/202450586},
archivePrefix = {arXiv},
       eprint = {2503.13375},
 primaryClass = {astro-ph.EP},
       adsurl = {https://ui.adsabs.harvard.edu/abs/2024A&A...688L..23L}
}

@ARTICLE{Lainey2008,
       author = {{Lainey}, V.},
        title = "{A new dynamical model for the Uranian satellites}",
      journal = {\planss},
         year = 2008,
        month = nov,
       volume = {56},
       number = {14},
        pages = {1766-1772},
          doi = {10.1016/j.pss.2008.02.015},
       adsurl = {https://ui.adsabs.harvard.edu/abs/2008P&SS...56.1766L}
}

@ARTICLE{Lainey2016,
       author = {{Lainey}, Val{\'e}ry},
        title = "{Quantification of tidal parameters from Solar System data}",
      journal = {Celestial Mechanics and Dynamical Astronomy},
         year = 2016,
        month = nov,
       volume = {126},
       number = {1-3},
        pages = {145-156},
          doi = {10.1007/s10569-016-9695-y},
archivePrefix = {arXiv},
       eprint = {1604.04184},
 primaryClass = {astro-ph.EP},
       adsurl = {https://ui.adsabs.harvard.edu/abs/2016CeMDA.126..145L}
}

@ARTICLE{Jacobson-Park2025,
       author = {{Jacobson}, Robert A. and {Park}, Ryan S.},
        title = "{The Orbits of Uranus, Its Satellites and Rings, the Gravity Field of the Uranian System, and the Orientation of the Poles of Uranus and Its Satellites}",
      journal = {\aj},
         year = 2025,
        month = feb,
       volume = {169},
       number = {2},
          eid = {65},
        pages = {65},
          doi = {10.3847/1538-3881/ad99d1},
       adsurl = {https://ui.adsabs.harvard.edu/abs/2025AJ....169...65J}
}

@ARTICLE{Park2021,
       author = {{Park}, Ryan S. and {Folkner}, William M. and {Williams}, James G. and {Boggs}, Dale H.},
        title = "{The JPL Planetary and Lunar Ephemerides DE440 and DE441}",
      journal = {\aj},
         year = 2021,
        month = mar,
       volume = {161},
       number = {3},
          eid = {105},
        pages = {105},
          doi = {10.3847/1538-3881/abd414},
       adsurl = {https://ui.adsabs.harvard.edu/abs/2021AJ....161..105P}
}

@article{russell2012dawn,
  author    = {Russell, C. T. and Raymond, C. A. and Coradini, A. and McSween, H. Y. and Zuber, M. T. and Nathues, A. and De Sanctis, M. C. and Jaumann, R. and Konopliv, A. S. and Preusker, F. and Asmar, S. W. and Park, R. S. and Gaskell, R. and Keller, H. U. and Mottola, S. and Roatsch, T. and Rayman, M. D. and Polanskey, C. A. and Joy, S. P. and Mafi, S. and Christensen, U. R. and Fu, R. R. and Harrison, K. P. and Li, J.-Y. and Marchi, S. and Mastrodemos, N. and Mottola, S. and Neukum, G. and Pieters, C. M. and Prettyman, T. H. and Schmidt, B. E. and Sierks, H. and Tricarico, P. and Williams, D. A. and Zuber, M. T.},
  title     = {Dawn at Vesta: Testing the Protoplanetary Paradigm},
  journal   = {Science},
  volume    = {336},
  number    = {6082},
  pages     = {684--686},
  year      = {2012},
  doi       = {10.1126/science.1219381},
  url       = {https://science.org}
}

@article{russell2016dawn,
  author    = {Russell, C. T. and Raymond, C. A. and Ammannito, E. and Buczkowski, D. L. and De Sanctis, M. C. and Hiesinger, H. and Jaumann, R. and McSween, H. Y. and Nathues, A. and Park, R. S. and Pieters, C. M. and Prettyman, T. H. and Joy, S. P. and Polanskey, C. A. and Rayman, M. D. and Castillo-Rogez, J. C. and Combe, J.-P. and Ermakov, A. and Hoffmann, M. and Jia, Y. D. and Li, J.-Y. and Marchi, S. and Preusker, F. and Roatsch, T. and Ruesch, O. and Schenk, P. and Villarreal, M. N. and Yamashita, N.},
  title     = {Dawn arrives at Ceres: Exploration of a small, volatile-rich world},
  journal   = {Science},
  volume    = {353},
  number    = {6303},
  pages     = {1008--1010},
  year      = {2016},
  doi       = {10.1126/science.aaf4219},
  url       = {https://science.org}
}

@ARTICLE{Jacobson2009,
       author = {{Jacobson}, R.~A.},
        title = "{The Orbits of the Neptunian Satellites and the Orientation of the Pole of Neptune}",
      journal = {\aj},
         year = 2009,
        month = may,
       volume = {137},
       number = {5},
        pages = {4322-4329},
          doi = {10.1088/0004-6256/137/5/4322},
       adsurl = {https://ui.adsabs.harvard.edu/abs/2009AJ....137.4322J}
}

@ARTICLE{ssodnet,
       author = {{Berthier}, J. and {Carry}, B. and {Mahlke}, M. and {Normand}, J.},
        title = "{SsODNet: Solar system Open Database Network}",
      journal = {\aap},
         year = 2023,
        month = mar,
       volume = {671},
          eid = {A151},
        pages = {A151},
          doi = {10.1051/0004-6361/202244878},
archivePrefix = {arXiv},
       eprint = {2209.10697},
 primaryClass = {astro-ph.EP},
       adsurl = {https://ui.adsabs.harvard.edu/abs/2023A&A...671A.151B}
}

@ARTICLE{Sage,
       author = {{Bartczak}, P. and {Micha{\l}owski}, T. and {Santana-Ros}, T. and {Dudzi{\'n}ski}, G.},
        title = "{A new non-convex model of the binary asteroid 90 Antiope obtained with the SAGE modelling technique}",
      journal = {\mnras},
         year = 2014,
        month = sep,
       volume = {443},
       number = {2},
        pages = {1802-1809},
          doi = {10.1093/mnras/stu1247},
archivePrefix = {arXiv},
       eprint = {1406.6555},
 primaryClass = {astro-ph.EP},
       adsurl = {https://ui.adsabs.harvard.edu/abs/2014MNRAS.443.1802B}
}

@ARTICLE{shapemodel,
       author = {{Vernazza}, P. and {Ferrais}, M. and {Jorda}, L. and {Hanu{\v{s}}}, J. and {Carry}, B. and {Marsset}, M. and {Bro{\v{z}}}, M. and {Fetick}, R. and {Viikinkoski}, M. and {Marchis}, F. and {Vachier}, F. and {Drouard}, A. and {Fusco}, T. and {Birlan}, M. and {Podlewska-Gaca}, E. and {Rambaux}, N. and {Neveu}, M. and {Bartczak}, P. and {Dudzi{\'n}ski}, G. and {Jehin}, E. and {Beck}, P. and {Berthier}, J. and {Castillo-Rogez}, J. and {Cipriani}, F. and {Colas}, F. and {Dumas}, C. and {{\v{D}}urech}, J. and {Grice}, J. and {Kaasalainen}, M. and {Kryszczynska}, A. and {Lamy}, P. and {Le Coroller}, H. and {Marciniak}, A. and {Michalowski}, T. and {Michel}, P. and {Santana-Ros}, T. and {Tanga}, P. and {Vigan}, A. and {Witasse}, O. and {Yang}, B. and {Antonini}, P. and {Audejean}, M. and {Aurard}, P. and {Behrend}, R. and {Benkhaldoun}, Z. and {Bosch}, J.~M. and {Chapman}, A. and {Dalmon}, L. and {Fauvaud}, S. and {Hamanowa}, Hiroko and {Hamanowa}, Hiromi and {His}, J. and {Jones}, A. and {Kim}, D.-H. and {Kim}, M.-J. and {Krajewski}, J. and {Labrevoir}, O. and {Leroy}, A. and {Livet}, F. and {Molina}, D. and {Montaigut}, R. and {Oey}, J. and {Payre}, N. and {Reddy}, V. and {Sabin}, P. and {Sanchez}, A.~G. and {Socha}, L.},
        title = "{VLT/SPHERE imaging survey of the largest main-belt asteroids: Final results and synthesis}",
      journal = {\aap},
         year = 2021,
        month = oct,
       volume = {654},
          eid = {A56},
        pages = {A56},
          doi = {10.1051/0004-6361/202141781},
       adsurl = {https://ui.adsabs.harvard.edu/abs/2021A&A...654A..56V}
}

@ARTICLE{DAMIT,
       author = {{Durech}, J. and {Sidorin}, V. and {Kaasalainen}, M.},
        title = "{DAMIT: a database of asteroid models}",
      journal = {\aap},
         year = 2010,
        month = apr,
       volume = {513},
          eid = {A46},
        pages = {A46},
          doi = {10.1051/0004-6361/200912693},
       adsurl = {https://ui.adsabs.harvard.edu/abs/2010A&A...513A..46D}
}

@ARTICLE{plutomap,
       author = {{Buratti}, B.~J. and {Hofgartner}, J.~D. and {Hicks}, M.~D. and {Weaver}, H.~A. and {Stern}, S.~A. and {Momary}, T. and {Mosher}, J.~A. and {Beyer}, R.~A. and {Verbiscer}, A.~J. and {Zangari}, A.~M. and {Young}, L.~A. and {Lisse}, C.~M. and {Singer}, K. and {Cheng}, A. and {Grundy}, W. and {Ennico}, K. and {Olkin}, C.~B.},
        title = "{Global albedos of Pluto and Charon from LORRI New Horizons observations}",
      journal = {\icarus},
         year = 2017,
        month = may,
       volume = {287},
        pages = {207-217},
          doi = {10.1016/j.icarus.2016.11.012},
archivePrefix = {arXiv},
       eprint = {1604.06129},
 primaryClass = {astro-ph.EP},
       adsurl = {https://ui.adsabs.harvard.edu/abs/2017Icar..287..207B}
}

@ARTICLE{2023A&A...671A.151B,
       author = {{Berthier}, J. and {Carry}, B. and {Mahlke}, M. and {Normand}, J.},
        title = "{SsODNet: Solar system Open Database Network}",
      journal = {\aap},
         year = 2023,
        month = mar,
       volume = {671},
          eid = {A151},
        pages = {A151},
          doi = {10.1051/0004-6361/202244878},
archivePrefix = {arXiv},
       eprint = {2209.10697},
 primaryClass = {astro-ph.EP},
       adsurl = {https://ui.adsabs.harvard.edu/abs/2023A&A...671A.151B}
}

@ARTICLE{1998M&PS...33.1231C,
       author = {{Consolmagno}, G.~J. and {Britt}, D.~T.},
        title = "{The density and porosity of meteorites from the Vatican collection}",
      journal = {Meteoritics and Planet. Sc.},
         year = 1998,
        month = nov,
       volume = {33},
       number = {6},
        pages = {1231-1241},
          doi = {10.1111/j.1945-5100.1998.tb01308.x},
       adsurl = {https://ui.adsabs.harvard.edu/abs/1998M&PS...33.1231C}
}

@misc{JohnstonArchive,
  author       = {{Johnston}, W.~R.},
  title        = {{Asteroids with Satellites Database}},
  howpublished = {Johnston's Archive,
                  \url{https://www.johnstonsarchive.net/astro/asteroidmoons.html}},
  year         = {2026},
}

@article{gorshanov2025testing,
  title={Testing the binarity of asteroid (720) Bohlinia using lightcurve analysis},
  author={Gorshanov, Denis L and Sokova, Iraida A and Petrova, Svetlana N and Naumov, Konstantin N and Aliev, Amir Kh},
  journal={Planetary and Space Science},
  pages={106217},
  year={2025},
  publisher={Elsevier}
}

@ARTICLE{kaaslainentanga2004,
       author = {{Kaasalainen}, M. and {Tanga}, P.},
        title = "{Photocentre offset in ultraprecise astrometry: Implications for barycentre determination and asteroid modelling}",
      journal = {\aap},
         year = 2004,
        month = mar,
       volume = {416},
        pages = {367-373},
          doi = {10.1051/0004-6361:20031711},
       adsurl = {https://ui.adsabs.harvard.edu/abs/2004A&A...416..367K}
}

@ARTICLE{2019NSTIM.109.....F,
      author = {{Fienga}, A. and {Deram}, P. and {Viswanathan}, V. and {Di Ruscio}, A. and {Bernus}, L. and {Durante}, D. and {Gastineau}, M. and {Laskar}, J},
       title = "{INPOP19a planetary ephemerides}",
     journal = {Notes scientifiques et techniques de l'IMCCE},
       year  = 2019,
       month = dec,
      adsurl = {https://ui.adsabs.harvard.edu/link_gateway/2019NSTIM.109.....F/PUB_PDF}
}

@ARTICLE{2021Inpop21a,
      author = {{Fienga}, A. and {Deram}, P. and {Di Ruscio}, A. and {Viswanathan}, V. and {Camargo}, J.I.B. and {Bernus}, L. and {Gastineau}, M. and {Laskar}, J},
       title = "{INPOP21a planetary ephemerides}",
     journal = {Notes scientifiques et techniques de l'IMCCE},
       year  = 2021,
       month = jun,
      adsurl = {https://www.imcce.fr/content/medias/recherche/equipes/asd/inpop/inpop21a.pdf}
}

@ARTICLE{2021AJ....161..105P,
       author = {{Park}, Ryan S. and {Folkner}, William M. and {Williams}, James G. and {Boggs}, Dale H.},
        title = "{The JPL Planetary and Lunar Ephemerides DE440 and DE441}",
      journal = {\aj},
         year = 2021,
        month = mar,
       volume = {161},
       number = {3},
          eid = {105},
        pages = {105},
          doi = {10.3847/1538-3881/abd414},
       adsurl = {https://ui.adsabs.harvard.edu/abs/2021AJ....161..105P}
}

@MISC{orbfit11,
       author = {{Orbfit Consortium}},
        title = "{OrbFit: Software to Determine Orbits of Asteroids}",
         year = 2011,
        month = jun,
          eid = {ascl:1106.015},
        pages = {ascl:1106.015},
archivePrefix = {ascl},
       eprint = {1106.015},
       adsurl = {https://ui.adsabs.harvard.edu/abs/2011ascl.soft06015O}
}

@ARTICLE{2025AJ....170..353F,
       author = {{Fuentes-Mu{\~n}oz}, Oscar and {Farnocchia}, Davide and {Giorgini}, Jon D. and {Park}, Ryan S.},
        title = "{Asteroid Mass Estimation by Mutual Perturbations During Close Encounters After Gaia Focused Product Release}",
      journal = {\aj},
         year = 2025,
        month = dec,
       volume = {170},
       number = {6},
          eid = {353},
        pages = {353},
          doi = {10.3847/1538-3881/ae0cc9},
       adsurl = {https://ui.adsabs.harvard.edu/abs/2025AJ....170..353F}
}

@article{Fuentes-Muñoz_2024,
doi = {10.3847/1538-3881/ad4291},
url = {https://doi.org/10.3847/1538-3881/ad4291},
year = {2024},
month = {may},
publisher = {The American Astronomical Society},
volume = {167},
number = {6},
pages = {290},
author = {Fuentes-Muñoz, Oscar and Farnocchia, Davide and Naidu, Shantanu P. and Park, Ryan S.},
title = {Asteroid Orbit Determination Using Gaia FPR: Statistical Analysis},
journal = {The Astronomical Journal}
}

@ARTICLE{2023AJ....166...93L,
       author = {{Li}, Fan and {Yuan}, Ye and {Fu}, Yanning and {Chen}, Jian},
        title = "{Dynamical Masses of 20 Asteroids Determined with Gaia DR3 Asteroid Observations}",
      journal = {\aj},
         year = 2023,
        month = sep,
       volume = {166},
       number = {3},
          eid = {93},
        pages = {93},
          doi = {10.3847/1538-3881/ace52b},
       adsurl = {https://ui.adsabs.harvard.edu/abs/2023AJ....166...93L}
}

@ARTICLE{2012P&SS...73...98C,
       author = {{Carry}, B.},
        title = "{Density of asteroids}",
      journal = {\planss},
         year = 2012,
        month = dec,
       volume = {73},
       number = {1},
        pages = {98-118},
          doi = {10.1016/j.pss.2012.03.009},
archivePrefix = {arXiv},
       eprint = {1203.4336},
 primaryClass = {astro-ph.EP},
       adsurl = {https://ui.adsabs.harvard.edu/abs/2012P&SS...73...98C}
}

@ARTICLE{2007A&A...472.1017M,
       author = {{Mouret}, S. and {Hestroffer}, D. and {Mignard}, F.},
        title = "{Asteroid masses and improvement with Gaia}",
      journal = {\aap},
         year = 2007,
        month = sep,
       volume = {472},
       number = {3},
        pages = {1017-1027},
          doi = {10.1051/0004-6361:20077479},
       adsurl = {https://ui.adsabs.harvard.edu/abs/2007A&A...472.1017M}
}

@ARTICLE{2011SSRv..163....3R,
       author = {{Russell}, C.~T. and {Raymond}, C.~A.},
        title = "{The Dawn Mission to Vesta and Ceres}",
      journal = {\ssr},
         year = 2011,
        month = dec,
       volume = {163},
       number = {1-4},
        pages = {3-23},
          doi = {10.1007/s11214-011-9836-2},
       adsurl = {https://ui.adsabs.harvard.edu/abs/2011SSRv..163....3R}
}

@ARTICLE{Marsden1973,
       author = {{Marsden}, B.~G. and {Sekanina}, Z. and {Yeomans}, D.~K.},
        title = "{Comets and nongravitational forces. V}",
      journal = {\aj},
         year = 1973,
        month = mar,
       volume = {78},
        pages = {211--225},
          doi = {10.1086/111402},
       adsurl = {https://ui.adsabs.harvard.edu/abs/1973AJ.....78..211M}
}

@ARTICLE{YeomansChodas1989,
       author = {{Yeomans}, D.~K. and {Chodas}, P.~W.},
        title = "{An asymmetric outgassing model for cometary nongravitational accelerations}",
      journal = {\aj},
         year = 1989,
        month = sep,
       volume = {98},
        pages = {1083--1093},
          doi = {10.1086/115198},
       adsurl = {https://ui.adsabs.harvard.edu/abs/1989AJ.....98.1083Y}
}

@ARTICLE{2017AJ....154...76B,
       author = {{Baer}, James and {Chesley}, Steven R.},
        title = "{Simultaneous Mass Determination for Gravitationally Coupled Asteroids}",
      journal = {\aj},
         year = 2017,
        month = aug,
       volume = {154},
       number = {2},
          eid = {76},
        pages = {76},
          doi = {10.3847/1538-3881/aa7de8},
       adsurl = {https://ui.adsabs.harvard.edu/abs/2017AJ....154...76B}
}

@ARTICLE{2009M&PS...44.1853G,
       author = {{Granvik}, M. and {Virtanen}, J. and {Oszkiewicz}, D. and {Muinonen}, K.},
        title = "{OpenOrb: Open-source asteroid orbit computation software including statistical ranging}",
      journal = {Meteoritics and Planet. Sc.},
         year = 2009,
        month = jan,
       volume = {44},
       number = {12},
        pages = {1853-1861},
          doi = {10.1111/j.1945-5100.2009.tb01994.x},
       adsurl = {https://ui.adsabs.harvard.edu/abs/2009M&PS...44.1853G}
}

@ARTICLE{2020A&A...633A..46S,
       author = {{Siltala}, L. and {Granvik}, M.},
        title = "{Asteroid mass estimation with the robust adaptive Metropolis algorithm}",
      journal = {\aap},
         year = 2020,
        month = jan,
       volume = {633},
          eid = {A46},
        pages = {A46},
          doi = {10.1051/0004-6361/201935608},
archivePrefix = {arXiv},
       eprint = {1911.05418},
 primaryClass = {astro-ph.EP},
       adsurl = {https://ui.adsabs.harvard.edu/abs/2020A&A...633A..46S}
}

@ARTICLE{2022A&A...658A..65S,
       author = {{Siltala}, L. and {Granvik}, M.},
        title = "{Masses, bulk densities, and macroporosities of asteroids (15) Eunomia, (29) Amphitrite, (52) Europa, and (445) Edna based on Gaia astrometry}",
      journal = {\aap},
         year = 2022,
        month = feb,
       volume = {658},
          eid = {A65},
        pages = {A65},
          doi = {10.1051/0004-6361/202141459},
archivePrefix = {arXiv},
       eprint = {2111.06700},
 primaryClass = {astro-ph.EP},
       adsurl = {https://ui.adsabs.harvard.edu/abs/2022A&A...658A..65S}
}

@ARTICLE{2021A&A...654A..56V,
       author = {{Vernazza}, P. and {Ferrais}, M. and {Jorda}, L. and {Hanu{\v{s}}}, J. and {Carry}, B. and {Marsset}, M. and {Bro{\v{z}}}, M. and {Fetick}, R. and {Viikinkoski}, M. and {Marchis}, F. and {Vachier}, F. and {Drouard}, A. and {Fusco}, T. and {Birlan}, M. and {Podlewska-Gaca}, E. and {Rambaux}, N. and {Neveu}, M. and {Bartczak}, P. and {Dudzi{\'n}ski}, G. and {Jehin}, E. and {Beck}, P. and {Berthier}, J. and {Castillo-Rogez}, J. and {Cipriani}, F. and {Colas}, F. and {Dumas}, C. and {{\v{D}}urech}, J. and {Grice}, J. and {Kaasalainen}, M. and {Kryszczynska}, A. and {Lamy}, P. and {Le Coroller}, H. and {Marciniak}, A. and {Michalowski}, T. and {Michel}, P. and {Santana-Ros}, T. and {Tanga}, P. and {Vigan}, A. and {Witasse}, O. and {Yang}, B. and {Antonini}, P. and {Audejean}, M. and {Aurard}, P. and {Behrend}, R. and {Benkhaldoun}, Z. and {Bosch}, J.~M. and {Chapman}, A. and {Dalmon}, L. and {Fauvaud}, S. and {Hamanowa}, Hiroko and {Hamanowa}, Hiromi and {His}, J. and {Jones}, A. and {Kim}, D.-H. and {Kim}, M.-J. and {Krajewski}, J. and {Labrevoir}, O. and {Leroy}, A. and {Livet}, F. and {Molina}, D. and {Montaigut}, R. and {Oey}, J. and {Payre}, N. and {Reddy}, V. and {Sabin}, P. and {Sanchez}, A.~G. and {Socha}, L.},
        title = "{VLT/SPHERE imaging survey of the largest main-belt asteroids: Final results and synthesis}",
      journal = {\aap},
         year = 2021,
        month = oct,
       volume = {654},
          eid = {A56},
        pages = {A56},
          doi = {10.1051/0004-6361/202141781},
       adsurl = {https://ui.adsabs.harvard.edu/abs/2021A&A...654A..56V}
}

@article{gaskell2008gaskell,
  title={Gaskell Eros shape model V1. 0},
  author={Gaskell, RW},
  journal={NASA Planetary Data System},
  pages={NEAR--A},
  year={2008}
}

@article{NEAR,
title = {The NEAR shoemaker mission to asteroid 433 eros},
journal = {Acta Astronautica},
volume = {51},
number = {1},
pages = {491-500},
year = {2002},
issn = {0094-5765},
doi = {https://doi.org/10.1016/S0094-5765(02)00098-X},
url = {https://www.sciencedirect.com/science/article/pii/S009457650200098X},
author = {L. Prockter and S. Murchie and A. Cheng and S. Krimigis and R. Farquhar and A. Santo and J. Trombka}
}

\begin{appendix}
\nolinenumbers
\section{Details of the statistical selection of periodic features in the residuals.}
\label{sect:details_satellites}

In Sect.~\ref{sect:asteroid_satellites} we provide the results of the search for period variations in the astrometric residuals, for the goal of finding potential binary candidates. The selection procedure used in this paper is detailed in \cite{liberato2026}. Here, we recap the main features of the method, describe the minor differences applied to the \gdrfour satellite search and the statistical validation of the current results. 

For each one of 73,242 the window of observation (WO) analysed (Tab.~\ref{tab:wo_dist}) we first run a linear trend detection procedure through a Pearson correlation coefficient and associated p-value (p-value$_{corr}$) estimation through Monte-Carlo simulations. We keep the same p-value combination methods through Fisher and Min(p) methods, and Benjamimi-Hochberg selection procedure, as described in \cite{liberato2026}, but adopting a False Discovery Rate (FDR) at 15\% for the linear trend detections. We find that 439 objects show strong evidence of a trend in some of their WOs, divided into 205 SWO and 234 MWO (206 and 184 using Fisher and Min(p) combination methods, respectively). If the window presents a p-value$_{corr}<$ 0.005, we use an adapted GLSP (Appendix A of \citealt{liberato2026}) to obtain the period and amplitude of the sinusoidal fit in the residuals, accounting for the linear trend detected. We then combine all the results, indicating through a flag which objects have linear trends detected.

Among the 439 objects with linear trend detections, 25 of them present linear trends in more than one WO, presented in Tab.~\ref{tab:double_trendy_dr4}. The fact that there is more than one significant trend detection in two different epochs, plus the presence of two known wide binaries in the list (Esclangona and Roxane), suggests that these detections are less likely to be spurious or due to processing systematic effects, and therefore deserve some deeper investigations.

\begin{table}[htpb]
\centering
\small
\caption{Asteroids showing significant trends in two different WOs.}
\label{tab:double_trendy_dr4}
\begin{tabular}{c@{\hspace{0.2cm}}c@{\hspace{0.2cm}}c@{\hspace{0.2cm}}c@{\hspace{0.2cm}}c@{\hspace{0.2cm}}c@{\hspace{0.2cm}}c}
\hline\hline
MPC & \multicolumn{3}{c}{First trendy WO} & \multicolumn{3}{c}{Second trendy WO} \\
\cline{2-4} \cline{5-7}
number & $t_0$ (d) & $R_w$ & $p$-value & $t_0$ (d) & $R_w$ & $p$-value \\
\hline
271    & 1771.27828 &  0.761 & 0.2140 & 2647.60185 &  0.842 & 0.2070 \\
317    & 2672.88966 & -0.765 & 0.0450 & 3488.65753 &  0.823 & 0.0001 \\
641    & 1770.77672 &  0.568 & 0.0830 & 3429.35531 &  0.609 & 0.0830 \\
930    & 1771.52865 & -0.696 & 0.0130 & 2422.59241 &  0.987 & 0.0001 \\
1509   & 2305.19746 & -0.885 & 0.0001 & 3494.89245 & -0.788 & 0.0001 \\
4417   & 2673.97021 & -0.945 & 0.0001 & 2839.24670 & -0.942 & 0.0001 \\
5256   & 2149.32764 &  0.917 & 0.0030 & 3158.51419 &  0.903 & 0.0001 \\
6314   & 3489.36028 &  0.799 & 0.0190 & 3652.78643 &  0.896 & 0.0300 \\
9086   & 2988.09917 & -0.817 & 0.0340 & 3554.02008 & -0.789 & 0.0080 \\
9356   & 2841.24740 &  0.746 & 0.0001 & 3426.84881 &  0.995 & 0.0001 \\
10359  & 2489.82120 &  0.762 & 0.0260 & 2840.49642 &  0.834 & 0.0001 \\
12331  & 1893.45879 & -0.809 & 0.0560 & 3529.05420 &  0.689 & 0.0590 \\
18362  & 2489.82154 &  0.686 & 0.1180 & 3362.62558 &  0.727 & 0.0001 \\
19610  & 2112.65419 &  0.633 & 0.4190 & 2269.74504 & -0.634 & 0.0380 \\
19639  & 2926.13176 & -0.950 & 0.0001 & 3472.46207 &  0.723 & 0.0060 \\
22278  & 2839.99884 & -0.941 & 0.0001 & 3024.94112 &  0.814 & 0.3380 \\
26469  & 2461.56844 &  0.786 & 0.0140 & 3596.46583 & -0.735 & 0.0890 \\
28598  & 1915.36287 &  0.778 & 0.0001 & 3427.84654 & -0.766 & 0.0700 \\
32953  & 2647.89877 & -0.828 & 0.4520 & 3304.87305 &  0.631 & 0.2460 \\
33774  & 2152.88583 & -0.828 & 0.0001 & 3025.43828 &  0.841 & 0.0060 \\
77865  & 2401.73834 & -0.917 & 0.0001 & 3174.46811 &  0.956 & 0.0001 \\
78188  & 2707.84816 &  0.757 & 0.0001 & 3158.63795 & -0.847 & 0.0620 \\
99097  & 2045.80251 &  0.674 & 0.0010 & 2650.65322 & -0.666 & 0.0230 \\
109422 & 3176.47688 & -0.599 & 0.2880 & 3614.14215 & -0.757 & 0.1960 \\
123384 & 2291.90571 &  0.886 & 0.0190 & 3430.05636 & -0.801 & 0.2930 \\
\hline
\end{tabular}
\tablefoot{$t_0$: mean Gaia epoch of the first transit in the WO, given in days from the DR4 reference epoch. $R_w$: Pearson correlation coefficient between the transit-averaged AL residuals and the mean transit epoch. $p$-value: significance of the correlation coefficient.}
\end{table}

For the statistical selection of the candidates, we keep the FDR at 75\% and follow the same statistical selection procedure again, as explained \cite{liberato2026}, on the p-values associated to the period detection. Of the 53,841 SWO in the DR4 analysed sample, 1,442 are selected, more than twice the number selected with FPR data. For the 9,057 MWO, 1,044 are selected in total, including 929 from Fisher's and 764 from Min(p). It sums up to 2,486 objects statistically selected in the \gdrfour data. 

To assess the performance of the detection method in the current \gdrfour data set, we ran a verification on the full statistical detection pipeline on a noise-only situation \citep[for more details, see Sec. 5.2 in][]{liberato2026}. We performed 10 simulations, each one mirroring the full sample of 73k WOs (same epochs as the observations), but on signal-free data sets. Then we apply the same linear trend WO detection and the same statistical candidate selection as done for the \gdrfour data set. 

Figure~\ref{fig:corr_pval_dist} shows the distribution of p-value$_{corr}$ for the SWOs and MWOs from the \gdrfour residuals analysis (top) and from one of our simulations (bottom). The results from the simulation show that the distribution of p-value$_{corr}$ is uniform, as it should be in a noise-only scenario, and indicate that the low number of trend detections in the simulations is compatible with the expected behaviour. Conversely, we notice that for the \gdrfour data, the distribution is uniform only around the centre of the interval, and the density of the distribution increases gradually towards the extremes. The peaks around p-value$_{corr}\sim$1 show an excess of strongly uncorrelated data, likely associated with objects with large residual scattering incompatible with pure noise. However, the peaks around p-value$_{corr}\sim$0 show a significant fraction of correlated data, which can be due to several factors such as instrumental and data processing systematics, small number and large gaps between sequences of transits in the WO, or long-period variations beyond detectability. This feature seems enhanced on the MWO distribution because the p-value combination methods tend to decrease the total p-value when there is at least one significant detection among the combined set.

\begin{figure}[htpb]
    \centering
    \includegraphics[width=\linewidth]{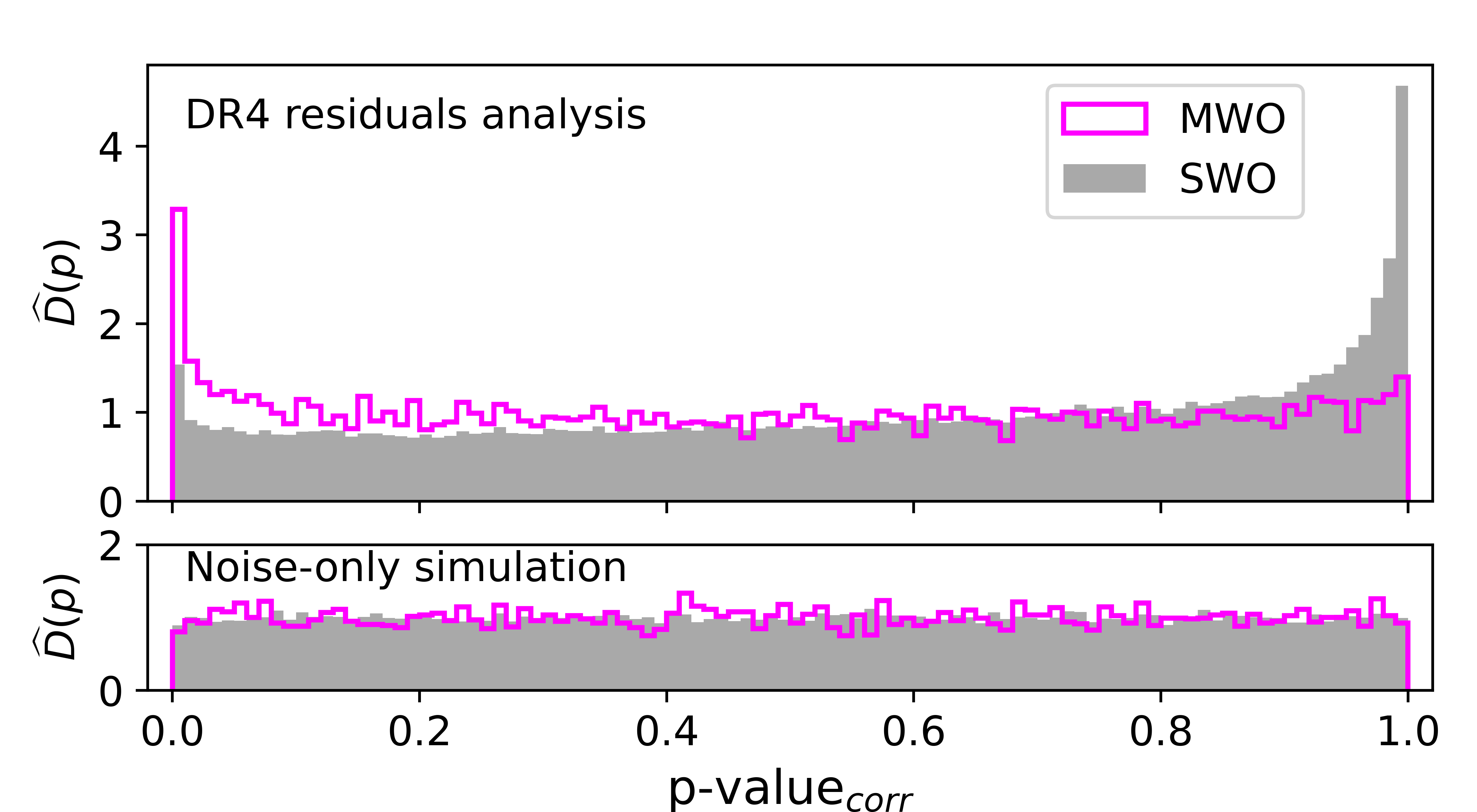}
    \caption{Estimated density distribution $\widehat{D}(p)$ of p-value$_{corr}$. The gray bars shows the distribution for the single window objects (SWO) while the magenta outline show the distribution for the multiple window objects (MWO).}
    \label{fig:corr_pval_dist}
\end{figure}

Combining the results from the 10 simulations in the signal-free scenario, we find an average of 5 objects (minimum of 3 and maximum of 8) with detectable trends in the noise-only scenario. This is a fraction is several orders of magnitude smaller than the number of objects with linear trends detected in \gdrfour data, showing that our method successfully identifies the linear trends present in the residuals, allowing us to compensate for systematic effects and extract a wobble signature (when present).

\begin{figure}[htpb]
    \centering
    \includegraphics[width=\linewidth]{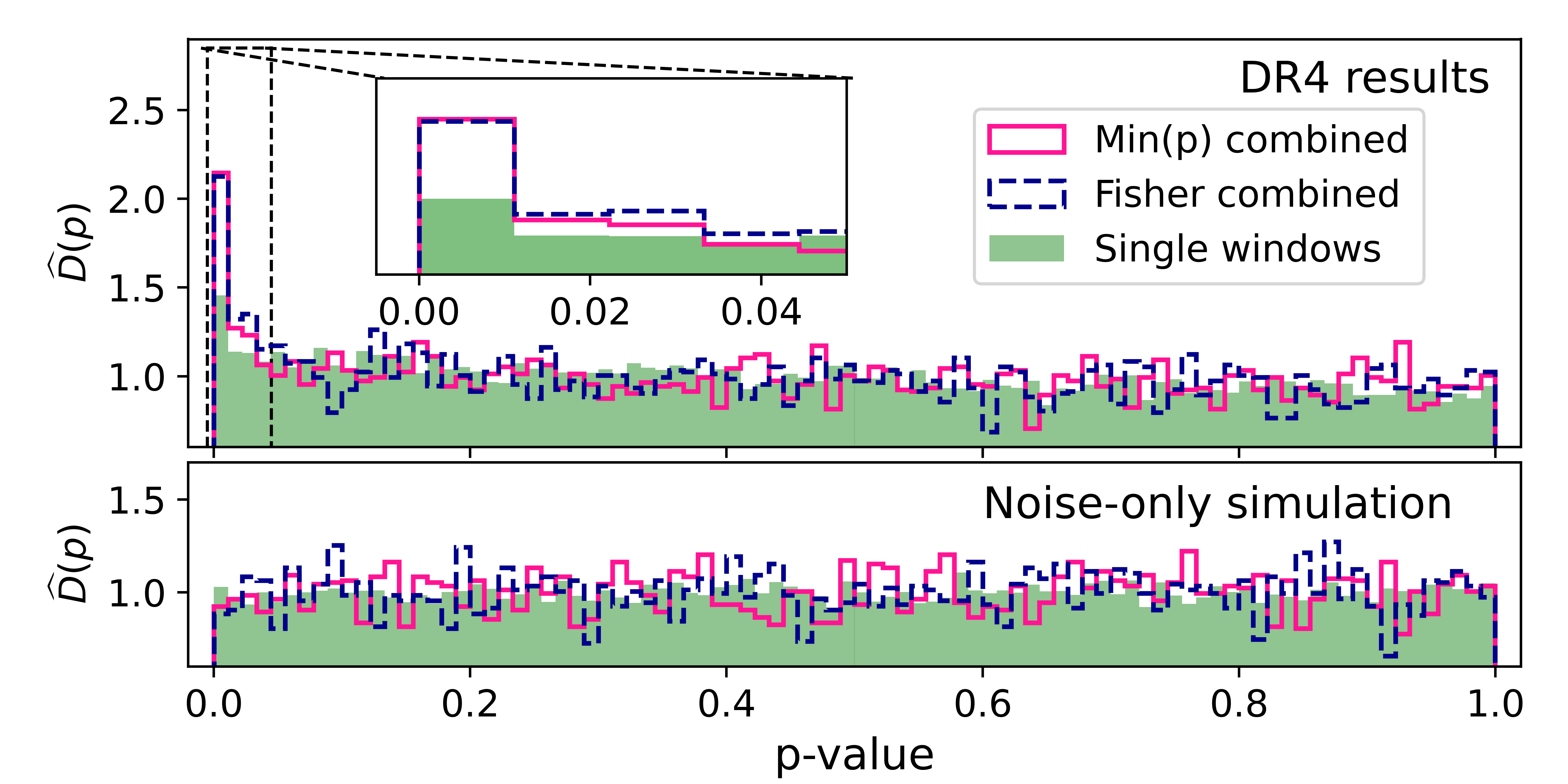}
    \caption{Estimated density distribution $\widehat{D}(p)$ of p-values associated with the period detections. In green we show the distribution for the single window objects, while the multiple window objects with p-values combined through the Fisher and Min(p) methods are shown as the solid magenta and dashed blue outlines, respectively. The bottom panel plot shows the results from one of the noise-only simulations performed, while the top panel shows the distributions from the \gdrfour data analysis. The inset panel is a zoom on the area delimited by the dashed line showing the details of the low p-value detections.}
    \label{fig:pval_dist}
\end{figure}

Performing a similar analysis on the p-values associated to the period detections, we see in Fig.~\ref{fig:pval_dist} the distribution of p-values for the \gdrfour analysis on the top plot and from one of our simulations in the bottom plot, for the different sets of p-values. Again, as expected, the p-values from the period detections for the noise-only scenario are also uniformly distributed, as expected, meaning that the simulations reproduce well the the general aspect of the \gdrfour residuals data set, composed mainly of pure noise samples. We notice as well on the top plot that there is a clear peak at small values for all sets of p-value shown, indicating that there is a significant fraction of objects in the \gdrfour with period detections associated with low p-values that incompatible with a noise-only sample. 

These results are sustained by the results from the simulations. We find that, on average, 107 objects (minimum of 22 and maximum of 175) are statistically selected with our procedure in the noise-only scenario. However, for the \gdrfour data we statistically select 2,486 objects, 14 times more than in any of the noise-only simulations. These results confirm the robustness of our method and shows that our procedure is efficient at detecting signals in the astrometric residuals samples which are very unlikely to be spurious. 

\section{Data tables for Solar System astrometry and orbits in \gdrfour} 
\label{A:tables}
To exploit asteroid astrometry, it is necessary to use the data contained in two main \gaia archive tables: {\tt sso\_source}, containing the object identifiers, the associated orbits computed by the data processing pipeline and some general object-level data; and {\tt sso\_observation}, containing the epoch astrometry itself. 

Associated with this article, we release through the archive three additional tables:
\begin{itemize}
\item On--board low-accuracy astrometry, completed with quantities required for its exploitation ({\tt gaiadr4.onboard\_sso\_af\_detection}). On--board positions have lower accuracy but very uniform error properties ($\sim 55$ mas in Right Ascension and $\sim 45$ in declination) without systematics. This very homogeneous data set can be used for applications that do not require the ultimate accuracy. Another advantage, is that it allows to recover observations of Solar System object that were discarded by the main data processing (a procedure much more demanding in terms of internal consistency and accuracy). Object identifiers, TCB epochs of the measurements and the geocentric epoch positions of Gaia are provided. Special cases: Pluto/Charon and Kalliope/linus are separately identified as IAU numbers 134340 and 22; bundles for unmatched sources are identified by a unique Gaia source identifier.

\item Candidate satellite detections ({\tt gaiadr4.astrometric\_satellite\_detections}). Parameters obtained from the processing of intervals of nearly consecutive observations, in which a statistically significant signal has been detected. Data related to 1200 time intervals, associated to the 718 selected candidate binaries. The measured wobble amplitude and period, with their statistical significance, are provided.

\item  Physical properties of candidate satellite detections ({\tt gaiadr4.astrometric\_satellite\_phys\_model}). For each of the 718 candidates, a join exploitation of the detected signals is performed, selected for significance and merged trying to obtain a single solution (separation and size ratio) for each of the candidates. The procedure is explained in Sect.~\ref{sect:asteroid_satellites}. For a single object (asteroid 2713) there is no prevailing model, so two of them appear in the table.

\end{itemize}

\section{Example of solar system astrometry queries} 
\label{A:queries}

The user of \gdrfour data should refer to the online documentation \citep{gdr4doc_chap12} for details about the data properties and the table structures. 

Here we stress the fact that table joins are required to effectively target specific objects by the archive ADQL query. In this example we retrieve all the epoch measurements of a single object, ensuring that it belongs to the asteroid category:

{\small\begin{verbatim}
SELECT * FROM 
gaiadr4.sso_observation st 
LEFT JOIN gaiadr4.sso_source ob ON 
st.source_id=ob.source_id 
WHERE ((ob.number_mp=704) AND (ob.type=3)) 
\end{verbatim}
}
Extract epoch astrometry and the data necessary to the orbital fit for the asteroid (433): 

{\small\begin{verbatim}
SELECT st.source_id,transit_id,observation_id,fov,
epoch,epoch_error,epoch_utc,ra,dec,
ra_error_systematic,dec_error_systematic,
ra_dec_correlation_systematic,ra_error_random,
dec_error_random,ra_dec_correlation_random,
x_gaia,y_gaia,z_gaia,vx_gaia,vy_gaia,vz_gaia,
x_gaia_geocentric,y_gaia_geocentric,z_gaia_geocentric,
vx_gaia_geocentric,vy_gaia_geocentric,vz_gaia_geocentric,
position_angle_scan,phase_angle,obs_rejected_by_fit
FROM gaiadr4rc3.sso_observation st 
LEFT JOIN user_dr4rc3.sso_source ob ON 
st.source_id=ob.source_id 
WHERE ((ob.number_mp=433) AND (ob.type=3))
ORDER BY epoch
\end{verbatim}
}
Select orbital fit residuals for the asteroid (602) with some other related transit data:

{\small\begin{verbatim}
SELECT st.source_id,transit_id,observation_id,fov,epoch,
epoch_error,epoch_utc,al_orbit_residual,
ac_orbit_residual,position_angle_scan,phase_angle 
FROM gaiadr4.sso_observation st 
LEFT JOIN gaiadr4.sso_source ob ON 
st.source_id=ob.source_id 
WHERE ((ob.number_mp=602) AND (ob.type=3))
ORDER BY epoch
\end{verbatim}
}
Retrieve all source identifiers and data volume for each object:

{\small\begin{verbatim}
SELECT source_id,number_mp,denomination,type,
n_observations,n_photometry_transits,
n_spectra
FROM gaiadr4.sso_source 
ORDER BY number_mp
\end{verbatim}
}

\end{appendix}
\end{document}